# One Reading, Many Observers: Certified Optical Recovery for Light Pollution Research

Héctor Antonio Solano Lamphar

Centro de Investigación en Ciencias de Información Geoespacial (CentroGeo), Mexico City, Mexico

Correspondence: lamphar@gmail.com | ORCID: 0000-0002-4685-8243

## Abstract

A photometer records optical radiation through its own spectral response, whereas human and animal observers weight the same radiation differently. We establish a way to determine which observer weighted quantities are compatible with calibrated broadband observations, and how additional measurements can resolve them to a specified tolerance. The procedure combines nonnegative spectral families, explicit signal bounds, observer response functions and certified finite optimisation. Two measured nocturnal spectra scaled to the same calculated SQM model signal differ by a factor of 1.734 in melanopic radiance, making the central ambiguity directly observable. For three human and five animal target definitions, a factor of 1.05 across the original family of 221 spectral shapes requires five additional ideal bands with an SQM model base, or four with an ideal photopic base, under illustrative independent ±2 per cent signal bounds. With a broader family of 234 shapes, the smallest factor attainable using all seven candidate additions is approximately 1.0581. Independent nocturnal comparisons distinguish the mathematical width of compatible intervals from agreement with an external spectral reference. Under complete site exclusion, six of thirteen melanopic sessions meet a conditional factor of 1.05 using an ideal photopic and calculated 430–530 nm channel; four of these six midpoint estimates differ from their references by more than the requested factor. A complementary 38 night Paranal comparison supplies directional radiance evidence. Together, these results provide an operational basis for reporting an observer weighted estimate, a compatible interval or an abstention, according to the spectral and instrumental evidence available. The calculated quantities describe optical input rather than measured physiological effects.

## 1. Introduction

Broadband photometers have made nocturnal optical monitoring possible over spatial and temporal scales that would be difficult to sample through spectroscopy alone [1, 2]. Each instrument records radiation according to its own spectral and angular response, while human and animal sensory systems weight the same radiation differently. These complementary perspectives invite a fundamental measurement question: which observer specific optical quantities can be recovered from calibrated broadband observations, and what additional information is needed to determine them within a defined tolerance?

A calibrated photometer measures a well defined optical quantity. SQM and TESS-W instruments record directional sky brightness through their respective responses and calibrations [3–5], while illuminance and luminance measurements represent different receiving geometries. The value of extensive nocturnal records lies partly in preserving those original measurement definitions. With documented response functions and appropriate spectral evidence, they can also become the foundation for additional, explicitly defined optical quantities.

Human photopic, scotopic and melanopic reference functions provide standardised spectral quantities, including the CIE S 026 conventions [6–13]. Research on spectral light pollution, multispectral sky measurements and biological photometry has established the importance of spectral composition for human, animal and plant optical measurements [14–21]. Laboratory instrument studies contribute the complementary requirements for radiometric response and calibration [3–5]. Together, these developments make it possible to consider spectral recovery as a measurable property of the observation rather than an assumed conversion between quantities.

Observer specific photometry, metamer mismatch and optimal functional recovery provide mathematical and experimental foundations for this approach [17, 20, 22–27]. We bring calibrated observations, nonnegative spectral families and bounded measurement errors into one recovery specification. Compatible spectra define an interval for each observer weighted target; independently checked primal and dual certificates determine the largest ambiguity that remains. Exhaustive selection of supplementary channels then identifies the smallest design that meets a requested recovery tolerance within a declared candidate bank. Figure 1 outlines this sequence using a transparent three component mathematical illustration.

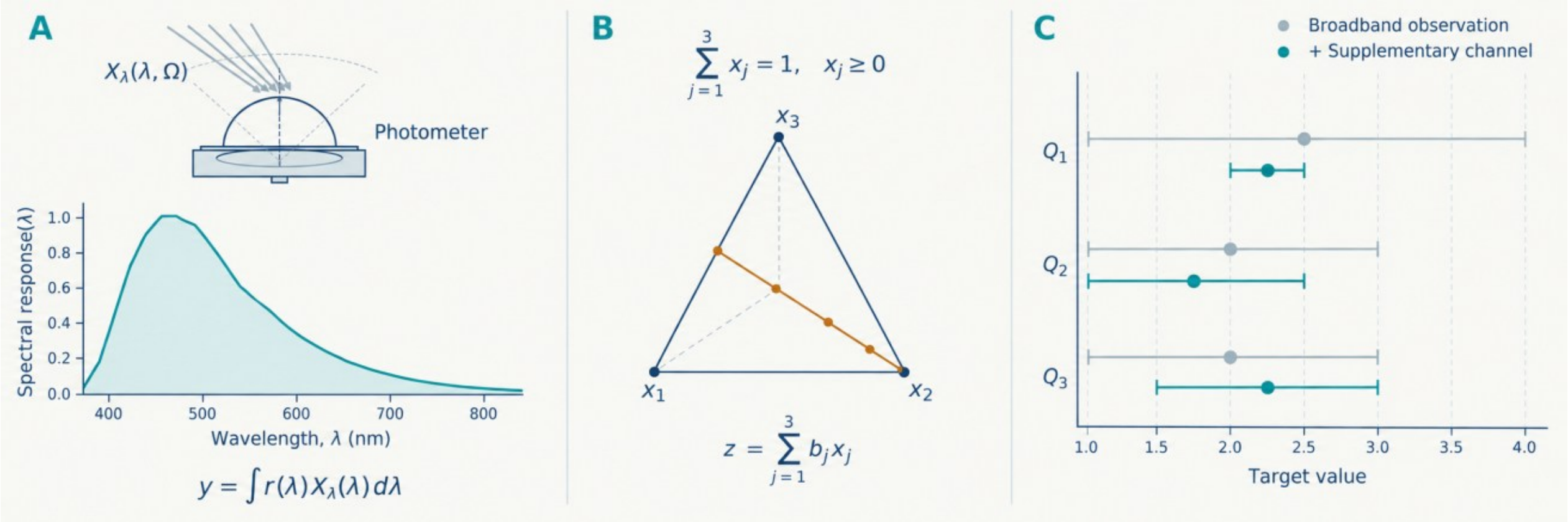

Figure 1. Calibrated broadband measurement and compatible optical recovery. (A) A simplified instrumental response illustrates a calibrated linear observation of spectral radiance in one fixed receiving geometry. (B) Exact three-component example: nonnegative coefficients satisfy $x1 + x2 + x3 = 1$; the additional observation $z = x2 + 2x3 = 1$ selects the ochre line segment in the normalised simplex. (C) For the target vectors $q1 = (1, 2, 4)$, $q2 = (2, 1, 3)$, and $q3 = (1, 3, 2)$, the intervals for $Q = q·x$ narrow from the grey broadband-only ranges to the teal ranges following the additional observation. All interval endpoints follow directly from the stated finite linear constraints.

Two types of evidence give this specification its practical meaning. Mathematical compatibility establishes the target values admitted by a spectral family and its observation bounds. Comparison with spectra obtained in independent nocturnal environments examines how those conditional intervals relate to measured references. Each biological response remains attached to its experimental meaning, so the reported quantities represent specified optical input rather than interchangeable measures of physiological or behavioural response.

We study three human references and five animal optical definitions, preserving each wavelength support and energy or photon convention. Modelled SQM and ideal photopic signals test recovery and channel design; published SQM and TESS-W calibrations provide dimensional examples. A set of 221 DESI nights supports construction, 151 separate DESI nights support retrospective exclusion tests, thirteen external session means support grouped environmental comparisons and qualified Paranal observations provide a separate directional radiance test.

The study progresses from a common measurement framework to observer specific recovery, certified channel selection, environmental evaluation and robust reporting decisions. We enumerate the 128 subsets of seven ideal candidate bands, distinguish measured channels from calculated quantities, and compare radiance and irradiance cases only within their respective receiving geometries. Full mathematical proofs, exact numerical certificates, alternative spectral conventions and source provenance are supplied in the supplementary information and executable companion.

## 2. Methods

### 2.1 Measurement geometry and observer quantities

Let $L_\lambda(\lambda, \Omega, t)$ denote spectral radiance at a specified location, direction and time, in $\mathrm{W\,m^{-2}\,sr^{-1}\,nm^{-1}}$. After correction for offset, gain and nonlinearity, a linear instrument with spectral and angular response $R$ has output

$$y = \int\int R(\lambda, \Omega) L_\lambda(\lambda, \Omega, t)\, \mathrm{d}\Omega\, \mathrm{d}\lambda. \tag{1}$$

When characterisation supports a separable response, write $R(\lambda, \Omega) = r(\lambda)A(\Omega)$, with $\int A\, \mathrm{d}\Omega = 1$ and $A$ in $\mathrm{sr^{-1}}$. The angular average $\overline{L}_\lambda = \int A L_\lambda\, \mathrm{d}\Omega$ retains radiance units. For dimensionless $r$, the corresponding $y = \int r\overline{L}_\lambda\, \mathrm{d}\lambda$ has units $\mathrm{W\,m^{-2}\,sr^{-1}}$. The absolute calibration belongs to that response normalisation: rescaling $r$ changes the calibration constant associated with its signal. An irradiance measurement instead integrates radiance over a hemisphere with the cosine projection appropriate to its receiving plane. Its spectral quantity $E_\lambda$ has units $\mathrm{W\,m^{-2}\,nm^{-1}}$. A directional radiance, horizontal irradiance and irradiance at the eye are therefore distinct optical inputs. Throughout the transfer calculation, the instrument and target act on the same input $X_\lambda$, which denotes either the chosen radiance average or irradiance on a specified plane. Angular information is required to connect different receiving geometries [28]. The spectral comparison uses an approximate SQM response and an ideal response proportional to the photopic function; deployment uses the characterised response and calibration of the actual device. Published calibrations for SQM and TESS-W units provide the separate radiometric examples in section 2.4. An SQM magnitude $m$ is first converted to the linear signal belonging to that instrumental response. If the reference magnitude $m_r$ corresponds to calibrated signal $y_r$ in the same geometry,

$$y = y_r \exp[-0.4\ln(10)(m - m_r)]. \tag{2}$$

The pair $(m_r, y_r)$ supplies the absolute scale. The manufacturer’s nominal expression $108000 \times 10^{-0.4m}\ \mathrm{cd\,m^{-2}}$ documents its display convention [29]. Transfer from SQM response to photopic or other spectral weightings additionally depends on the source spectrum and response functions [30]. Keeping $y_r$ explicit preserves that dependence. Magnitude interval endpoints reverse order when transformed to linear signal; for small independent errors, a magnitude standard uncertainty $u(m)$ contributes approximately $0.4\ln(10)u(m)$ to relative signal uncertainty. Wider or asymmetric bounds use equation (2) directly.

For a spectral shape $f$ and amplitude $a$, write $X_\lambda = af(\lambda)$. Let $s$ denote the integration kernel of the target, including any required photometric or photon conversion. Eliminating the common amplitude gives

$$Q_s = yC_s(f), \qquad C_s(f) = \frac{\int f(\lambda)s(\lambda)\,\mathrm{d}\lambda}{\int f(\lambda)r(\lambda)\,\mathrm{d}\lambda}, \tag{3}$$

with a positive denominator. The normalisation of $f$ cancels, and the units of $C_s$ are target units divided by instrumental units. For the ideal photopic comparator, $y$ already has photometric units and its coefficient for its own target is one. A representative measured spectrum can thus supply a coefficient for a continuous photometric record. Its usefulness depends on the stability and environmental coverage of the spectral relationship. Comparing coefficients from radiance and irradiance spectra can reveal differences in spectral composition, while each operational conversion remains attached to its own geometry. The distinction between energy and photon conventions is incorporated before integration. For a dimensionless relative response $s_0$ specified per incident photon, the kernel expressed in the energy domain is $s_0(\lambda)\lambda_m/(hc)$, where $\lambda_m = 10^{-9}\lambda$ when the tabulated wavelength is in nanometres. The two forms are

$$Q_s^E = \int s_0(\lambda)X_\lambda(\lambda)\,\mathrm{d}\lambda, \qquad Q_s^P = \int s_0(\lambda)\frac{\lambda_m}{hc}X_\lambda(\lambda)\,\mathrm{d}\lambda. \tag{4}$$

Energy weighted and photon weighted integrals retain distinct physical units. For irradiance, these are W $m^{-2}$ and photons $s^{-1}$ $m^{-2}$, respectively; radiance adds $sr^{-1}$ to the denominator. Photon conversion is applied once within the integration kernel, while response functions published on an energy basis retain that convention. Absolute receptor catch additionally depends on optical collection and angular acceptance. Human photopic values use the official CIE function over 360–830 nm [6, 10, 13], scotopic quantities use 380–780 nm [7, 10], and CIE S 026 melanopic calculations use the specified energy based response over 380–780 nm [8, 9]. The prescribed D65 normaliser expresses melanopic equivalent daylight illuminance on the same receiving plane [11–13]:

$$E_{\mathrm{mel}}^{\mathrm{D65}} = \frac{E_{\mathrm{mel}}}{K_{\mathrm{mel}}^{\mathrm{D65}}}, \qquad K_{\mathrm{mel}}^{\mathrm{D65}} = 0.00132621318911359\ \mathrm{W\,lm^{-1}}. \tag{5}$$

In this terminology, daylight refers to the D65 reference illuminant; equivalent daylight illuminance is also meaningful for nocturnal observations. The melanopic daylight efficacy ratio is its ratio to photopic illuminance. Table 1 sets out the eight optical targets and their wavelength supports. The complete response profiles and support summaries appear in supplementary figures S22 and S23, with response conventions detailed in section S2. Different animal measurements can share a computational integration procedure while retaining distinct experimental meanings.

The animal definitions preserve the provenance of their response functions. The Culex pipiens target uses photon weighting based on dark adapted whole eye electroretinography [31], restricted to 380–650 nm after original curve normalisation. Hyla cinerea contributes a scotopic optomotor response [32]; its available stimulus convention is unresolved, so the 450–650 nm weighting is reported as a formal energy index. The Strix aluco behavioural threshold measurements were made at equal quantum intensity [33], motivating the principal photon weighted quantity over 450–600 nm. Its earlier energy weighting remains a separate comparison.

The Drosophila Rh5 and Rh6 quantities use isolated electroretinographic responses measured with isoquantal flashes [34]. Mean raw profiles are normalised within their original source windows and then restricted to 380–550 nm and 450–700 nm, respectively. This order matters: it differs from averaging separately normalised animals. These definitions provide reproducible weighted optical inputs without assigning a common physiological effect scale to the five animal responses. Complete sourcing and support restrictions appear in supplementary section S2.

Table 1. Primary observer definitions. Supports specify the optical quantities used in the analysis.

| Observer | Experimental basis | Support (nm) | Optical quantity |
| --- | --- | --- | --- |
| Human photopic | CIE $V$; energy | 360–830 | lx or $\mathrm{cd\,m^{-2}}$ |
| Human scotopic | CIE $V'$; energy | 380–780 | Scotopic lx or $\mathrm{cd\,m^{-2}}$ |
| Human melanopic | CIE S 026; energy | 380–780 | $\mathrm{W\,m^{-2}}$ or $\mathrm{W\,m^{-2}\,sr^{-1}}$ |
| *Culex pipiens* | Whole eye electroretinography; photon | 380–650 | Weighted photon irradiance or radiance |
| *Hyla cinerea* | Optomotor threshold; formal energy index | 450–650 | Weighted $\mathrm{W\,m^{-2}}$ or $\mathrm{W\,m^{-2}\,sr^{-1}}$ |
| *Strix aluco* | Behavioural threshold; photon | 450–600 | Weighted photon irradiance or radiance |
| *Drosophila* Rh5 | Isolated electroretinography; photon | 380–550 | Restricted photon irradiance or radiance |
| *Drosophila* Rh6 | Isolated electroretinography; photon | 450–700 | Restricted photon irradiance or radiance |

Photon irradiance has units photons $\mathrm{s^{-1}}$ $\mathrm{m^{-2}}$; photon radiance adds $\mathrm{sr^{-1}}$. The historical owl energy index is a separate comparator.

## 2.2 Spectral data and construction sets

The astronomical benchmark uses the DESI DR1 sky spectral catalogue at its native 0.08 nm interval [35, 36]. Of 9,176 catalogue entries, 8,121 satisfy the retained geometry and metadata criteria, including solar altitude at or below −18 degrees and pointing altitude at or above 30 degrees. Selecting the earliest eligible exposure from each observing night, followed by the declared spectral quality checks without replacement, produces 372 nights. Construction uses NIGHT modulo five in {2,3,4} and evaluation uses {0,1}. The recorded NIGHT modulo five partition assigns 221 nights to construction and 151 to excluded evaluation. Coefficient fitting, channel selection and the original spectral cone use the construction subset. Catalogue surface brightness is converted to $\mathrm{W\,m^{-2}\,sr^{-1}\,nm^{-1}}$ using the source unit convention. The computed channels compare instrumental responses on the same measured spectra; the catalogue’s astronomical and angular provenance remains attached to them.

The SQM model is reconstructed over 380–840 nm from published characterisation [4]. Human photopic integration extends to 360 nm. Six negative flux samples in four nights, between 360.48 and 361.36 nm, are projected to zero for nonnegative spectral construction. Comparing this treatment with integration of the raw values gives a maximum relative photopic change of $7.05 \times 10^{-10}$; the other primary targets are unchanged. Human CIE kernels are tabulated in standard air wavelengths, whereas DESI spectra use vacuum wavelengths. We evaluate the kernels at the corresponding standard air coordinates using Ciddor’s relation [37], retaining source flux density and integration measure per vacuum nanometre. Linear interpolation inserts transformed support endpoints. The largest change relative to nominal coordinate alignment is approximately 0.135 per cent. The archived separate reconstruction from the original FITS spectra and official CIE tables reproduced all selected human integrals within a maximum relative difference of $1.56 \times 10^{-15}$. Historical animal wavelength media are less completely documented and are treated with nominal alignment in the reported quantities.

Table 2. Nocturnal spectral collections and their distinct roles in the study.

| Collection | Retained sample | Spectral role | Amplitude and geometry |
| --- | --- | --- | --- |
| DESI construction | 221 nights | Coefficient fitting, band choice and spectral cone | Catalogue radiance |
| DESI evaluation | 151 excluded nights | Excluded astronomical comparison | Catalogue radiance |
| External nocturnal | 13 means; 8 site nights | Independent spectra and grouped augmentation | Calibrated horizontal irradiance |

The two DESI subsets sum to 372 nights.

Independent nocturnal comparison uses calibrated downwelling irradiance from Spitschan and colleagues, with the corrected publisher data [38, 39]. Averaging each wavelength within the retained sessions precedes channel normalisation. The 13 session means span eight site nights: three rural and five city nights. Evening and morning sessions from the same night remain grouped. Solar altitude is at or below −18 degrees throughout; the rural subset additionally requires lunar illuminated fraction below 0.3, while the city subset includes all phases. The processed 280–840 nm spectra have units $\mathrm{W\,m^{-2}\,nm^{-1}}$ on a horizontal plane. Their source processing, including dark correction, treatment of negative samples and diffuse calibration, provides the physical basis for absolute examples. Instrumental channels are calculated from these spectra.

We additionally retain the SKYSPECTRA daylight data [40, 41] as a transfer stress test on common 380–780 nm support. Its computed reference response integrals examine spectral relationships across illumination regimes; they are not daytime measurements by SQM or TESS-W. The nocturnal collections in table 2 provide the principal environmental evidence.

Environmental decisions were analysed retrospectively under a timestamped plan. The original 221 construction nights and the excluded 151 DESI nights retain their distinct roles. External augmentation either excludes the entire evaluated night or excludes its site, so sessions from one night are never counted as independent sites. The enlarged 234 shape family is an additional declared model and is not evaluated as independent validation on the spectra introduced into it. Lunar regime exclusions probe a further kind of environmental support. Detailed selection and separation records appear in the supplement.

The new source comparison uses publicly accessible FORS1 night sky spectra from Cerro Paranal [42]. Eligibility, selection and support checks precede target evaluation (section S8.7). These radiance spectra complement the irradiance comparison without changing its receiving geometry. The photopic target and base are not evaluated where 360 nm coverage is unavailable.

## 2.3 Estimation, compatible intervals and channel design

The historical fixed coefficient is the geometric mean of the construction coefficients, appropriate to squared logarithmic loss. We retain it and add the constant fitted to absolute logarithmic loss, $C_{A,s} = \exp\{\mathrm{median}_j[\log C_{j,s}]\}$. Each construction row is one night and receives equal weight. This comparison aligns the constant with the loss used to select supplementary channels while preserving the original numerical reference. Seven ideal energy bands of width 100 nm have lower edges at 380, 430, 480, 530, 580, 630 and 680 nm. They form a controlled candidate bank, rather than commercial filter transmissions. For base signal $y$ and supplementary signal $z$, both regression specifications use

$$\log(Q_s/y) = a_s + b_s \log(z/y), \qquad \hat{Q}_s = y \exp(a_s)(z/y)^{b_s}. \tag{6}$$

The interval analysis uses a nonnegative cone of construction spectra. Local adaptation augments that cone with external nocturnal session shapes while excluding every session from the evaluated site night. The historical coefficient fitted using other nights at the same site is retained as a separate local comparator. These designs preserve dependence within a night and describe adaptation at represented sites; the excluded DESI nights and independent nocturnal collection retain their original evaluation roles. Let the admissible spectra be $X = \sum_j x_j \phi_j$, with nonnegative atoms $\phi_j$ and coefficients $x_j \geq 0$. Define $B_{ij} = \int r_i \phi_j \, \mathrm{d}\lambda$ and $q_{sj} = \int s \phi_j \, \mathrm{d}\lambda$, including all dimensional constants in the kernels. For channel bounds $y_- \leq Bx \leq y_+$, compatible target endpoints are

$$Q_- = \min_{x \geq 0} q_s^{\mathsf{T}} x, \qquad Q_+ = \max_{x \geq 0} q_s^{\mathsf{T}} x, \qquad y_- \leq Bx \leq y_+. \tag{7}$$

Within a finite nonnegative spectral family, compatibility amounts to finding every mixture that reproduces the bounded channel observations. Target extrema are obtained by linear programming. A single channel constrains only a response weighted combination of wavelengths; a supplementary channel can distinguish previously compatible mixtures. Exact recovery is possible when the target has the relevant response identity on the admitted family. Figure 3 illustrates how the compatible interval changes for a representative construction spectrum, while the accompanying optimisation extends that statement across all admissible observations.

$$\hat{Q}_s = \sqrt{Q_- Q_+}, \qquad K = \sqrt{Q_+/Q_-}. \tag{8}$$

For positive endpoints, the geometric midpoint minimises the worst multiplicative error and the resulting factor K measures conditional interval width. Uniform recovery takes the largest such factor over the admitted observation domain. Both are distinct from an estimator's realised discrepancy against an independent spectral reference, and from experimentally characterised precision or probabilistic uncertainty [43]. These distinctions define the interpretation of every reported tolerance.

A requested factor $T \geq 1$ is supported conditionally when $K \leq T$. The accepted estimates then lie in $[Q_+/T, TQ_-]$, which also permits a check of the actual representable estimate. Exactly zero targets, intervals reaching zero with positive upper endpoint, unbounded targets and incompatible observations have separate states. In the reported primary interval experiment, each calculated channel receives bounds of ±2 per cent. Factors 1.05, 1.10, 1.25 and 1.50 are optical recovery scenarios, with no assigned biological safety threshold. Compatibility, interval width, containment of a spectral reference and actual point error are retained as distinct outcomes. To connect the conditional calculation to measurement design, consider the full coefficient cone $\mathbb{R}_+^n$, strictly positive target vector $q_s$, and nonnegative selected channel rows that collectively observe every atom. Identically zero rows are removed. Channel $i$ has bounds $(1 - \varepsilon_i)z_i \leq b_i^\mathsf{T} x \leq (1 + \varepsilon_i)z_i$, where $0 \leq \varepsilon_i < 1$, and all combinations within those separate bounds are admitted. This rectangular set is an uncertainty model, not a probability distribution. Put $\rho_i = (1 + \varepsilon_i)/(1 - \varepsilon_i)$. Two mixtures share a possible observation exactly when their signals satisfy both pairwise inequalities below:

$$\begin{aligned}
\Gamma_s(D) = \max_{u,v \geq 0} \quad & q_s^\mathsf{T} u \\
\text{subject to} \quad & q_s^\mathsf{T} v = 1, \\
& b_i^\mathsf{T} u \leq \rho_i b_i^\mathsf{T} v, \quad b_i^\mathsf{T} v \leq \rho_i b_i^\mathsf{T} u \quad (i \in D).
\end{aligned} \tag{9}$$

The assumptions of positivity, coverage and unrestricted amplitude make this programme finite and attained. Its optimum equals the largest compatible target interval ratio over feasible nonzero observations. Consequently, the best uniform multiplicative factor among all estimators is $K_s^*(D) = \sqrt{\Gamma_s(D)}$, attained pointwise by equation (8). Primal and dual inequalities give independently checkable lower and upper bounds, with standard linear programming duality supplying equality at the optimum [44]. The derivations and exact controls appear in supplementary sections S4.1–S5.1. For a common positive bound $\varepsilon$, write $\rho = (1 + \varepsilon)/(1 - \varepsilon)$. The compatible proportional pair $u = \rho v$ gives $\Gamma_s(D) \geq \rho$. Moreover,

$$\Gamma_s(D) = \rho \quad \Leftrightarrow \quad q_s = B(D)^\mathsf{T} a \text{ for some } a \geq 0. \tag{10}$$

The seven candidate bands are ideal 100 nm energy responses, not commercial filter specifications. Every subset is evaluated for both base responses, the two spectral families, eight target definitions and declared observation bounds. Separate primal and dual calculations, with repaired and exact certificates where required, establish minimum cardinalities and tied alternatives (sections S4–S7). The supplementary information retains the complete 16,384 case nominal search, endpoint certificates, reconstruction witnesses and controls on dependence among measured and derived channels.

## 2.4 Calibration examples and sensitivity analysis

The transfer in equation (3) can start from a characterised TESS-W, an SQM or another calibrated photometer. We examine this connection using the published laboratory constants for two TESS-W units and two SQM-LU-DL units [5]. For a corrected output frequency $\nu = f_{\text{out}} - f_D$ and a gain $G$ belonging to the instrument’s normalised response, the adapter is

$$y = G\nu, \qquad Q_s = G\nu C_s(f). \tag{11}$$

Table 3. Uncertainty and sensitivity budget for the defined optical quantities.

| Component | Evidence or scenario | Interpretation in this study |
| --- | --- | --- |
| Source spectrum and wavelength | Source calibration; native DESI sampling; CIE air coordinates; inserted endpoints | Source reconstruction checks numerical preparation. It does not convert source calibration uncertainty into a measured bound. |
| Gain and zero point | Published gain standard uncertainties of 4.92–5.37%; separate AB model zero point | Calibration evidence belongs to the named units. The ±2% rectangle is a declared design condition. |
| Common and channel errors | Rectangular bounds 0–10%; common correction gain ±2, ±5%; forward offsets ±2% | Shared gain preserves colour ratios. Generating an offset observation is distinct from enlarging the inverse bound. |
| Response and bandwidth | Band shifts ±2, ±5 nm; widths 90/110 nm; SQM shifts ±2 nm and tilts ±5% | Matched and unrecognised scenarios are separate; perturbations are illustrative characterisation tests. |
| Spectral support | SQM model 380–840 nm; supports for each target in table 1 | Extension requires numerical responsivity and source spectra over the additional support. |
| Biological definition | Published stimulus basis and mean response normalisation | Optical indices retain their own experimental meaning; uncertainty in individual curves is not inferred from a mean. |
| Environment and geometry | 221 construction nights; 13 sessions/8 external nights; grouped adaptation | Family discrepancy and receiving geometry are evaluated separately from interval width. |

Instrument calibration, deterministic observation bounds, uncertainty of response shape, source representation and biological target definitions enter different parts of this problem (table 3). The ±2 per cent rectangle defines a design scenario rather than the measured uncertainty of a particular device. Supplementary sections S7–S9 retain the extended sensitivity grid and its associated operational decisions.

Here $f_D$ is the dark frequency; the argument of $C_s$ remains the spectral shape used in equation (3). To separate calibration from spectral transfer, we construct a spatially uniform field with the AB reference spectral shape, scaled to $m_{\text{AB}} = 20$. Each unit supplies its own reference radiance $L_{r,\text{AB}}$, giving $y = 10^{-8} L_{r,\text{AB}}$ and $\nu = y/G$. A target divided by its value in the unscaled reference field consequently equals $10^{-8}$ for every unit. This calculation uses published calibration constants, rather than observations of a new night sky. The reference spectrum and spatial uniformity are part of its definition. The published standard uncertainties are retained separately from the bounded scenarios used in the interval analysis. We also translate the reported coefficient ranges into a uniform recovery requirement. If $R_s$ is the maximum coefficient divided by its minimum across the 372 reported shapes, the full nonnegative cone generated by those shapes has the single channel factor

$$K_s^* = \sqrt{\rho R_s}, \qquad \rho = \frac{1 + \varepsilon}{1 - \varepsilon}. \tag{12}$$

To test response uncertainty without breaking dependence among channels, we admit finite correlated wavelength states of −2, 0 and +2 nm for the model SQM response and each supplementary band. The ideal photopic base remains fixed. A separate common gain correction lies between 0.98 and 1.02 alongside the independent ±2 per cent observation rectangle. Robust compatibility is the union over permissible states and gains. Uniform calculations compare all ordered state pairs; the resulting factors measure the ambiguity of an unknown instrument state, rather than the largest uncertainty for several known instruments.

A practical decision is based on compatibility, requested interval width and available evidence about the deployment environment. One rule reports an estimate whenever the conditional factor meets the specified tolerance. A more selective rule also requires environmental representation in the declared measurement geometry; other outcomes return a wider interval or abstention. Target reference values are reserved for evaluation and do not enter either rule. The complete decision logic is documented in section S8.

The executable workflow combines preserved integrated response operators, certified finite programmes, group aware external comparisons and reproducible plotting. Codex contributed to parts of the computational workflow; the analytical verification levels are documented in the supplementary information, and the author retains responsibility for all calculations, interpretation and reporting. New spectral measurements and third party raw data acquisition are distinct from the processed input reproductions reported here.

## 3. Results

### 3.1 Matched broadband observations and observer-specific contrasts

The measured spectral comparison in figure 2 demonstrates why the distinction between an instrumental reading and an observer weighted quantity matters. Two nocturnal DESI spectral shapes were selected as the extremes of the melanopic to SQM coefficient in the descriptive collection of 372 nights and rescaled to the same calculated SQM model signal. Their melanopic radiances differ by a factor of 1.734, while the restricted Rh5 quantity differs by a factor of 2.006. Because the spectra were recorded under different lunar conditions, this comparison characterises nocturnal spectral diversity rather than attributing the contrast solely to artificial illumination.

The descriptive coefficient catalogue quantifies how widely these differences can vary. Across the same 372 nights, the maximum to minimum ratios for SQM model transfer are 1.621 for photopic, 1.466 for scotopic and 1.734 for melanopic quantities. Restricted Rh5 spans a factor of 2.175; the other animal quantities have their own documented ranges and conventions. The ideal photopic base is exact for its own target, while other observer weightings can vary more widely under that base response. Figure S16 and table S14 retain all individual distributions, including the historical Strix energy comparator. Coefficient spread describes spectral variability, not the accuracy achieved by adding a measurement.

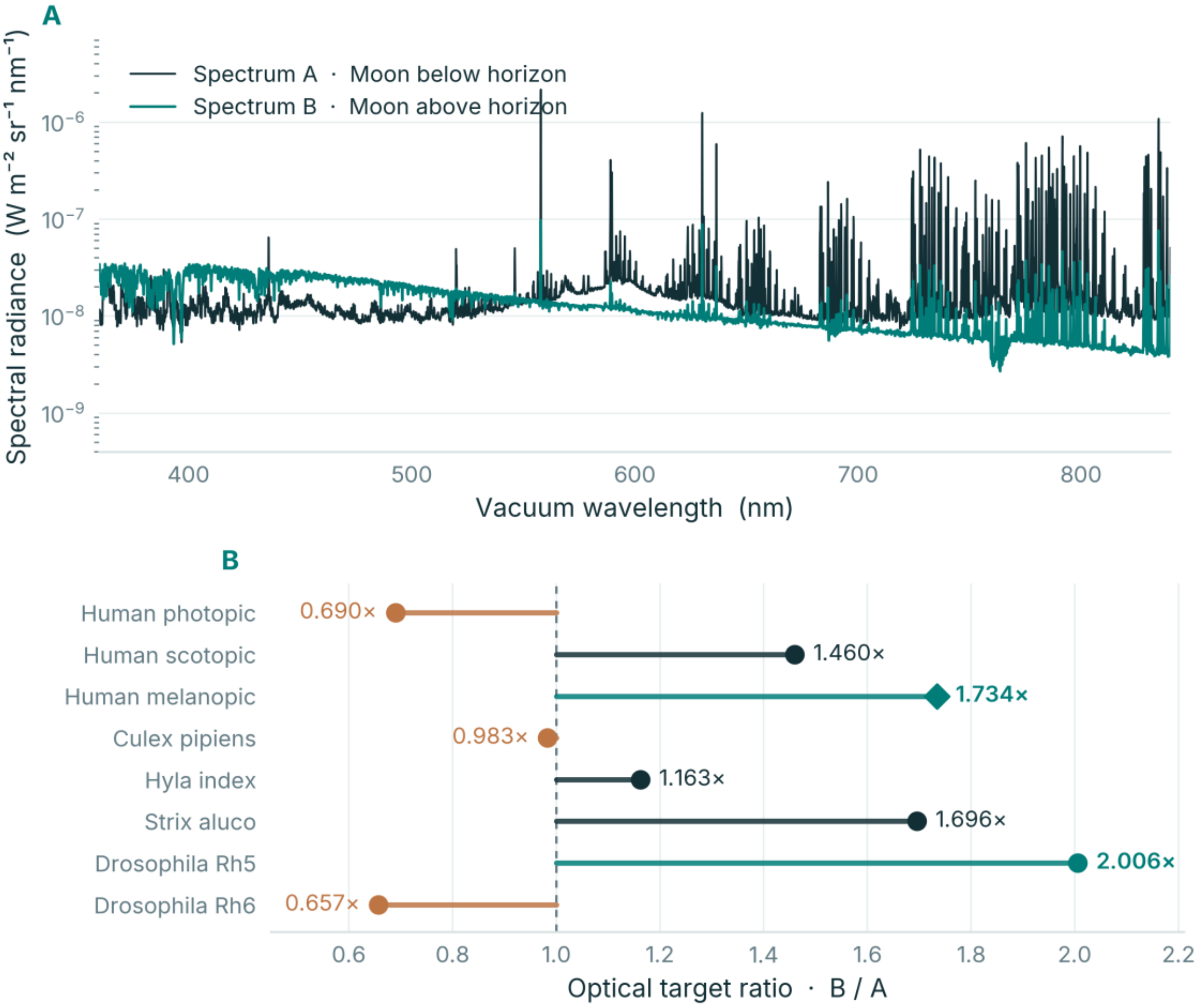

Figure 2. Two measured nocturnal spectral shapes rescaled to the same calculated SQM signal. (a) DESI spectra A and B are shown at the common modelled SQM AB magnitude of 20. Their different lunar conditions contribute natural nocturnal light, so the comparison does not isolate artificial illumination. (b) Ratios of eight separately defined optical quantities for spectrum B relative to A. The melanopic radiance ratio is 1.734 and the restricted Rh5 ratio is 2.006. The spectra were selected from all 372 descriptive nights rather than from an independent predictive test.

### 3.2 Certified minimum supplementary measurements

Before evaluating entire channel banks, figure 3 shows the information added by one supplementary observation. The same family of measured construction spectra permits a range of target values under an SQM observation; a calculated 430–530 nm channel reduces those compatible intervals to an observer dependent extent. This observation specific example provides the geometric interpretation of the uniform recovery calculations that follow.

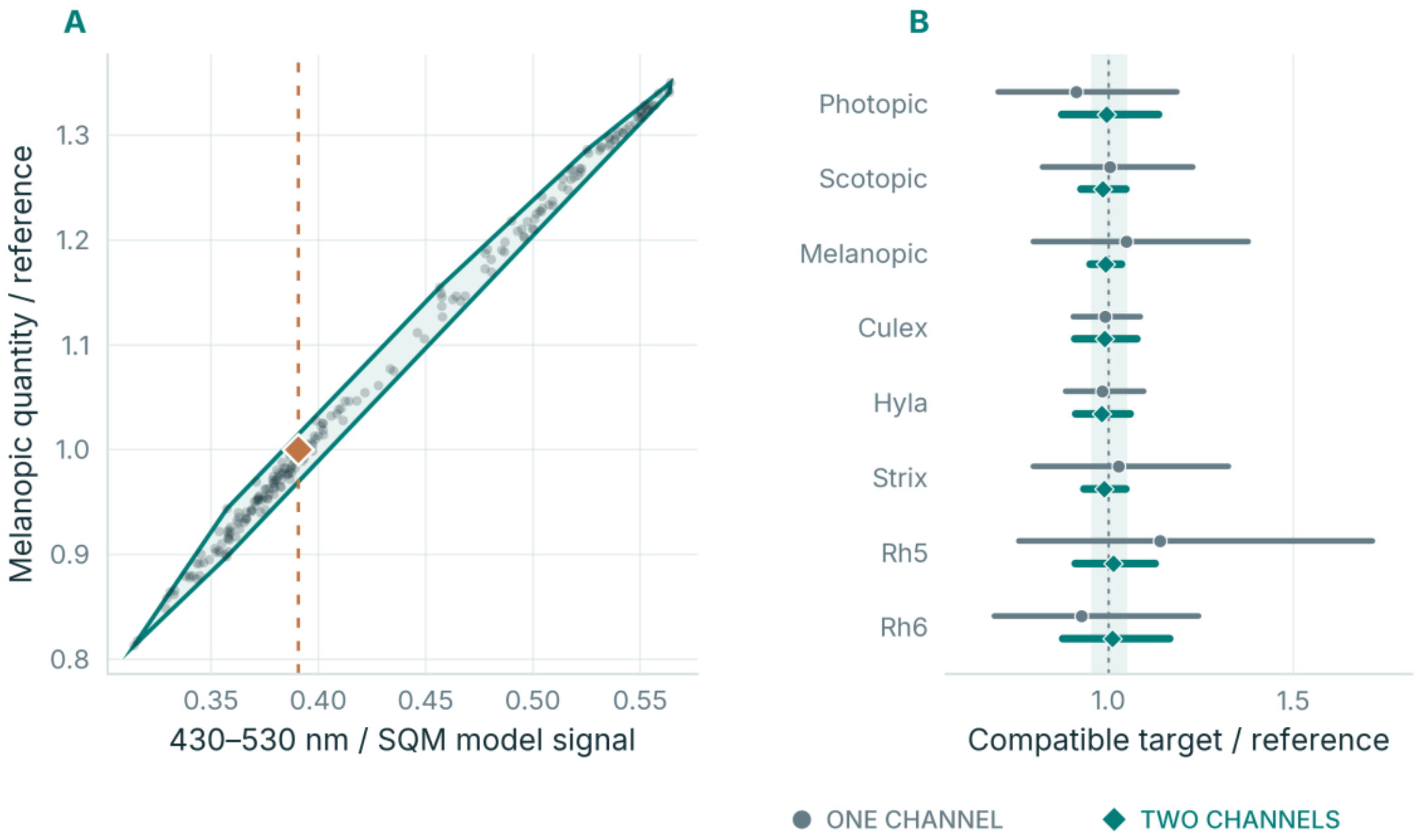

Figure 3. Compatible recovery from a spectral family. (a) Convex hull of target and supplementary signal projections from the 221 DESI construction shapes after unit SQM normalisation. (b) Eight target intervals for a representative construction atom using the SQM model alone or together with a calculated 430–530 nm band; both use independent ±2 per cent deterministic signal bounds. Markers show geometric midpoints. The intervals describe observation specific mathematical compatibility, not external transfer.

Certified minimum design turns a recovery tolerance into an explicit measurement requirement. Across all 128 subsets of seven ideal candidate bands, the original 221 shape family meets factor 1.05 for all eight targets under independent ±2 per cent signal bounds with five additional bands for the SQM model base or four for the ideal photopic base. The corresponding worst factors are 1.048606619 and 1.048773108. Primal and dual evidence excludes every smaller design within the declared bank. Figure 4 and table 4 present the minimum choices; the complete channel identities and certificates appear in S7.7.

Increasing the admitted spectral family from 221 to 234 shapes changes the guaranteed requirement. The enlarged family attains a best factor of approximately 1.0581 even when all seven candidate bands are included. For a tolerance of 1.10, four additional SQM bands or three ideal photopic bands suffice in this enlarged family; at 1.25 one addition suffices with either base. These are design decisions for the declared spectral families and ideal channel bank, not universal performance claims for every filter or deployed photometer.

The target selection also matters. The three human reference quantities together require three additional SQM channels at factor 1.05, or two under the ideal photopic base, in both admitted families. Melanopic recovery on the original family is supported by the 430–530 nm addition alone, whereas the enlarged family requires two additions. The full eight quantity catalogue retains the formal Hyla index separately from the experimentally anchored animal definitions. This makes the scientific objective and the associated evidence part of the measurement specification.

Observation bounds impose their own resolution floor. With exact signals, the complete original catalogue requires four SQM additions or three photopic additions at factor 1.05; under ±1 per cent bounds the same counts apply. At ±2 per cent, five and four are required. At ±5 per cent, the minimum rectangular signal factor is approximately 1.051315 before any spectral ambiguity is considered. These calculations describe how available signal information and desired tolerance interact, not measured uncertainty values for individual commercial instruments.

Table 4. Minimum added channels for the complete catalogue at ±2 per cent. Add one base channel for the total; parentheses count tied minimum subsets. Insufficiency refers to the stated seven band bank.

| Family | Base | T = 1.05 | T = 1.10 | T = 1.25 |
| --- | --- | --- | --- | --- |
| 221 shapes | SQM | 5 (1) | 3 (2) | 1 (4) |
| 221 shapes | Photopic | 4 (1) | 3 (3) | 1 (2) |
| 234 shapes | SQM | Insufficient | 4 (6) | 1 (3) |
| 234 shapes | Photopic | Insufficient | 3 (2) | 1 (2) |

At common ±2 per cent rectangular bounds, $\rho = 51/49$ and the uniform signal bound floor is 1.020204. A factor 1.05 requirement leaves a further margin for spectral discrimination. At ±5 per cent, the floor is 1.051315. In general, a necessary condition for factor $T$ is $\varepsilon \leq (T^2 - 1)/(T^2 + 1)$; for $T = 1.05$, the bound is $41/841 = 0.048751486\ldots$. These are consequences of the exact model rather than characterised SQM uncertainty specifications. The ideal photopic target reaches the floor directly. Other targets reach it when their atom responses are nonnegative combinations of the chosen measurement rows. Within the complete descriptive family of 372 spectra, the secondary calculation makes the dependence on the observer explicit (supplementary figure S1, lower panel). At $\varepsilon = 0.02$, the best uniform factor for restricted Rh6 is approximately 1.123 with the ideal photopic response and 1.341 with the SQM model. For melanopic transfer the ordering reverses, with factors 1.637 and 1.343, respectively. Across all eight targets, restricted Rh5 sets the largest factors: 1.916 for the ideal photopic response and 1.505 for SQM. A factor 1.10 requirement is supported for the photopic self target and for SQM transfer to *Culex* within this full family. These decisions remain unchanged throughout the rounding envelopes. The factors describe uniform recovery over the entire admitted cone, rather than median prediction errors or conditional recovery on the excluded nights.

For the actual construction operators, the paired criterion distinguishes the seven candidate bands according to the measurement objective (figure S8). For SQM at ±2 per cent rectangular bounds, the historical 430–530 nm band has a largest factor of 1.154558 across the eight targets, set by Rh6. The 380–480 nm alternative reduces the largest factor to 1.143868, set by *Strix*. This improvement in the least well recovered target changes the melanopic factor from 1.045917 to 1.122075. The band preferred for average prediction and for melanopic recovery therefore differs from the band preferred for the largest factor across targets. For the ideal photopic base, 430–530 nm is preferred under all three objectives considered. Its largest factor is 1.119878 and its melanopic factor is 1.040652; the 380–480 nm alternative gives 1.157650 and 1.135376. These design results within the admitted family coexist with the different external containment of the two base instruments. A smaller uniform factor on admitted mixtures and a more representative family are separate requirements for conditional recovery. Across all 112 paired comparisons, the maximum primal dual objective difference is $3.57 \times 10^{-13}$. The saved witnesses and residuals support this floating point verification level.

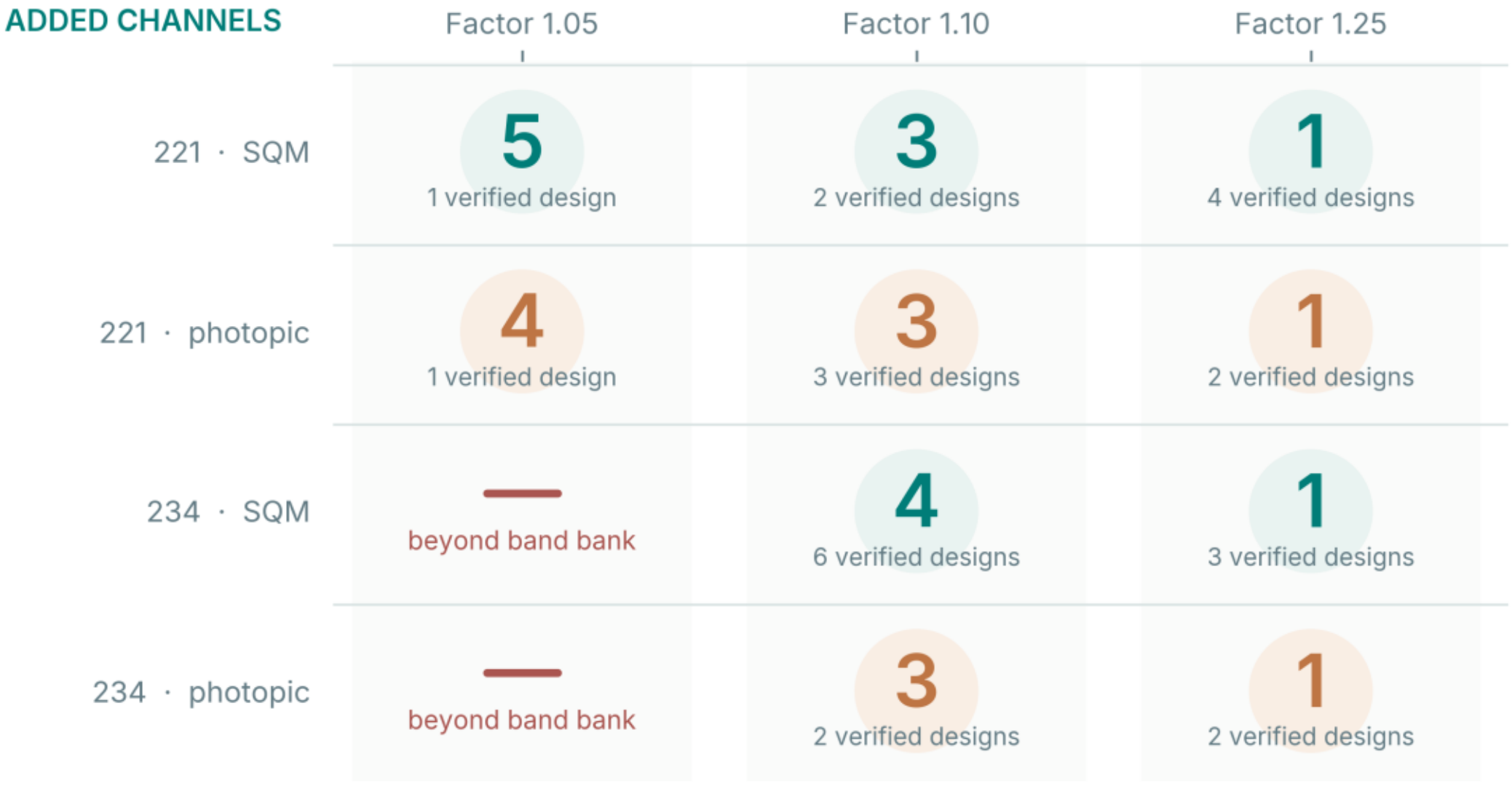

| ADDED CHANNELS | Factor 1.05 | Factor 1.10 | Factor 1.25 |
| --- | --- | --- | --- |
| 221 · SQM | 5<br>1 verified design | 3<br>2 verified designs | 1<br>4 verified designs |
| 221 · photopic | 4<br>1 verified design | 3<br>3 verified designs | 1<br>2 verified designs |
| 234 · SQM | —<br>beyond band bank | 4<br>6 verified designs | 1<br>3 verified designs |
| 234 · photopic | —<br>beyond band bank | 3<br>2 verified designs | 1<br>2 verified designs |

Figure 4. Certified minimum number of supplementary ideal 100 nm channels for the complete eight target catalogue. Rows compare two base response models and two admitted spectral families; columns give the uniform multiplicative tolerance. Large numbers are additional measured channels, excluding the base. The sublabels count all tied minimum designs. Blank decisions at factor 1.05 identify a requirement beyond the specified seven band bank for the 234 shape family. All decisions use illustrative independent ±2 per cent signal bounds and independently checked certificates.

Selecting a single band depends on the quantity to be protected. For the complete original catalogue at ±2 per cent, the SQM 380–480 nm band minimises the largest recovery factor at 1.143868, with Strix as the limiting target. The 430–530 nm option instead gives the tighter melanopic factor, 1.045917 rather than 1.122075. Removing restricted Rh6 from the catalogue changes the preferred band by a very small margin, approximately 0.000279 in the all target factor. These results show why a design chosen for melanopic exposure need not coincide with one chosen for uniform recovery across multiple observers (section S7.6).

The same comparison on the broader 234 shape family retains 380–480 nm as the single band minimising the largest SQM factor, while that factor rises from 1.143868 to 1.177019. Such a change quantifies the additional spectral possibilities included in the guarantee. Competing band rankings, representative extremal mixtures and all changes under the defined response scenarios remain available in supplementary figures S7 and S8.

### 3.3 Independent nocturnal evidence and environmental support

A reliable environmental interpretation needs more than a narrow conditional interval. With complete site exclusion, ideal photopic plus calculated 430–530 nm observations produce melanopic intervals meeting factor 1.05 in six of thirteen external irradiance sessions. Four of those six midpoint estimates lie farther than that factor from their measured spectral references. These counts represent eight site nights at two sites and are reported as descriptive evidence, not as a population error rate. Figure 5 shows all sessions and keeps incompatible records visible.

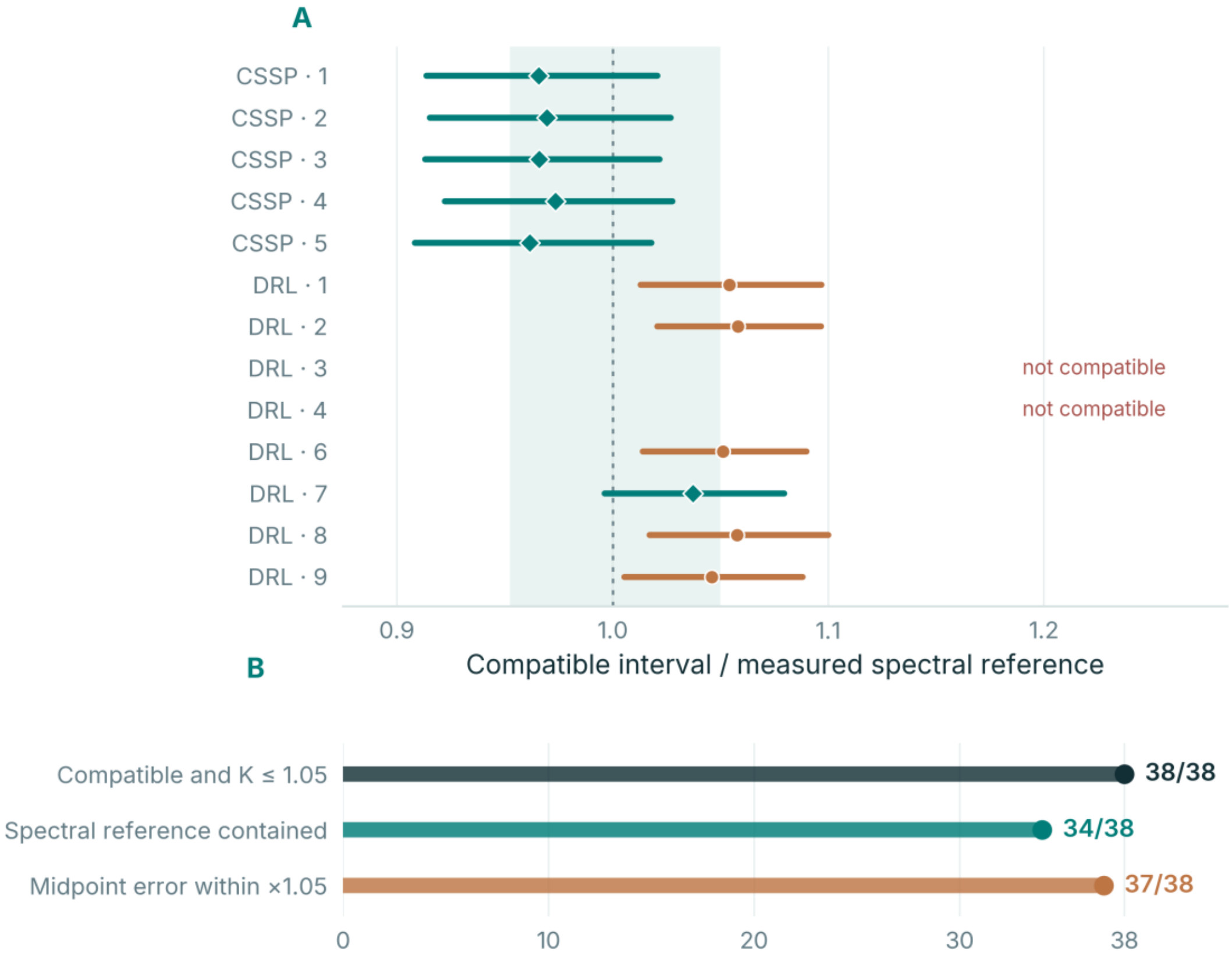

Figure 5. Environmental evidence is evaluated separately from mathematical interval width. (a) Reference normalised melanopic intervals for thirteen external nocturnal irradiance session means under complete site exclusion, using the ideal photopic plus calculated 430–530 nm responses. The shaded region spans the reciprocal factor tolerance 1.05; noncompatible sessions retain their positions. (b) The distinct qualified FORS1 directional radiance comparison at Paranal comprises 38 selected nights with the model SQM plus calculated 430–530 nm band. Counts report compatibility and factor 1.05 acceptance, spectral reference containment and midpoint error. These different receiving geometries are not pooled.

The Cerro Paranal FORS1 collection provides a separate directional radiance comparison. Of 163 eligible unfiltered 300V spectra, the earliest record on each of 38 observing nights was selected under fixed source criteria. With SQM plus a calculated 430–530 nm channel, all 38 melanopic cases are compatible and meet conditional factor 1.05. Thirty four spectral references lie inside the corresponding intervals; one geometric midpoint exceeds factor 1.05 relative to its reference, reaching 1.0640. This qualified comparison retains the source's documented, unquantified second order spectral contamination and tests a new radiance source rather than field accuracy for a calibrated two channel instrument.

On 151 previously excluded DESI nights, adding the 430–530 nm channel reduces the median conditional melanopic factor from 1.315 to 1.043 with the SQM base. Of 151 records, 150 are compatible and 149 reference targets lie within their intervals; every compatible midpoint is within factor 1.05 of its spectral reference. The ideal photopic base also gains information from the added channel, with median factor 1.039. Different observer targets benefit by different amounts, so complete target decisions are retained in table S20 rather than pooled into one overall accuracy claim.

The independent irradiance sessions reveal the complementary role of spectral family support. For SQM plus 430–530 nm, eleven of thirteen cases are compatible and all eleven melanopic references are contained, with maximum midpoint discrepancy 1.0394. The analogous photopic pair has eleven compatible cases but six contained references, and four midpoint discrepancies exceeding factor 1.05. Admitting other nights at represented sites expands the SQM family: twelve of thirteen sessions become compatible, all twelve melanopic references are contained and the median interval factor widens to 1.0513. At factor 1.10 all twelve compatible cases meet the conditional target. The exercise links interval width, environmental representation and actual reference agreement without confusing their meanings.

Table 5. Matched melanopic prediction comparisons for the SQM response.

| Construction fit | DESI median factor | DESI mean absolute log error | External median factor | External mean absolute log error |
| --- | --- | --- | --- | --- |
| Geometric constant | 1.12351 | 0.12066 | 1.13960 | 0.15164 |
| Absolute log median constant | 1.08193 | 0.11284 | 1.07582 | 0.09405 |
| Historical regression using two channels | 1.00405 | 0.00499 | 1.02429 | 0.02230 |
| Absolute log regression using two channels | 1.00373 | 0.00500 | 1.02428 | 0.02230 |

DESI: 151 excluded nights. External: 13 session means from eight site nights. All parameters use the 221 construction nights only; both regressions use the retained 430–530 nm band. Mean absolute log errors are unweighted across session means here; the text gives the comparison with equal weight per night. Medians for all targets, 95th percentiles, maxima, individual errors and grouped summaries are supplied in the data and code supplement.

### 3.4 Response-state robustness and reporting

Robustness calculations extend the certification to uncertain instrumental states. On the original 221 shape family, the SQM model with an added 380–480 nm band gives a complete catalogue factor of 1.1439 with its nominal response, 1.1474 with an unknown member of the finite response set and 1.1706 when the shared correction gain is also unknown. The maximum across separately known responses is 1.1465 and does not account for ambiguity between states. With all seven additions, the corresponding factors are 1.0452, 1.0539 and 1.0752. Figure 6 makes these distinct mathematical conditions visible; none is assigned as a measured hardware tolerance.

This additional instrumental information changes which estimates meet a requested reporting tolerance. Under the SQM model with calculated 430–530 nm observations, eleven of thirteen external melanopic sessions are compatible with the original construction family. At factor 1.05, the nominal width rule accepts all eleven, whereas the robust rule requires a wider interval. At factor 1.10, all eleven compatible sessions meet both rules and contain their independent reference values. These comparisons describe the same tested spectra under two declared inference models.

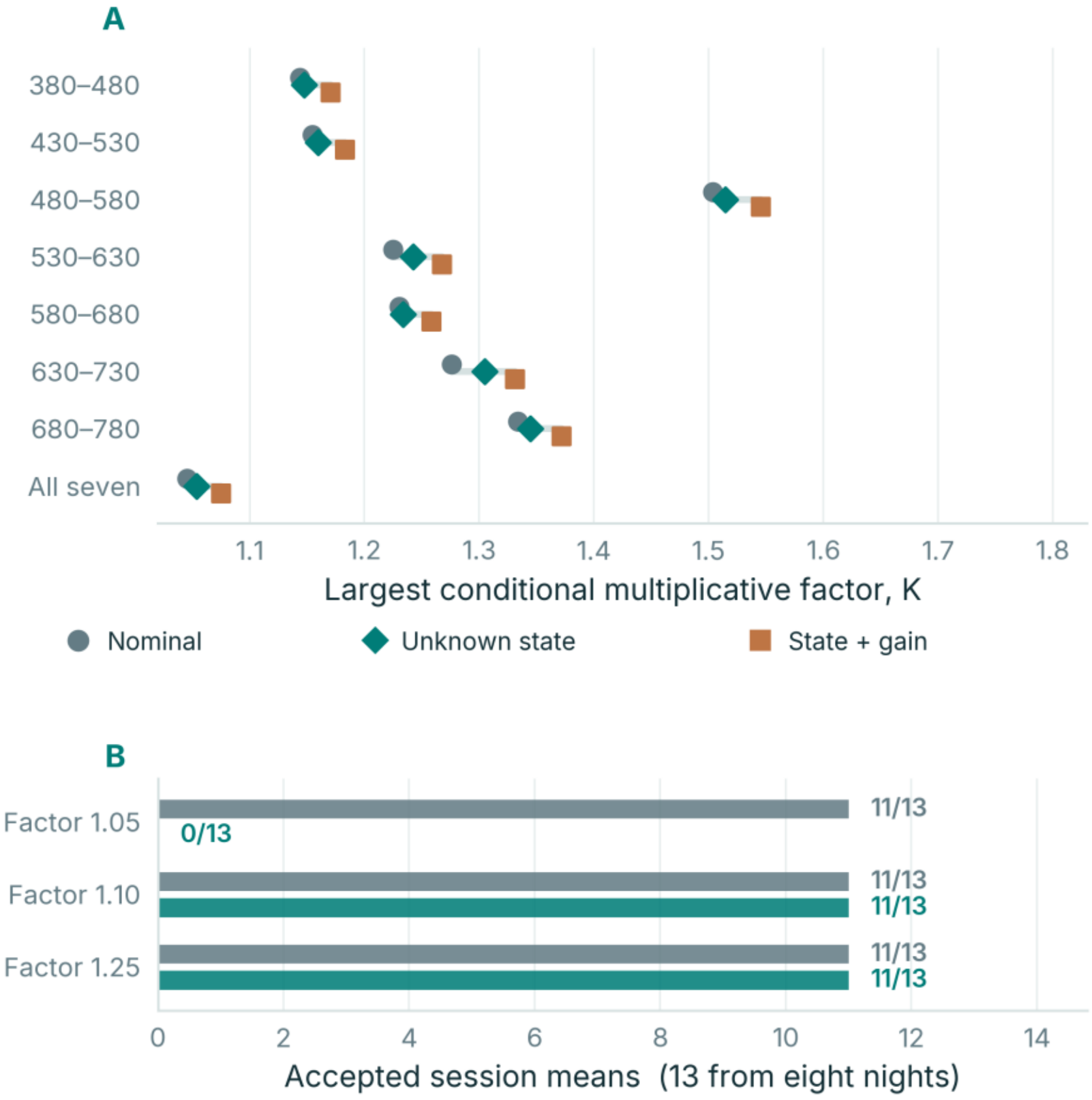

Figure 6. Instrument response uncertainty changes certified information and the reporting decision. (a) Maximum conditional factor across all eight optical targets for individual bands and the full seven band set, under nominal SQM response, an unknown state among −2, 0 and +2 nm shared shifts, and additional common gain uncertainty within [0.98, 1.02]. Every case includes the same illustrative independent ±2 per cent channel bounds. (b) Melanopic acceptance among thirteen external sessions with SQM plus calculated 430–530 nm at factors 1.05, 1.10 and 1.25. These are defined computational conditions, not measured hardware specifications.

When the wider 234 shape family is adopted, the single 380–480 nm SQM design rises from nominal factor 1.1770 to 1.2089 under the joint robust specification. The seven band factor becomes 1.0811. The preferred single added band is stable across the particular finite states tested, while the attainable tolerance reflects the uncertainty model. Its practical value lies in making instrument characterisation an explicit input to reporting precision.

## 3.5 Dimensional and operational examples

A calibrated irradiance example connects these intervals to familiar physical quantities. DRL session 1 has ideal photopic illuminance 0.0766099 lx and melanopic daylight efficacy ratio 0.587759, yielding melanopic equivalent daylight illuminance 0.0450282 lx. The same horizontal spectrum gives melanopic irradiance $5.97169 \times 10^{-5}$ W $m^{-2}$ and scotopic illuminance 0.119847 lx. For CSSP session 1, the corresponding photopic and melanopic equivalent quantities are 0.000890060 and 0.000594810 lx. Culex and Strix photon weighted quantities retain their distinct supports and cannot be interpreted as a common biological effect scale. Table S21 contains the complete dimensional examples and source conventions. The corresponding radiance illustration is given in figure S17. It preserves all eight dimensional quantities for the same pair of spectral shapes under the explicit model magnitude convention, with a separate scale and physical unit for each target.

The DRL case also supplies a worked reporting decision. Using the 221 shape construction family, calculated ideal photopic and 430–530 nm signals, and illustrative ±2 per cent bounds, we compare each compatible interval with the target obtained from the independent full spectrum. Table 6 reports the interval endpoints, geometric midpoint factor and reference agreement separately.

Table 6. Conditional melanopic recovery for DRL session 1 under illustrative ±2 per cent rectangular observation bounds. The spectral reference is $5.971694 \times 10^{-5}$ W $m^{-2}$. The final column compares the geometric midpoint with that reference, separately from K.

| Calculated observation | Melanopic interval ($10^{-5}$ W $m^{-2}$) | K | Reference contained? | Midpoint / reference |
| --- | --- | --- | --- | --- |
| Ideal photopic only | 5.33231–13.9667 | 1.618414 | Yes | 1.445131 |
| Photopic + 430–530 nm | 6.04980–6.54577 | 1.040183 | No: below | 1.053789 |

The calculated additional band contracts the DRL melanopic interval from a single channel factor of 1.618414 to 1.040183. The tighter conditional interval therefore meets the requested factor 1.05 for spectra in the admitted family. The measured spectral reference lies just below the new interval and the midpoint differs by a factor of 1.053789. This worked case isolates the distinct value of spectral resolution and environmental representation; detailed endpoint and gain sensitivity checks are available in S11.

A broader admitted family built from other nights at the represented sites contains the DRL melanopic reference and gives factor 1.059580, supporting a 1.10 interval statement. The adopted Strix photon target similarly gains reference containment under other night augmentation, with factor 1.094879. These values refer to horizontal downwelling irradiance and explicitly defined optical indices. The accompanying reporting rule can use the stronger evidence to decide which interval to publish, while reserving biological consequences for separate experiments.

# 4. Discussion

## 4.1 Optical quantities from photometric records

The central advance is a quantitative measurement specification linking a calibrated broadband observation to a declared optical target, spectral family, instrumental response and bounded uncertainty. It determines the complete compatible target interval and certifies which supplementary measurements are sufficient for a requested tolerance. This extends a single transfer coefficient into a documented recovery procedure while retaining the original meaning of each instrument signal. A directional SQM measurement supports a directionally averaged radiance; horizontal or eye level irradiance requires the corresponding receiving geometry and angular information. Published SQM and TESS-W calibration examples illustrate how this common principle enters radiometric use.

## 4.2 Environmental representation and conditional recovery

Four diagnostics give environmental recovery its practical interpretation. Compatibility asks whether the admitted spectra reproduce the readings. Conditional width quantifies ambiguity among those spectra. Reference containment tests an independently acquired spectrum against that interval, and realised error assesses the proposed point estimate. Their separation is a useful result in itself: a mathematically narrow interval can coincide with an external reference outside it, making environmental representation visible rather than implicit. Simplified aerosol scattering assumptions can also introduce systematic bias into predicted night sky brightness [45].

The thirteen external irradiance sessions preserve their grouping into eight nights at two sites. Excluding an entire night measures adaptation from other available nights; excluding an entire site poses the more demanding transfer question. The selected Paranal records add a qualified directional radiance source without treating irradiance and radiance observations as interchangeable. These comparisons indicate how a supported reporting rule can distinguish a portable estimate from an interval requiring broader environmental evidence.

### 4.3 Target selection and measurement design

A measurement design should follow the target question. The 430–530 nm channel contributes strong information for melanopic recovery, whereas 380–480 nm minimises the largest SQM recovery factor over the complete eight target catalogue under the original ±2 per cent specification. Both decisions are correct for their distinct objectives. Certified selection also accounts for channel complementarity: a pair of measurements can together distinguish spectra even when their individual improvements are modest. The finite exhaustive search provides a transparent design standard, with more efficient verified pair constraints available for larger candidate collections (sections S4–S7).

Extremal mixtures give the numerical optimum a spectral interpretation. Additional bands constrain selected wavelength ranges while unobserved ranges can continue to distinguish an observer target. The DRL comparison adds the environmental counterpart: factor 1.0402 within the construction family coexists with reference discrepancy 1.0538. Reporting both is necessary to understand what the certification establishes and where new representative spectra will extend its application. The small band ranking margin after excluding Rh6 is retained explicitly rather than used as a general claim of superiority.

Characterised multichannel photometers provide a practical route to implement this method. TESS-4C distinguishes raw measured bands from synthetic reported quantities [46], and compact multichannel biological photometry has been demonstrated with the AS7341 platform [20]. The relevant information consists of the actual response kernels, calibration, shared uncertainty and receiving geometry. A calculated difference from existing readings retains their dependence; a separately acquired optical channel can provide an independent constraint. The interval framework accommodates these distinctions and offers an instrument neutral way to choose the response combination for a particular observer or research question. Source response, detector drift, angular sensitivity, temperature and temporal sampling remain explicit inputs in a deployed measurement budget.

When the response state is uncertain, competing spectral mixtures can produce the same reported channels under different instrument states. Comparing those states jointly gives a broader but meaningful certified interval. The finite shift alternatives and continuous shared gain used here are deliberately defined stress conditions; individually characterised hardware and additional field observations will enable application specific budgets. This positive distinction between model assurance and physical deployment is essential for reproducible metrology.

## 4.4 Biological interpretation and reusable exposure records

The human and animal response functions provide reproducible optical coordinates when their experimental meanings remain attached. Whole eye electroretinography, behavioural thresholds and isolated receptor measurements describe different systems; common photon units alone do not make their measured sensitivities physiologically equivalent. Rh5 and Rh6 are defined on restricted wavelength supports, and Hyla remains a formal energy index until its stimulus convention is established. Such explicit definitions make observer weighted optical input available for subsequent physiological and ecological research without reinterpreting an optical calculation as an effect threshold.

The evidence tier analysis makes those definitions transparent before channel selection. Human standard functions, experimentally supported animal response curves and the formal Hyla index remain distinct. Strix uses the original equal quantum measurement convention, with the energy weighting retained as a separate comparison. The DRL animal example undergoes the same compatible interval and environmental reference tests as the human example, providing a consistent measurement logic while respecting the different biology. Taxon specific environmental assessment provides a further context for these optical definitions [47]. Its ecological interpretation requires the relevant response model; the present measurement analysis establishes the optical quantity and its supported recovery range.

The next experiment follows directly from the established quantities: simultaneous measurements from characterised broadband and supplementary physical channels, alongside calibrated spectra at independent construction and evaluation sites. Matching wavelength support, instrumental response, observation correlations and receiving geometry will extend the spectral evidence available to certify recovery. These experiments can provide optical exposure coordinates for species focused biological studies and environmental monitoring.

## 4.5 Implications for environmental monitoring and measurement standards

The results suggest three connected levels of nocturnal measurement. At the first, accessible calibrated broadband instruments produce long spatial and temporal records, each valid in its native instrumental quantity and receiving geometry. Their existing value is preserved through response characterisation, calibration history and ageing corrections [48].

At the second level, a specified human or animal optical target can be obtained as an estimate or compatible interval when representative spectra and calibrated response kernels are available. Supplementary channels are selected for the defined target, error budget and tolerance. The original broadband record remains traceable while the new report expresses the additional spectral information supported by the observations. Urban spectroscopy documents the changing spectral composition of artificial skyglow [49].

At the third level, ecological exposure studies and measurement standards require the intended quantity at the actual receiving surface and geometry. Angular response, wavelength support, calibrated error budgets and environmental representation then become part of the reporting specification. Such a technology neutral approach can support more biologically informative nocturnal monitoring without equating spectral optical input with an organism's observed response. Ecological dose response studies supply complementary evidence [50].

## 5. Conclusion

This study establishes a certified route from calibrated broadband photometry to compatible human and animal optical quantities. Within the original 221 spectrum construction family, five additional ideal SQM model bands or four additional ideal photopic bands meet a uniform factor of 1.05 for eight defined targets under illustrative independent ±2 per cent signal bounds. A 234 shape family raises the best factor obtainable with the seven candidate additions to approximately 1.0581. The design calculations thus quantify the information required by both the target definition and the admitted nocturnal spectral diversity.

Environmental comparisons show how these conditional guarantees should be used. Under complete site exclusion, six of thirteen melanopic sessions meet a conditional factor 1.05 with an ideal photopic and calculated 430–530 nm design, and four of those midpoint estimates differ from spectral references by more than the requested factor. A worked DRL spectrum gives compatible factor 1.0402 alongside reference discrepancy 1.0538. Keeping compatibility, interval width, reference containment and realised error separate enables scientifically transparent reporting that broadens intervals or abstains when the environmental evidence calls for it.

The work therefore provides a foundation for an ambitious next measurement programme: deploy physically characterised broadband and supplementary channels with calibrated spectra across separate nocturnal environments. Recording instrument response, angular geometry, wavelength support, correlation and calibration traceability will make the established recovery criteria directly testable in the field. The resulting observer weighted optical inputs can then be connected to independent biological investigations and to measurement standards that recognise the diversity of nocturnal sensory systems.

## Acknowledgements and declarations

The author thanks the researchers who made environmental spectra and biological response measurements available for reuse. The spectral support restrictions, wavelength treatment, normalisation and preprocessing applied here are described in the methods and supplementary information. DESI data are used under CC BY 4.0 and the DR1 catalogue and release paper are cited [35, 36].

This research used data obtained with the Dark Energy Spectroscopic Instrument (DESI). DESI construction and operations is managed by the Lawrence Berkeley National Laboratory. This material is based upon work supported by the U.S. Department of Energy, Office of Science, Office of High Energy Physics, under Contract No. DE AC02–05CH11231, and by the National Energy Research Scientific Computing Center, a DOE Office of Science User Facility under the same contract. Additional support for DESI was provided by the U.S. National Science Foundation (NSF), Division of Astronomical Sciences under Contract No. AST-0950945 to the NSF’s National Optical Infrared Astronomy Research Laboratory; the Science and Technology Facilities Council of the United Kingdom; the Gordon and Betty Moore Foundation; the Heising Simons Foundation; the French Alternative Energies and Atomic Energy Commission (CEA); the Secretary of Humanities, Science and Technology of Mexico (Secihti); the Ministry of Science and Innovation of Spain (MICINN), and by the DESI Member Institutions: www.desi.lbl.gov/collaborating institutions. The DESI collaboration is honored to be permitted to conduct scientific research on I’oligam Du’ag (Kitt Peak), a mountain with particular significance to the Tohono O’odham Nation. Any opinions, findings, and conclusions or recommendations expressed in this material are those of the author(s) and do not necessarily reflect the views of the U.S. National Science Foundation, the U.S. Department of Energy, or any of the listed funding agencies.

**Funding and contributions.** This research received no specific grant from any funding agency in the public, commercial or not for profit sectors. Héctor Antonio Solano Lamphar contributed conceptualisation, methodology, software, formal analysis, investigation, data curation, visualisation, writing and project administration.

**Competing interests**. The author declares no financial competing interests; professional scientific committee service is described in the acknowledgements.

**Ethics.** The study reuses optical data and published biological response measurements. It reports computational analysis and introduces no new human or animal experiment.

**Data availability.** An author-reviewed numerical companion contains processed integrated operators, certified exhaustive designs, finite robustness tests, environmental case records, biological convention sensitivity, dimensional examples, plotting code and execution logs. It reproduces results from archived processed inputs without reacquiring all third-party original spectra. Public release of source-derived arrays and adaptations is conditional on the source-specific rights described in the accompanying release record; affected material will be deposited only after those rights are resolved. The numerical evidence does not constitute newly acquired field or biological measurements.

# Supplementary Information

Supplementary information for: One Reading, Many Observers: Certified Optical Recovery for Light Pollution Research

Héctor Antonio Solano Lamphar

Centro de Investigación en Ciencias de Información Geoespacial (CentroGeo), Mexico City, Mexico

Correspondence: lamphar@gmail.com | ORCID: 0000-0002-4685-8243

Definitions, proofs, source provenance, calibrated optical responses, full channel-design certificates, environmental comparisons, sensitivity analyses and dimensional worked examples supporting the article.

This document develops the assumptions and numerical evidence behind the main article: the distinct spectral collections; eight observer-specific target conventions; compatible interval theory and exact certificates; complete finite channel selection; response-state robustness; and group-aware transfer analyses. Twenty-three supplementary figures, full tables and reproducible inputs connect each statement with its source. The detailed daylight material is a separate domain stress test of calculated reference-response integrals, not daytime SQM or TESS-W instrument measurements.

## Contents

# S1 Sources, selection and environmental provenance

This section specifies the provenance, wavelength coordinates, receiving geometries and independent sampling units of each spectral source. It distinguishes the construction nights, descriptive observations, external sessions and qualified FORS1 comparison before any numerical result is interpreted.

## S1.1 Spectral collections and sampling units

The DESI DR1 sky catalogue contains 9,176 exposures and 7,781 vacuum wavelength samples at 0.08 nm spacing from 360 to 982.4 nm [1, 2]. The archived geometry and metadata rule admits 8,121 exposures. Solar altitude is at most −18 degrees and pointing altitude at least 30 degrees. Selecting the first eligible exposure within each observing NIGHT yields 372 spectra. The construction set comprises 221 nights with NIGHT modulo five in {2,3,4}; the 151 evaluation nights have residues {0,1}. These labels are fixed before coefficient fitting and channel selection. Each selected night contributes one statistical unit. The restriction to 360–840 nm retains the native 6,001 samples for the primary response model.

The corrected nocturnal irradiance collection supplies 13 session means at each wavelength from eight site nights over 280–840 nm [3, 4]. A session mean is a spectral observation, while its site night identifies the shared environmental unit. External plots and data retain all sessions and their night groups. Local augmentation excludes the complete evaluated site night, admitting other nights at represented sites together with the DESI construction spectra. This design evaluates local adaptation with grouped exclusion. It does not establish transfer to a site absent from the adaptation data.

The daylight comparison contains 1,799 shapes: Beijing 437 spectra from four dates, Granada 1,334 from 217 dates and Singapore 28 from thirteen dates [5, 6]. All comparisons use the common 380–780 nm interval. Within each location, dates receive equal total weight; spectra within a date share that weight. Granada contains archived unit Euclidean norm vectors, so its coefficients describe shapes rather than absolute irradiance. Singapore documentation supports absolute horizontal irradiance. Counts of spectra and dates therefore accompany the summaries, and daylight coefficients retain their own common spectral window.

## S1.2 The two worked spectra

Spectrum A is zero based operator row 174, NIGHT 20211025, EXPID 106015 and catalogue row 3863. Its lunar altitude is −18.999835 degrees, illuminated fraction 0.752868 and lunar separation 86.1251 degrees. Solar altitude is −20.574369 degrees, pointing altitude 52.6494 degrees, azimuth 344.5462 degrees and airmass 1.25682. Spectrum B is row 61, NIGHT 20210328, EXPID 82602 and catalogue row 1510. Lunar altitude is 13.699237 degrees, illuminated fraction 0.996789 and separation 65.3667 degrees; solar altitude is −18.563743 degrees, pointing altitude 58.1806 degrees, azimuth 167.7688 degrees and airmass 1.16959. The complete source metadata, including timestamps, are in worked_pair_environment.json.

The pair represents the smallest and largest melanopic to SQM coefficients in the descriptive set of 372 spectra. A belongs to evaluation and B to construction. This selection supplies an optical demonstration rather than an excluded predictive test. Its contrast includes differing natural illumination and viewing conditions and is not attributed exclusively to artificial lighting. On the common display convention $m_{AB,model} = 20$, spectrum A retains its peak of $2.1711282 \times 10^{-6}$ W m$^{-2}$ sr$^{-1}$ nm$^{-1}$ at 557.92 nm. Figure 2 preserves the native samples with a logarithmic radiance axis; the plotted amplitudes are rescaled model examples, not the original absolute observations.

### S1.3 Source identity and redistribution

Source identifiers, retrieval addresses, licences, archive checksums and the selection fields are recorded in the accompanying provenance files. The released discrete operators are bitwise projections of the original certified arrays, not regenerated integrations. The public numerical archive omits third party source collections and response files whose redistribution terms require separate access. Their retrieval recipe and source reconstruction code identify the corresponding verification level. Section S12 describes the reproduction from processed inputs route and the route using the full source data separately.

## S2 Response definitions, dimensions and calibration

This section defines every calibrated instrumental and observer-specific target quantity, including its dimensional units, receiving geometry, response normalisation, photon or energy convention and wavelength support. Published adapters and modelled filters retain distinct evidence levels.

### S2.1 Optical quantities and target conventions

For a fixed receiving geometry, $X_\lambda$ denotes spectral radiance in $\mathrm{W\,m^{-2}\,sr^{-1}\,nm^{-1}}$ or irradiance in $\mathrm{W\,m^{-2}\,nm^{-1}}$. The instrument and target act on this same quantity. With nonnegative instrumental response $r$ and target kernel $s$,

$$y = \int r X_\lambda \, \mathrm{d}\lambda, \qquad Q = \int s X_\lambda \, \mathrm{d}\lambda, \qquad C(f) = \frac{\int s f \, \mathrm{d}\lambda}{\int r f \, \mathrm{d}\lambda}, \qquad Q = y C(f). \tag{S1}$$

The denominator is positive and $X_\lambda = af$ has a common spectral shape. Normalisation of $f$ cancels; the absolute scale of $y$ comes from calibration, not from normalising the response plot. A normalised angular radiance average uses $A(\Omega)$ with $\int A \, \mathrm{d}\Omega = 1$ and $A$ in $\mathrm{sr^{-1}}$. Irradiance uses the cosine projection on a stated hemisphere and receiving plane. Spectral transfer preserves these geometrical choices.

For a response $s_0$ defined per incident photon, the kernel in the energy domain is $s_0(\lambda)\lambda_m/(hc)$, where $\lambda_m = 10^{-9}\lambda$ for wavelengths tabulated in nanometres. The integral still uses $\mathrm{d}\lambda$ in nanometres. The SI constants are $h = 6.62607015 \times 10^{-34}\ \mathrm{J\,s}$ and $c = 299792458\ \mathrm{m\,s^{-1}}$. Photon irradiance has units $\mathrm{photons\,s^{-1}\,m^{-2}}$ and photon radiance adds $\mathrm{sr^{-1}}$. An action spectrum expressed on an energy basis, including the CIE melanopic function, is integrated directly in that published convention [7, 8, 9, 10, 11]. For the ideal photopic comparator, the signal already has photometric units, so the transfer coefficient for its own target equals one.

The animal definitions are experimentally heterogeneous. *Culex pipiens* uses a whole eye electroretinographic response obtained with a controlled photon stimulus [12]; its peak normalisation of the complete source curve is retained when restricting integration to 380–650 nm. *Hyla cinerea* supplies a scotopic optomotor threshold, retained as a formal energy index over 450–650 nm because the available record does not resolve the stimulus basis [13]. The equal quantum convention in Martin’s *Strix aluco* experiment supports the primary photon target over 450–600 nm [14], with the earlier energy index retained separately. The isolated *Drosophila melanogaster* responses use mean raw electroretinographic profiles, then peak normalisation of the complete source curve, then restrictions of 380–550 nm for Rh5 and 450–700 nm for Rh6 [15]. Those restrictions define optical quantities and do not redefine the complete biological response.

For atoms $\phi_j \geq 0$, let $X = \sum_j x_j \phi_j$, $x_j \geq 0$, with $B_{ij} = \int r_i \phi_j \, \mathrm{d}\lambda$ and $q_j = \int s \phi_j \, \mathrm{d}\lambda$. Then $Bx$ is the observation vector and $q^{\mathsf{T}} x$ is the target. All dimensional constants enter before matrix formation. A response identity on these atom vectors is an identity on the admitted family; it is not automatically an identity between wavelength functions for every possible spectrum. Table S1 collects the notation used in the proofs.

Table S1. Notation for the analytical recovery problem.

| Symbol | Definition |
| :---: | --- |
| $X_\lambda$ | Spectral radiance or irradiance in one declared receiving geometry |
| $r_i, s$ | Instrumental and target integration kernels, including dimensional constants |
| $\phi_j, x_j$ | Nonnegative spectral atom and its nonnegative coefficient |
| $B_{ij}, q_j$ | Instrumental and target integrals on atom $j$ |
| $z, \varepsilon_i$ | Observed vector and relative rectangular channel bound |
| $\rho_i, R$ | $(1 + \varepsilon_i)/(1 - \varepsilon_i)$ and its diagonal matrix |
| $Q_-, Q_+$ | Compatible lower and upper target endpoints |
| $\Gamma, K^*$ | Largest compatible target ratio and best uniform factor $\sqrt{\Gamma}$ |
| $T$ | Requested multiplicative error factor |
| $\alpha, \beta, \eta$ | Dual variables and certified upper bound |

## S2.2 Calibrated SQM and TESS-W adapters

### S2.2.1 Published inputs and the constructed reference field

Tables 1 and 2 of Bará, Tapia and Zamorano [16] supply the four unit calibrations transcribed in table S2. The gain $G$ converts net output frequency to a radiance weighted by the instrument’s full spectral response and averaged over its angular acceptance. That response includes the detector and optical elements and is normalised to unity at its maximum. Its gain belongs to the same normalisation. The publication reports one standard uncertainty for each parameter; those values remain standard uncertainties here. They are not substituted for deterministic signal bounds.

Table S2. Published calibration constants for the four individual photometers.

| Instrument and unit | $G$ | $L_{r,\mathrm{AB}}$ | $ZP_{\mathrm{AB}}$ |
| --- | --- | --- | --- |
| TESS-W stars3 | $(1.22 \pm 0.06) \times 10^{-6}$ | $521.8 \pm 7.8$ | $21.58 \pm 0.06$ |
| TESS-W stars222 | $(1.16 \pm 0.06) \times 10^{-6}$ | $516.9 \pm 7.8$ | $21.62 \pm 0.06$ |
| SQM-LU-DL 2370 | $(1.51 \pm 0.08) \times 10^{-6}$ | $433.9 \pm 7.9$ | $21.15 \pm 0.06$ |
| SQM-LU-DL 2747 | $(1.49 \pm 0.08) \times 10^{-6}$ | $415.4 \pm 7.9$ | $21.12 \pm 0.06$ |

Source: Bará, Tapia and Zamorano (2019), tables 1 and 2. Values after $\pm$ are one standard uncertainty. Units are $\mathrm{W\,m^{-2}\,sr^{-1}\,Hz^{-1}}$ for $G$, $\mathrm{W\,m^{-2}\,sr^{-1}}$ for $L_{r,\mathrm{AB}}$ and $\mathrm{mag_{AB}\,arcsec^{-2}}$ for the zero point. These are published unit calibrations, not specifications assigned to every device in either family.

For a measured frequency $f$ and its dark correction $f_D$, the adapter retains

$$y = G(f - f_D), \qquad C_s(\phi) = \frac{\int s\phi \, \mathrm{d}\lambda}{\int r\phi \, \mathrm{d}\lambda}, \qquad Q_s = yC_s(\phi). \tag{S2}$$

We use $\phi$ for the spectral shape in this section to distinguish it from frequency $f$. The absolute reference magnitude convention gives $y = L_{r,\mathrm{AB}}10^{-0.4m_{\mathrm{AB}}}$. For a reference field with the same shape and geometry as the AB definition, let $Q_{s,0}$ be its target at zero magnitude. Then

$$C_s(\phi_{\mathrm{AB}}) = \frac{Q_{s,0}}{L_{r,\mathrm{AB}}}, \qquad \frac{Q_s}{Q_{s,0}} = \frac{G(f - f_D)}{L_{r,\mathrm{AB}}} = 10^{-0.4m_{\mathrm{AB}}}. \tag{S3}$$

The numerical example specifies $m_{\mathrm{AB}} = 20$ and an angularly uniform field with the AB reference spectral shape. Thus every instrument recovers $Q_s/Q_{s,0} = 10^{-8}$, although its band radiance and frequency differ. Table S3 gives the calculated values. This identity applies to any target with finite positive reference integral; it neither assigns an absolute biological sensitivity nor evaluates a new environmental spectrum. Spatial uniformity removes differences in angular averaging for this example. A heterogeneous sky requires the angular response to remain part of the transfer.

Table S3. Calculated reference field examples using the published unit calibrations.

| Instrument and unit | Band radiance ($\mu\mathrm{W\,m^{-2}\,sr^{-1}}$) | Net frequency (Hz) | $100u(G)/G$ (%) |
| --- | --- | --- | --- |
| TESS-W stars3 | 5.218 | 4.277 | 4.92 |
| TESS-W stars222 | 5.169 | 4.456 | 5.17 |
| SQM-LU-DL 2370 | 4.339 | 2.874 | 5.30 |
| SQM-LU-DL 2747 | 4.154 | 2.788 | 5.37 |

The example specifies a uniform field with the AB reference spectral shape at $m_{\mathrm{AB}} = 20$. All units give $Q_s/Q_{s,0} = 10^{-8}$ with the corresponding reference coefficient. Frequencies are calculations from rounded calibration inputs. The final column describes the published gain component; it is not the uncertainty of the constructed frequency or a hard signal bound.

For stars3 and SQM unit 2370, the coefficient ratio under this reference is $433.9/521.8 = 0.8315447\ldots$. Multiplying the stars3 band signal by that ratio gives the signal associated with the SQM reference band. This is a check on consistent normalisation. For another spectral shape, both target and instrumental integrals must be evaluated in that shape, and the coefficient ratio generally changes.

### S2.2.2 Calibration conventions and numerical precision

The zero point calculated from the rounded inputs is $ZP_{\mathrm{AB}} = 2.5\log_{10}(L_{r,\mathrm{AB}}/G)$, with gain and radiance expressed in the stated SI units and frequency in Hz. A displayed magnitude requires the zero point of that display convention. Where the published frequency relation applies, $m_{\mathrm{AB}} = m_{\mathrm{display}} + ZP_{\mathrm{AB}} - ZP_{\mathrm{display}}$. The adapter therefore accepts either an explicitly AB magnitude or a display magnitude accompanied by its documented zero point. It does not interpret every SQM or TESS display as an AB scale.

The four calculated central zero points are 21.57786, 21.62237, 21.14603 and 21.11320. Their differences from the published two decimal values are assessed using the displayed precision of both $G$ and $L_{r,\mathrm{AB}}$. In each case, the propagated last digit interval overlaps the published zero point’s last digit interval. The calculation preserves the published values rather than replacing them with more apparently precise calibration constants. These rounding intervals are bookkeeping enclosures, separate from the reported standard uncertainties.

The ratios $u(G)/G$ are 0.04918, 0.05172, 0.05298 and 0.05369. They describe the gain component for the four calibrated units. Frequency measurement, dark correction, spectral transfer and angular acceptance contribute according to their own characterisation. Correlations between calibration parameters must accompany a complete propagation; the reference example does not assume that $G$ and $L_{r,\mathrm{AB}}$ are statistically independent. A value of $u(G)/G$ is not a hard bound, and these standard uncertainties are therefore kept separate from the $\pm 2$ and $\pm 5$ per cent rectangular scenarios elsewhere in the study.

Table S4. Evidence and requirements for transferring the procedure to other photometric systems.

| System | Evidence used in this article | Information for an application |
| --- | --- | --- |
| SQM | Original spectral comparison; secondary uniform bounds; published calibrations of two units. | Response and calibration of the actual unit, spectral evidence and receiving geometry. |
| TESS-W | Executed adapter using two published unit calibrations and a constructed AB reference field. | Complete numerical response for the chosen unit; representative spectra for target coefficients or intervals. |
| TESS-4C | Developer documentation of measured bands and a synthetic green quantity; exact dependence control. | Responses and joint uncertainty of the physical channels; derivation and dependence of calculated outputs. |
| AS7341 platform | Published application of compact multichannel sensing to biological photometry. | Optics, complete channel responses, dark signal, integration settings, geometry and a signal budget for the intended light regime. |

The rows describe different evidence, rather than an empirical ranking. The present extension assigns no new species performance estimate to TESS-W, TESS-4C or AS7341. A component platform and a fully calibrated photometer are different levels of instrumentation.

### S2.2.3 Evidence for application to additional platforms

Table S4 distinguishes what is calculated here from the characterisation needed for a deployment. The four unit constants provide an executed radiometric adapter for TESS-W and SQM. The TESS-4C documentation distinguishes measured bands and a synthetic green quantity [17]; the AS7341 study provides an established example of biological photometry using a compact multichannel sensor [18]. Their inclusion identifies applications of the transfer procedure and of the dependence control in S5.2. Quantitative spectral performance for a new physical system requires its complete numerical channel responses and the spectra on which it is to be evaluated.

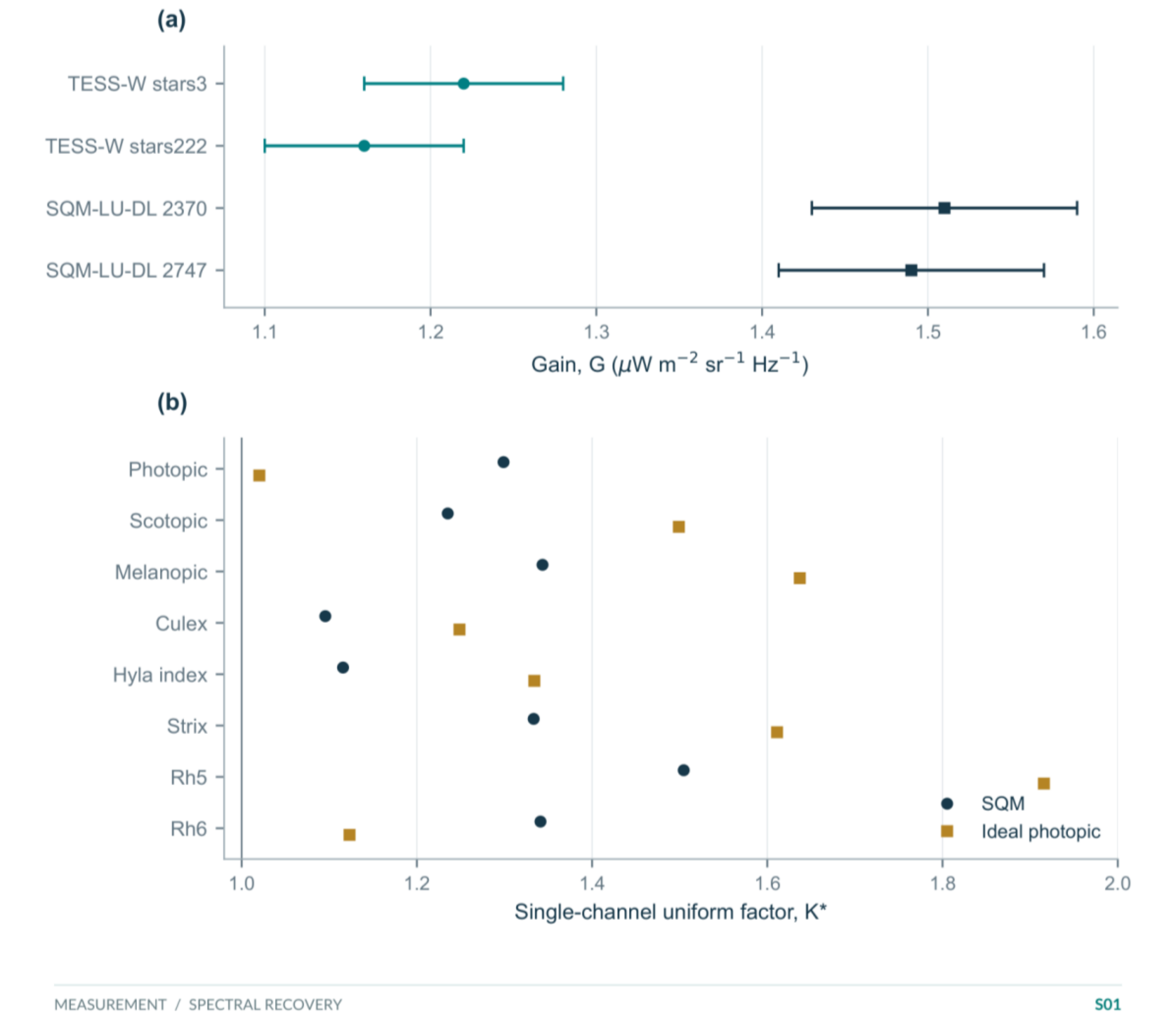

Figure S1. Calibration entry points and descriptive recovery from one channel. (a) radiometric gain factors $G$ and one standard uncertainty for the four individual SQM and TESS-W units characterised by Bará, Tapia and Zamorano (2019), as listed in table S2. Here Hz refers to detector output frequency, not spectral frequency density. These published uncertainties are not hard ±2 per cent bounds or specifications for all units of either family. (b) single channel uniform factors for the eight primary targets over the complete 372-spectrum descriptive family, calculated as $\sqrt{\rho C_{\max}/C_{\min}}$ with $\rho = 1.02/0.98$. The instrument colours are consistent within this panel; no TESS spectral performance is inferred from its calibration. The reference field calculations, including the four unit specific AB radiances and frequencies, remain in table S3.

### S2.3 Response provenance and normalisation order

The mean Rh5 and Rh6 responses extracted from the published source spreadsheet reproduce the archived mean raw profiles after peak normalisation to numerical precision [15]. The operation is mean across animals, then normalise using the complete source window, then restrict the analysis support. This order differs from normalising each animal before averaging. Individual response curves are not supplied by the recovered numerical attachment, so a numerical comparison of those two orders would require additional individual data. The present optical quantities retain the documented implemented order rather than assigning an unobserved distribution to it.

The *Hyla* source supports the behavioural threshold provenance and wavelength range; its available stimulus description leaves the energy versus photon convention unresolved [13]. The formal energy index therefore has an explicitly mathematical meaning. The primary *Strix* definition follows the equal quantum stimulus convention reported for the two birds in the source figure caption [14]. Whole eye electrophysiology, behavioural thresholds and genetically isolated receptor responses remain different experimental classes. Shared radiometric or photon units do not make their weighted inputs interchangeable measures of physiological effect or ecological damage.

The SQM model is defined on the support 380–840 nm. Published characterisation establishes the relevance of spectral response and infrared sensitivity [16, 19, 20]. Extending the present integral beyond 840 nm requires both a numerical response in that region and spectra on the same radiometric scale. The source DESI spectra extend farther into the infrared, but that spectral coverage alone does not determine the missing response. No infrared tail or ultraviolet animal sensitivity has been invented. The stated restricted quantities remain reproducible within their supports.

### S2.4 Evidence tiers and a coherent physical profile

The optical definition tiers are H={photopic, scotopic, melanopic}; A={Culex photon 380–650 nm, Strix photon 450–600 nm, Rh5 photon 380–550 nm, Rh6 photon 450–700 nm}; F={Hyla formal energy 450–650 nm}. H+A is also evaluated as a combined catalogue. These tiers distinguish standard quantities, experiment based restricted optical definitions and an explicitly formal index. They do not rank organisms or make heterogeneous physiological outcomes commensurate. The full eight target catalogue remains the primary demanding objective.

Peach et al.'s methods specify a controlled photon stimulus for Culex ERG; the adopted dark adapted curve describes whole eye sensitivity. Martin's equal quantum figure convention supports the Strix photon target. The source paper for Rh5/Rh6 uses isoquantal flashes, repeated responses and individual normalisation, whereas the inherited analysis kernel explicitly averages raw responses before peak normalisation. Its quantity is therefore reproducible but must not be presented as identical to an average of individually normalised experimental curves. The source mean does not support a distribution of individual responses. No simulated animal variation is added. Wavelength restriction defines the adopted target; omitted ultraviolet response is not assumed biologically absent.

A separate physical profile uses the identified SQM-LU-DL units 2370 and 2747 characterised by Bará et al. [16]. Their plotted effective responses were numerically reconstructed over 350–1000 nm and checked against their published AB reference integrals, with discrepancies of 0.173% and 0.063%. At a uniform AB reference of magnitude 20, the published gains imply net frequencies of 2.874 and 2.788 Hz. Their gain standard uncertainties are approximately 5.3%, not deterministic ±5 per cent limits. The response includes the optical train; the geometry is angularly averaged radiance, with an approximately 20° full width at half maximum. The calibration used 10 nm wavelength intervals at 21 °C. Exposure time and frequency noise information sufficient for a field signal to noise budget is unavailable here. This is a coherent partial profile: its unit gains accompany its own responses and do not calibrate the different SQM response model used in the design search.

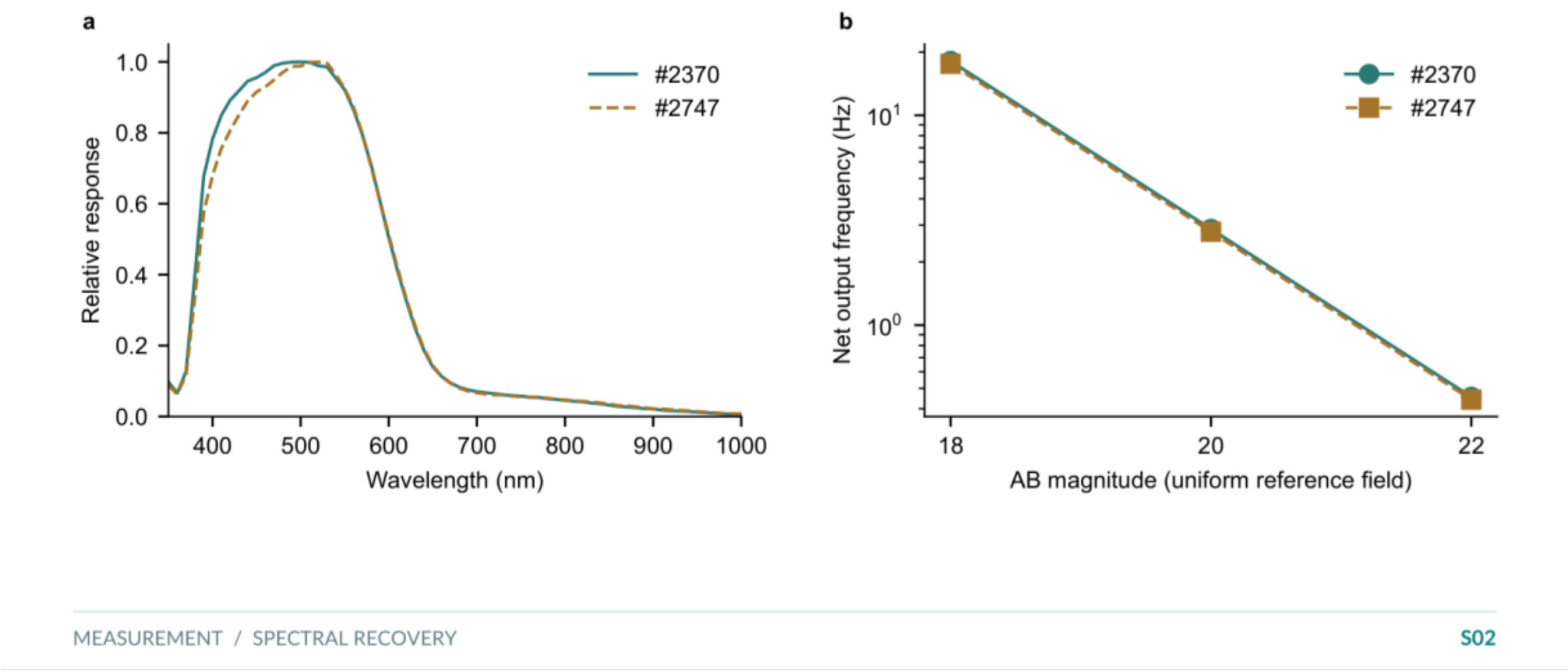

Figure S2. (a) Numerical reconstruction of published effective responses for SQM-LU-DL units 2370 and 2747 from Bará et al. (2019), Figure 2; curves are shown on the source's 10 nm grid. (b) Net output frequencies calculated from each unit's published gain and AB reference integral for a uniform reference spectrum. The response reconstruction is a source figure approximation and the signals are constructed amplitude scenarios. They do not imply photon counting statistics or exposure time performance. Source adaptation under CC BY 4.0; no baseline operator is replaced.

Table S5. Predeclared evidence tiers. Support restrictions define the quantities; they do not imply absent sensitivity elsewhere.

| Tier | Optical definition | Experimental meaning |
| --- | --- | --- |
| H | Photopic; scotopic; melanopic | Standard human reference quantities |
| A | Culex 380–650 nm, photon | Whole eye electrophysiology |
| A | Strix 450–600 nm, photon | Behavioural, equal quantum thresholds |
| A | Rh5 380–550; Rh6 450–700 nm, photon | Genetically isolated responses; raw mean then peak normalisation |
| F | Hyla 450–650 nm, formal energy index | Stimulus convention unresolved |

Table S6. Complete evidence budget for the sourced physical profile and separate constructed robustness model. Unassigned terms are genuine missing characterisation, not zero uncertainties.

| Component and evidence | Input and interpretation | Remaining characterisation |
| --- | --- | --- |
| Relative spectral response — Published unit measurement reconstructed from plotted curve | 350–1000 nm at 10 nm intervals. Effective detector plus optics response; separate from baseline Sánchez model | Original numeric source table and calibration covariance would remove plot reconstruction limitation |

| Component and evidence | Input and interpretation | Remaining characterisation |
| --- | --- | --- |
| Radiometric gain — Published individual unit characterisation | $G=1.51 \times 10^{-6}$ W $m^{-2}$ $sr^{-1}$ $Hz^{-1}$; $uG=0.08 \times 10^{-6}$. Standard uncertainty 5.298%; not hard observation bound | No coverage multiplier or distribution assigned |
| Radiometric gain — Published individual unit characterisation | $G=1.49 \times 10^{-6}$ W $m^{-2}$ $sr^{-1}$ $Hz^{-1}$; $uG=0.08 \times 10^{-6}$. Standard uncertainty 5.369%; not hard observation bound | No coverage multiplier or distribution assigned |
| Angular acceptance — Published model characterisation | Approximately 20 degree FWHM. Directional angularly averaged radiance; not hemispheric or eye plane irradiance | Measured full angular response of deployment unit |
| Source geometry — Explicit analytical scenario | Angularly uniform AB reference at magnitudes 18/20/22. Normalised angular response integrates to one | Not an observed sky or physiological exposure |
| Offset — Required model component | Use net frequency f fD. Do not equate frequency with photon event count | Dark frequency calibration and temperature dependence for actual deployment |
| Integration time and readout noise — Not supplied for analysis | Unassigned. No signal dependent noise or SNR claimed | Integration conditions and frequency estimator noise at relevant brightness |
| Response reconstruction — Traceable numerical approximation | 1.477 nm/pixel and 0.00360 response/pixel. Plot readout resolution is not a statistical uncertainty bound | Original source readings needed for higher accuracy |
| Calibration correlation — Not characterised | Unassigned. Shared correction gain preserved in computational scenario | Measured covariance and drift of actual channel bank |
| Channel rectangle — Constructed deterministic condition | ε=0.02. Separate from published standard uncertainty | Validate usable hard bounds or adopt justified probabilistic model |
| Common gain — Constructed deterministic condition | h in [0.98;1.02]. One scalar for all channels; continuous analytical treatment | No attribution to Bará hardware uncertainties |
| Correlated wavelength states — Constructed finite scenarios | -2/0/+2 nm. Shared state across SQM and all ideal bands; finite union | No continuous wavelength coverage claimed |
| Family discrepancy — Environmental model condition | 221 shapes or declared 234-shape enlargement. Compatibility alone does not establish membership | Deployment environmental support and same geometry evidence |
| Target definition — Source specific | See response_evidence.csv. Fixed defined kernels; alternative Strix convention is a separate quantity | No individual animal uncertainty distribution from a mean |

# S3 Recoverability and compatible intervals

This section derives the target intervals that remain mathematically compatible with bounded observations and a declared nonnegative spectral family, and explains the conditional midpoint and multiplicative width criterion.

## S3.1 Exact recovery on an admissible family

Let $\mathcal{C}$ be an admissible set and $M$ a linear measurement operator. At observation $y$, its compatible set is

$$\mathcal{C}(y) = \{X \in \mathcal{C} : MX = y\}. \tag{S4}$$

**Proposition S1.** A linear target $Q$ is recoverable exactly at a nonempty $\mathcal{C}(y)$ if and only if $Q(X_1 - X_2) = 0$ for every pair $X_1, X_2 \in \mathcal{C}(y)$.

**Proof.** The condition is equivalent to $Q(X_1) = Q(X_2)$ for all compatible pairs, which states that the target is constant on the compatible set. The argument applies to linear, nonlinear and boundary restricted admissible families. ▫

On a real linear space $V$, global recoverability is equivalent to $\ker M \subseteq \ker Q$. Necessity follows by comparing any $h \in \ker M$ with zero. For sufficiency, the difference of any two elements with equal measurements lies in $\ker M$, so their targets agree. When the observation space is finite dimensional, there is a vector $a$ with $Q = a^{\mathsf{T}} M$: define $a(MX) = Q(X)$ on the image of $M$, where the null space condition makes the definition well defined, and extend it to the observation space. These are the linear foundations of the metameric recovery problem [21, 22, 23, 24].

**Proposition S2.** On the full finite coefficient cone $x \geq 0$, global recoverability is equivalent to $q \in \mathrm{row}(B)$, with signed reconstruction coefficients allowed.

**Proof.** If $Bv = 0$, decompose $v = v_+ - v_-$ with both parts nonnegative. Then $Bv_+ = Bv_-$, and global recovery on the cone requires $q^{\mathsf{T}} v = 0$. Thus $q$ annihilates the null space of $B$ and belongs to its row span. Conversely, $q = B^{\mathsf{T}} a$ implies $q^{\mathsf{T}} x = a^{\mathsf{T}} B x$ for every $x$. Linear dependence among atoms does not change the argument when the target is formed consistently from those same atoms. ▫

Boundary observations can recover more than the global row span suggests. For rows $(1,1,1)$ and $(0,1,2)$, the observation $(1,0)$ forces $x = (1,0,0)$ under nonnegativity. The target $q = (3,9,8)$ then equals three, although it lies outside the row span. Affine normalisation and metadata constraints can similarly alter recovery. The global results below therefore state explicitly when they assume the full homogeneous cone.

## S3.2 Continuum and affine formulations

For integrable nonnegative spectra on a wavelength domain, let the instrumental kernels and target kernel be essentially bounded. Global exact recovery over the complete nonnegative cone is equivalent to the target kernel belonging almost everywhere to the signed linear span of the instrumental kernels. To establish necessity, write any integrable perturbation as its positive and negative parts. Equal instrumental integrals for those parts require equal target integrals. The target functional therefore annihilates the measurement null space and factors through the finite dimensional measurement image. Equality of the corresponding bounded kernels follows from the duality with integrable functions. Conversely, integrating a signed response identity gives the required target directly. This continuum statement describes arbitrary spectra on the stated domain; matching only the admitted atom vectors gives the corresponding, more specific family statement [21, 22, 23, 24].

Additional affine information can enlarge the recoverable class. Write all exact measurements and normalisations as $Fx = h$. If the feasible set contains a strictly positive coefficient vector and any additional inequalities are locally inactive there, constancy of $q^\top x$ implies that $q$ annihilates every vector in $\ker F$. Thus $q \in \mathrm{row}(F)$ is necessary and sufficient in that relative interior. At a boundary, the pairwise criterion in Proposition S1 applies directly and can permit recovery beyond this row span. An affine normalisation must not be silently inserted into the homogeneous model used for uniform design.

### S3.3 Positivity only bounds and invisible support

With one exact positive observation $y = \int wX$ and no spectral restrictions beyond $X \geq 0$, the ratio $Q/y$ is an average of $q/w$ under the measure proportional to $wX$. On the observed support this gives

$$y \operatorname*{ess\,inf}_{w>0} \frac{q}{w} \leq Q \leq y \operatorname*{ess\,sup}_{w>0} \frac{q}{w}. \tag{S5}$$

The endpoint values can be approached by concentrating admissible spectra where the ratio approaches its essential extremes. If the target is positive on a set of nonzero measure where the instrument is identically zero, the upper bound is unbounded under this unrestricted model. A small positive response, for example $10^{-14}$, instead gives a possibly very large finite bound; numerical thresholding must not confuse the two cases. At zero reading, nonnegativity forces the spectrum onto instrumentally invisible support. Its target is zero only when the target also vanishes there. Positive finite intervals admit multiplicative recovery; intervals containing zero or an unbounded endpoint require the corresponding separate decision.

### S3.4 The geometric midpoint and requested recovery tolerance

For known $B, q$ and interval observations $y_- \leq Bx \leq y_+$, the conditional target range is obtained by minimising and maximising $q^\top x$ over $x \geq 0$. Further linear constraints can be retained in these conditional programmes. Infeasibility, finite extrema, unbounded extrema and exactly zero targets remain distinct outcomes.

**Proposition S3.** If $0 < \ell \leq u < \infty$, the smallest possible worst multiplicative error on $[\ell, u]$ is $\sqrt{u/\ell}$, attained by the geometric midpoint $d = \sqrt{\ell u}$.

**Proof.** For any $d > 0$, the largest error is $\max(d/\ell, u/d)$. The product of its two arguments is $u/\ell$, so their maximum is at least $\sqrt{u/\ell}$. Equality holds when the arguments agree, giving $d = \sqrt{\ell u}$. ▫

A tolerance $T \geq 1$ is therefore attainable precisely when $u/\ell \leq T^2$. The full set of acceptable estimates is

$$d \in [u/T, T\ell]. \tag{S6}$$

Finite precision storage requires checking the reported estimate itself against these endpoints. If $\ell = u = 0$, the target is exactly zero. If $\ell = 0 < u$ and positive targets approach zero, every positive estimate has unbounded worst multiplicative loss. Such a case is handled directly rather than by taking a logarithm of a zero endpoint.

## S3.5 General linear constraints and dual bounds

For constraints $Fx = h$, $Gx \leq g$ and $x \geq 0$, a lower bound is supplied by free multipliers $\alpha$ and nonpositive multipliers $\beta$ satisfying $F^{\mathsf{T}}\alpha + G^{\mathsf{T}}\beta \leq q$. The value $h^{\mathsf{T}}\alpha + g^{\mathsf{T}}\beta$ is then no larger than every feasible target. An upper bound uses $\beta \geq 0$ and the reversed componentwise inequality. These sign conventions follow by multiplying the constraints and using $x \geq 0$; they retain affine normalisation and additional environmental restrictions explicitly.

Finite precision solver output becomes a rigorous bound only after its inequalities are verified or repaired in the specified numerical model. When a strictly positive constraint row bounds the relevant coefficient sum, a dual residual can be compensated with a conservative multiplier change and outward rounding. The existing certificate files retain the repaired rational multipliers and their rational bounds. The original single addition design programmes report independently solved floating point primal and dual values, residuals and tolerances. Their agreement is evidence at that numerical level. Sections S4.7 and S7.7 add repaired and exact certificates for the extended design calculations.

# S4 Uniform design and uncertainty geometry

The mathematical guarantees in the article arise from these primal and dual programmes. The derivations specify how observation rectangles, shared gain and unknown discrete response states affect the recoverable target ratios.

## S4.1 Paired linear programmes for global ambiguity

### S4.1.1 Assumptions and pair compatibility

The global result uses the following assumptions together. The coefficient set is the full cone $\mathbb{R}_+^n$ with free amplitude. Every $q_j$ is strictly positive. The matrix $B$ is nonnegative, has no identically zero row, and observes every atom, so $c_j = \sum_i B_{ij} > 0$. Observations are nonnegative and channel bounds satisfy $0 \leq \varepsilon_i < 1$. Compatibility means $(1 - \varepsilon_i)z_i \leq (Bx)_i \leq (1 + \varepsilon_i)z_i$, with every combination within the separate bounds admitted. This final assumption defines a rectangular uncertainty set; it does not assert stochastic independence.

Put $\rho_i = (1 + \varepsilon_i)/(1 - \varepsilon_i)$ and $R = \mathrm{diag}(\rho_i)$. A signal $p_i \geq 0$ permits observations in $[p_i/(1 + \varepsilon_i), p_i/(1 - \varepsilon_i)]$. Two such intervals overlap exactly when each signal is at most $\rho_i$ times the other. The equivalence includes two zero signals; one zero and one positive signal cannot share an observation. Since the rectangle permits an overlap choice separately for every channel, mixtures $u, v \geq 0$ share an observation exactly when

$$Bu \leq RBv, \qquad Bv \leq RBu. \tag{S7}$$

A shared gain, common wavelength shift or other coupled error model generally changes this set.

### S4.1.2 Existence and the largest conditional ratio

Define

$$\begin{aligned} \Gamma(B, q, R) = \max_{u,v \geq 0} \quad & q^{\mathsf{T}} u \\ \text{subject to} \quad & q^{\mathsf{T}} v = 1, \quad Bu \leq RBv, \quad Bv \leq RBu. \end{aligned} \tag{S8}$$

**Proposition S4.** Under the assumptions of S4.1.1, this programme has a finite attained optimum and $\Gamma \geq 1$.

**Proof.** Choose $v \geq 0$ with $q^{\mathsf{T}} v = 1$ and set $u = v$; this pair is feasible because $\rho_i \geq 1$. Positivity of $q$ bounds $v_j \leq 1/q_j$, so $v$ lies in a compact simplex. Summing $Bu \leq RBv$ gives $c^{\mathsf{T}} u \leq \rho_{\max} c^{\mathsf{T}} v$, whose right side is bounded on that simplex. Since each $c_j > 0$, nonnegativity bounds every $u_j$. The feasible set is closed and bounded and the continuous objective attains its maximum. The pair $u = v$ has objective one. ▫

Strictly positive $q$ is a sufficient condition for this normalised global problem. A target with zero atom coefficients may permit a zero target spectrum or an unbounded normalised slice and requires an explicit zero target analysis. An unobserved atom with positive target can generate arbitrarily large ambiguity. A coefficient that is smaller than a solver tolerance remains mathematically positive; changing it to zero changes the problem.

**Proposition S5.** $\Gamma$ equals the supremum of $Q_+(z)/Q_-(z)$ over feasible nonzero observations.

**Proof.** At such a $z$, upper channel bounds and complete column coverage bound every compatible $x$. The set is closed, and a positive observed component together with $q > 0$ gives a strictly positive target lower bound. Let $u, v$ attain the upper and lower targets. They satisfy (S7); scaling both by $1/(q^{\mathsf{T}} v)$ makes them feasible in (S8), with objective $Q_+(z)/Q_-(z)$. Every conditional ratio is therefore at most $\Gamma$. Conversely, each pair feasible in (S8) has a common observation by S4.1.1. It is nonzero by column coverage and $q^{\mathsf{T}} v = 1$. At that observation, $Q_+ \geq q^{\mathsf{T}} u$ and $Q_- \leq 1$, so the conditional ratio is at least the pair objective. Taking the optimum gives the reverse inequality. Free common amplitude makes the normalisation possible. ▫

**Proposition S6.** Among all positive estimators on feasible nonzero observations, the best uniform multiplicative factor is

$$K^* = \sqrt{\Gamma(B, q, R)}. \tag{S9}$$

**Proof.** At every observation, proposition S3 makes $\sqrt{Q_+/Q_-}$ a lower bound for any estimate and attains it with $\sqrt{Q_- Q_+}$. Proposition S5 identifies the supremum of those pointwise factors as $\sqrt{\Gamma}$. This argument ranges over arbitrary estimators, not only linear combinations of channels. Complete column coverage separately gives $x = 0$ at the zero observation. ▫

## S4.2 Dual verification and exact tolerance decisions

The dual of (S8) is

$$
\begin{array}{rl}
\text{minimise} & \eta \\
\text{over} & \alpha, \beta \geq 0, \quad \eta \in \mathbb{R}, \\
\text{subject to} & B^{\mathsf{T}}(\alpha - R\beta) \geq q, \\
& \eta q \geq B^{\mathsf{T}}(R\alpha - \beta).
\end{array}
\tag{S10}
$$

Weak duality follows directly. For a compatible pair and feasible dual triple,

$$
\begin{aligned}
q^{\mathsf{T}} u &\leq \alpha^{\mathsf{T}} B u - \beta^{\mathsf{T}} R B u \\
&\leq \alpha^{\mathsf{T}} R B v - \beta^{\mathsf{T}} B v \\
&= (R\alpha - \beta)^{\mathsf{T}} B v \leq \eta q^{\mathsf{T}} v = \eta.
\end{aligned}
\tag{S11}
$$

The first and last steps use the componentwise dual inequalities and nonnegative $u, v$; the middle steps use the pair inequalities with nonnegative $\alpha, \beta$. These sign restrictions are essential. Standard finite dimensional linear programming duality gives equality of the optimal values because the primal is feasible and bounded [25].

A feasible primal pair provides $\gamma_L = q^{\mathsf{T}} u$ and a feasible dual triple provides $\gamma_U = \eta$. A factor $T$ is certified sufficient when $\gamma_U \leq T^2$ and insufficient when $\gamma_L > T^2$. Bounds straddling the boundary give an unresolved status at the current certificate precision. A rounded value of $\sqrt{\Gamma}$ is not a substitute for those comparisons.

The arithmetic audit must identify its inputs. Decimal $\varepsilon = 0.02$ can mean exact rational $1/50$; stored floating point operator entries can instead be treated as exact binary rationals. A certificate for those entries concerns that discrete matrix. Quadrature and calibration error require their own enclosures. Rationalising a rounded plot value does not recover the full precision operator.

A floating point solver result is a candidate certificate. Independent verification checks $u, v \geq 0$, $q^{\mathsf{T}} v = 1$, both pair inequalities and the objective, or $\alpha, \beta \geq 0$ and both dual inequalities. A positive but non unit $q^{\mathsf{T}} v$ may be corrected by common rescaling, followed by a new check of every inequality. Saved verified vectors, exact objective values, operator identifiers and input hashes establish the audit record; a success flag and equality tolerance alone do not establish exact feasibility.

## S4.3 The signal bound floor

Assume S4.1.1 with a common $0 < \varepsilon < 1$, so $R = \rho I$ and $\rho = (1 + \varepsilon)/(1 - \varepsilon) > 1$.

**Proposition S7.** $\Gamma \geq \rho$ and $K^* \geq \sqrt{\rho}$.

**Proof.** For any $v \geq 0$ with $q^{\mathsf{T}} v = 1$, set $u = \rho v$. Then $Bu = \rho Bv$ and $Bv \leq \rho Bu = \rho^2 Bv$. This feasible pair has objective $\rho$. It represents the unresolved common amplitude permitted by the rectangular bounds. ▫

**Proposition S8.** Under these assumptions,

$$
\Gamma = \rho \quad \Leftrightarrow \quad q = B^{\mathsf{T}} a \text{ for some } a \geq 0. \tag{S12}
$$

**Proof of sufficiency.** If $q = B^{\mathsf{T}}a$ with $a \geq 0$, every compatible pair satisfies $q^{\mathsf{T}}u = a^{\mathsf{T}}Bu \leq \rho a^{\mathsf{T}}Bv = \rho$. Proposition S7 supplies the matching lower bound. Equivalently, $\alpha = a$, $\beta = 0$, $\eta = \rho$ is an exact dual certificate.

**Proof of necessity.** Let $\mathcal{K} = \{B^{\mathsf{T}}a : a \geq 0\}$, a closed finitely generated cone. If $q \notin \mathcal{K}$, separation supplies $d$ with $Bd \leq 0$ and $q^{\mathsf{T}}d > 0$. Choose strictly positive $v$ with $q^{\mathsf{T}}v = 1$, for example $v_j = 1/(nq_j)$, and put $u = \rho v + td$ for sufficiently small $t > 0$. First, $u \geq 0$ because $\rho v$ is strictly positive. Second, $Bu = \rho Bv + tBd \leq \rho Bv$. Third,

$$\rho Bu - Bv = (\rho^2 - 1)Bv + \rho tBd \geq 0 \tag{S13}$$

for sufficiently small $t$, since every retained row is nonzero and nonnegative and hence $B_i v > 0$. The pair is feasible, but its target is $\rho + tq^{\mathsf{T}}d > \rho$. Thus $\Gamma > \rho$, proving the contrapositive. ▫

The construction is explicit. Choose $t$ strictly below the minimum of $\rho v_j/(-d_j)$ over $d_j < 0$ and $(\rho^2 - 1)(B_i v)/(-\rho B_i d)$ over $B_i d < 0$. Empty sets add no restriction. A verified separating vector therefore produces a concrete adverse pair.

At exact signals, global recovery requires row span membership and permits signed coefficients. At positive rectangular uncertainty, attainment of the amplitude floor requires the stronger nonnegative representation. The equality criterion changes at zero error; additional ambiguity may nevertheless tend to zero with $\varepsilon$. The condition belongs to the admitted atom family and uncertainty set. For several targets, all attain the common floor precisely when each lies in the cone generated by the chosen measurement rows.

### S4.4 Correlated uncertainty

Consider a shared gain model, $Bx = hz$ for one unknown $h \in [h_-, h_+]$, with $0 < h_- \leq h_+$. If $q = B^{\mathsf{T}}a$ with signed $a$ allowed, then $Q = ha^{\mathsf{T}}z$. At a feasible nonzero observation the latter central quantity is positive. Homogeneity makes every permitted gain attainable on the same spectral ray, giving conditional ratio $h_+/h_-$ and factor $\sqrt{h_+/h_-}$. Signed recovery reaches the gain floor here. The conic requirement of proposition S8 characterises the rectangular set rather than a shared gain set.

For unequal rectangular bounds, (S8) and (S10) remain valid with diagonal $R$. Proportional pairs give $\Gamma \geq \rho_{\min}$. If $q = B^{\mathsf{T}}a$ with $a \geq 0$, then $q^{\mathsf{T}}u \leq \sum_i a_i \rho_i (Bv)_i$, giving the upper estimate $\Gamma \leq \max\{\rho_i : a_i > 0\}$. These are useful diagnostics, while the exact value generally requires the paired programme. The common-$\rho$ equivalence does not transfer unchanged.

A conservative screening certificate follows from approximate positive matching. If $a \geq 0$ and $q \leq B^{\mathsf{T}}a \leq tq$ componentwise for $t \geq 1$, then

$$q^{\mathsf{T}}u \leq a^{\mathsf{T}}Bu \leq \rho a^{\mathsf{T}}Bv \leq \rho tq^{\mathsf{T}}v, \qquad \Gamma \leq \rho t. \tag{S14}$$

Minimising $t$ subject to these linear inequalities gives a sufficient bound. It is exact at $t = 1$ by proposition S8; equality to the global optimum is not asserted for $t > 1$.

Uncertainty in $B$ requires an additional physical description. Wavelength shifts, response tilts, gains and angular changes generally produce correlated matrix changes. Independent entrywise envelopes can provide an outer enclosure containing combinations that no physical device realises. Such an enclosure can support a conservative guarantee when that interpretation is explicit. A physical implementation should state whether response alternatives are analysed separately, optimised jointly or enclosed in a declared set.

### S4.5 Finite channel selection

Let $D_0$ be a mandatory design observing every atom, with candidates $J$ of positive costs $c_i$. For targets $q_s > 0$ and tolerances $T_s \geq 1$, a finite design problem is

$$
\begin{array}{rl}
\text{minimise} & \quad \displaystyle\sum_{i \in J} c_i \, d_i \\
\text{subject to} & \quad \Gamma_s(D_0 \cup \{i : d_i = 1\}) \leq T_s^2 \quad \text{for every } s, \\
& \quad d_i \in \{0,1\}.
\end{array}
\tag{S15}
$$

Exhaustive enumeration is possible for a small bank. An alternative uses necessary constraints from verified adverse pairs. Suppose $u, v$ are compatible with a proposed design, satisfy $q_s^{\mathsf{T}} v = 1$ and have $q_s^{\mathsf{T}} u > T_s^2$. Let $S(u, v)$ be the candidates violating at least one pair inequality. Every acceptable design must satisfy

$$
\sum_{i \in S(u,v)} d_i \geq 1. \tag{S16}
$$

A design selecting none of those channels retains the pair, and hence a target ratio exceeding tolerance. This proves necessity of the constraint.

One implementation solves a minimum cost binary master problem, checks every target using verified primal and dual bounds and adds (S16) for a verified violation. If all targets pass and the master optimum is certified, its design is globally minimum cost within the finite bank: all accumulated constraints are necessary for any acceptable design, so the master objective is a lower bound achieved by the returned feasible design. With decisive exact oracles, each rejected design is excluded and there are finitely many designs. An empty separating set establishes insufficiency of the entire bank for the witness. Unresolved numerical bounds require refinement rather than a fabricated decision.

This finite optimisation attaches established recovery methods to the specified physical responses, targets, observation bounds and admitted spectra. Its optimum is relative to the seven band candidate bank, not all manufacturable filters. The calculated 430–530 nm channel selected by average predictive loss in S7.1 answers a different objective. The construction/evaluation split is retained throughout, and the comparison is retrospective rather than prospectively registered. A benchmark used during design development remains a revisited benchmark rather than a new confirmatory sample.

### S4.6 Entrywise operator uncertainty

Suppose independent interval entries satisfy $B^- \leq B \leq B^+$ and an observation lies between $y^-$ and $y^+$. For a fixed nonnegative coefficient vector, the range of each row product is the interval from $B^- x$ to $B^+ x$. Existence of an admissible matrix and an admissible reading is therefore equivalent to

$$B^- x \leq y^+, \qquad B^+ x \geq y^-, \qquad x \geq 0. \tag{S17}$$

This is an existential compatibility set: each feasible spectrum may use an admissible operator and reading. It is not the intersection obtained by requiring every uncertain operator to match every reading. With independent target bounds $q^- \leq q \leq q^+$, minimise $(q^-)^{\mathsf{T}} x$ and maximise $(q^+)^{\mathsf{T}} x$ on this set. Correlations between entries or between channels require their own coupled uncertainty representation; an independent box containing those correlations is generally an outer approximation.

For strictly positive scalar response envelopes, relative bounds on a target kernel and instrumental kernel multiply their nominal ratio by factors $\left(1 \pm \epsilon_q\right)/(1 \mp \epsilon_w)$. Such an envelope concerns the stated support and a known positive nominal response. A missing ultraviolet biological response, unobserved angular region or unspecified infrared sensitivity is a model extension question rather than a small percentage uncertainty around an invented curve.

The full angular problem follows the same argument on wavelength and direction jointly. Exact recovery for arbitrary nonnegative radiance fields requires the desired spectral angular kernel to lie in the span of the measurement kernels almost everywhere. The article’s spectral transfer keeps a common receiving geometry. Conversion from a directional sky average to irradiance at an organism requires additional angular information and is not obtained by changing the target’s spectral weighting alone.

### S4.7 Joint inference over unknown finite response states

Let $B_s$ be the nonnegative response matrix for state $s$, $q$ the fixed positive target vector, $x$ the nonnegative spectral coefficients and $z$ the available observation vector. Compatibility means that a single $h$ in $[1-g,1+g]$ satisfies $(1-\varepsilon)hz \leq B_s x \leq (1+\varepsilon)hz$. The estimator knows the family, matrices, bounds and geometry, while $s$ and $h$ are nuisance parameters. For fixed $s$, both target endpoints are linear programmes in $(x,h)$. The robust lower endpoint is the minimum of the state specific lower endpoints and the robust upper endpoint is their maximum. States with no compatible $x$ are omitted; absence of a compatible state requires abstention. The geometric midpoint of positive endpoints minimises worst multiplicative loss even when the intervening set is disconnected.

For uniform recovery first set $h=1$. With $\rho=(1+\varepsilon)/(1-\varepsilon)$, spectra $u$ and $v$ under states $s$ and $t$ admit a common observation exactly when $B_s u \leq \rho B_t v$ and $B_t v \leq \rho B_s u$. Homogeneity permits $q \cdot v=1$. Maximise $q \cdot u$ over these inequalities and $u,v \geq 0$ for every ordered pair $(s,t)$. Let the maximum be $\Gamma$. The independent shared gain extends the target ratio to $\Gamma(1+g)/(1-g)$: absorb $h$ into the free spectral amplitude for sufficiency, and choose opposite gain endpoints for attainment. Thus $K = \surd[\Gamma(1+g)/(1-g)]$. Restricting to $s=t$ instead computes worst recovery when the realised state is known. It generally understates the unknown state result.

The explicit pair dual minimises $\eta$ subject to $B_s^{\mathsf{T}}(\alpha-\rho \beta) \geq q$ and $B_t^{\mathsf{T}}(\beta-\rho \alpha)+\eta q \geq 0$, $\alpha,\beta \geq 0$. Every pair is checked against this independently assembled dual. Row scaling is shared between $B_s$ and $B_t$ and target scaling cancels from the ratio. Positivity and atom coverage are checked. The finite alternatives preserve the common original SQM normalisation of all spectral atoms; each shifted matrix is not renormalised to itself. Shifted band endpoints use the inherited exact edge convention, while nominal arrays retain their original quadrature. That difference is part of the precisely specified finite matrices. No pointwise envelope or interpolation between shifted states is claimed.

The execution contains 2,592 primal programmes and 2,592 explicit duals across two bases, two families, nine designs and eight targets, with every ordered pair of three states. The nine designs are the empty subset, all seven single additions and all seven additions together. The maximum residual or objective gap is $3.36 \times 10^{-12}$. Three consequential pairs checked using the HiGHS interior point algorithm agree within $8.89 \times 10^{-15}$; this is algorithmic cross checking within the same library, not solver independence. A one atom analytic example verifies the cross state ratio. The robustness workstream does not claim exhaustive optimisation across all 128 subsets. All channel insufficiency excludes every smaller subset because discarding observations cannot shrink a compatible set.

Exact rational verification then repairs 864 state pair primal and dual certificates for the 380–480 nm, 430–530 nm and all seven designs, covering both bases, families and all eight targets. A nonnegative dual residual is removed by increasing the multiplier of the positive base row; the target normalisation multiplier is then set to the largest exact componentwise requirement. A common positive atom added to both primal spectra restores every pair inequality before the target ratio is calculated. The stored binary matrix entries are treated as exact rationals and $\varepsilon=g=1/50$. Every exact inequality passes; the largest pair K enclosure width is $4.56 \times 10^{-12}$. For the 221-shape SQM all seven melanopic case, the robust K lies between 1.0546874737723404 and 1.0546874737723424, giving an exact rational insufficiency decision at 1.05. These arithmetic certificates concern the declared processed operators, not calibration or source integration accuracy.

External comparisons comprise 1,248 case records for two bases, three specified designs, eight targets, thirteen sessions and two inference modes. Cases retain compatibility, endpoints, factor, reference containment, midpoint discrepancy and site/night identity. Summaries enumerate accepted and abstained cases at factors 1.05, 1.10, 1.25, with accepted exceedance numerators and both accepted case and all case denominators. An undefined accepted case rate when no cases are accepted remains missing rather than zero. These comparisons use the same nominal synthetic observations under both inference modes and a fixed 221-shape construction cone.

$$(1 - \varepsilon)hz \leq B_s x \leq (1 + \varepsilon)hz, \quad 1 - g \leq h \leq 1 + g.$$

$$\Gamma = max_{s,t}\, max\, \{q^T u : q^T v = 1, B_s u \leq \rho B_t v, B_t v \leq \rho B_s u, u, v \geq 0\}.$$

$$K = \sqrt{[\Gamma(1 + g)/(1 - g)]}, \quad \rho = (1 + \varepsilon)/(1 - \varepsilon).$$

## S5 Exact controls and the information supplied by channels

Small analytically soluble examples clarify what an additional channel genuinely contributes. Their exact fractions expose the difference between independent measurements and derived signals before the full numerical optimisation.

## S5.1 Complementarity and exact uniform factors

### S5.1.1 One observed channel

Let $b_j, q_j > 0$ for every atom and define $r_{\min} = \min_j (q_j/b_j)$ and $r_{\max} = \max_j (q_j/b_j)$. For one channel,

$$\Gamma = \rho\, r_{\max}/r_{\min}. \tag{S18}$$

For fixed positive observation $z$, the channel signal lies in $[(1-\varepsilon)z, (1+\varepsilon)z]$. The ratio $Q/y$ is a convex average of the atom ratios. Both extrema are attained by individual atoms, independently of the free amplitude, giving target endpoints $(1-\varepsilon)zr_{\min}$ and $(1+\varepsilon)zr_{\max}$. Their ratio proves (S18). The exact dual choice is $\alpha = r_{\max}$, $\beta = 0$, $\eta = \rho r_{\max}/r_{\min}$; atoms at the two extreme ratios attain the same primal value.

For $b = (1,1)$ and $q = (1,4)$, $\Gamma = 4\rho$. Exact observations give $K^* = 2$. Adding a channel equal to $q$ gives $\Gamma = \rho$. Duplicating $b$ with the same separate bounds retains the worst compatible pair and leaves $\Gamma = 4\rho$. Statistical averaging of repeated measurements uses a different error model.

### S5.1.2 A complementary pair of channels

Take mandatory base $b_0 = (1,1,1)$, target $q = (1,1,2)$ and candidates $b_1 = (1,0,0)$, $b_2 = (0,1,0)$. These are mathematical control responses. At zero error, the base has $\Gamma = 2$. Adding $b_1$ leaves atoms two and three indistinguishable: $u = (0,0,1)$, $v = (0,1,0)$ still have ratio two. Adding $b_2$ similarly retains $u = (0,0,1)$, $v = (1,0,0)$. Adding both gives exact recovery because $q = 2b_0 - b_1 - b_2$.

For $F(D) = \log\Gamma(\{b_0\}) - \log\Gamma(\{b_0\} \cup D)$, the benefit of adding $b_2$ at the empty candidate set is zero, but its benefit after $b_1$ is $\log 2$. This violates the diminishing returns inequality for submodularity. It establishes that a general greedy guarantee cannot be assumed for this objective; it does not describe the behaviour of any particular measured seven band comparison.

### S5.1.3 Exact ambiguity with all three channels

For the complete control design and any $\rho \geq 1$,

$$\Gamma = 2\rho - 1/\rho. \tag{S19}$$

For the upper bound, write $p_u = u_1 + u_2$, $c_u = u_3$, and likewise for $v$. The individual channels imply $p_u \geq p_v/\rho$, and the base gives $p_u + c_u \leq \rho(p_v + c_v)$. Hence

$$\begin{aligned} q^{\mathsf{T}}u &= 2(p_u + c_u) - p_u \\ &\leq (2\rho - 1/\rho)p_v + 2\rho c_v \\ &\leq (2\rho - 1/\rho)(p_v + 2c_v). \end{aligned} \tag{S20}$$

Since $q^{\mathsf{T}}v = 1$, this bounds the objective. Equality is attained by $v = (1,0,0)$ and $u = (1/\rho, 0, \rho - 1/\rho)$. Their base signals are 1 and $\rho$, first candidate signals 1 and $1/\rho$, and second candidate signals zero. The exact dual certificate in row order $b_0, b_1, b_2$ is

$$\alpha = (2,0,0), \quad \beta = (0,1/\rho,1/\rho), \quad \eta = 2\rho - 1/\rho. \tag{S21}$$

Its first dual expression equals $q$ and its second residual is $(0,0,2\rho - 2/\rho) \geq 0$. Primal attainment and dual feasibility independently confirm (S19).

### S5.1.4 Exact fractions and numerical consequences

At $\varepsilon = 1/50$, $\rho = 51/49$. The floor is $\sqrt{51/49} = 1.020204061220407\ldots$ and the complete three channel control has $\Gamma = 2801/2499 = 1.120848339335734\ldots$, so $K^* = 1.058701251220444\ldots$. At $\varepsilon = 1/20$, the floor is $\sqrt{21/19} = 1.051314966075694\ldots$. A requested factor $T$ necessarily requires

$$\varepsilon \leq \frac{T^2 - 1}{T^2 + 1}. \tag{S22}$$

For $T = 21/20$, this is $\varepsilon \leq 41/841 = 0.048751486325803\ldots$. The requirement is necessary; the spectral ambiguity must still be checked. Table S7 gives exact values and decimal evaluations. Figure S3 displays the analytical floor and control curve, computed directly from these expressions.

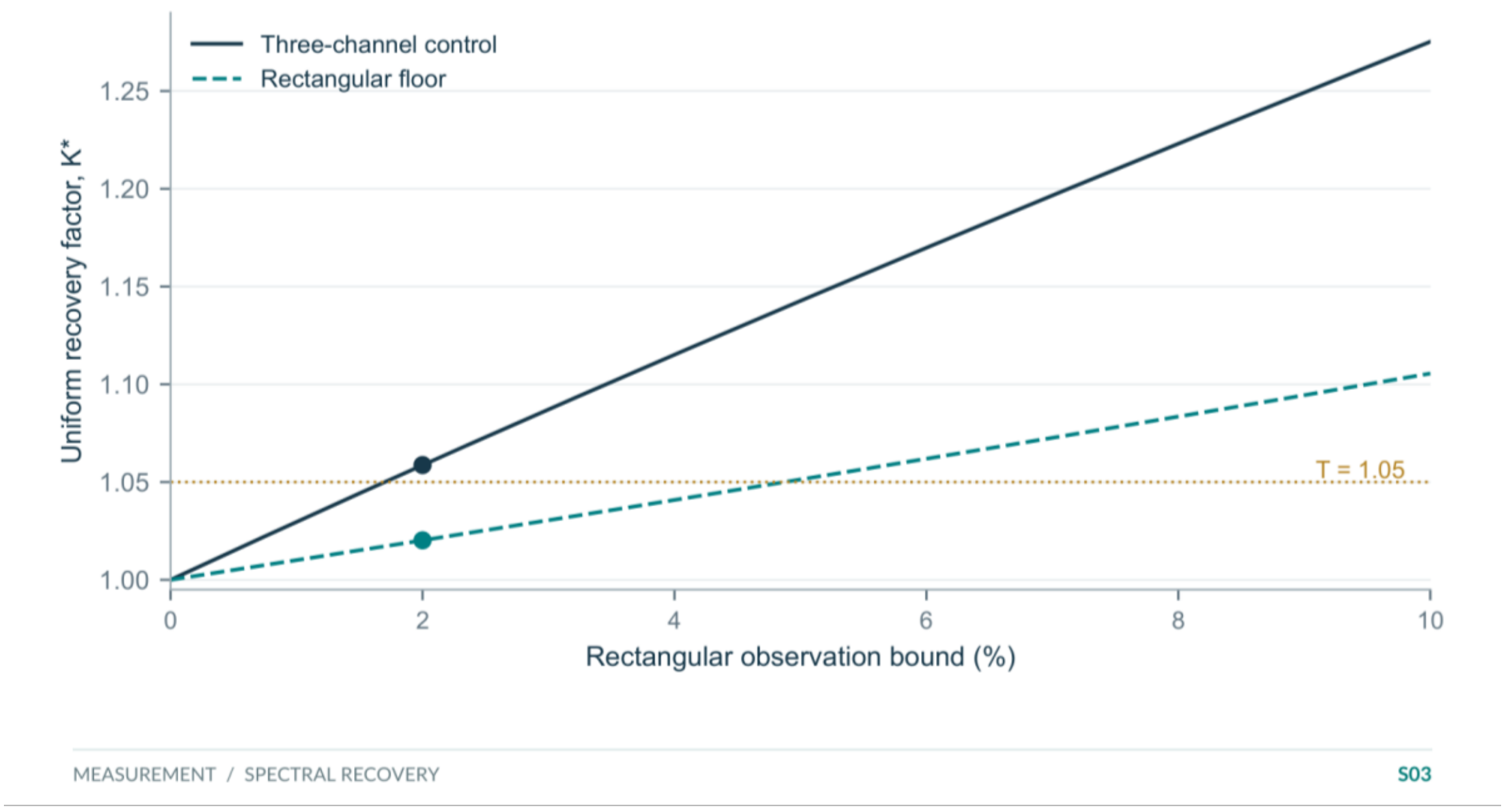

Figure S3. Exact uncertainty dependence in the three channel analytical control. The solid curve is $K = \sqrt{2\rho - 1/\rho}$ for $B = \big((1,1,1),(1,0,0),(0,1,0)\big)$ and $q = (1,1,2)$; the dashed curve is the rectangular floor $\sqrt{\rho}$, where $\rho = (1 + \varepsilon)/(1 - \varepsilon)$. Markers identify the ±2 per cent values, 1.058701 and 1.020204, respectively. The floor reaches factor 1.05 at $\varepsilon = 41/841$. These exact expressions are analytical controls, not measured instrument characteristics. The proofs and checks are given in S5.

### S5.1.5 Direct target midpoint and observation specific width

When the sole channel equals the target and a reference spectrum gives central reading $z$, $Q_- = (1 - \varepsilon)z$, $Q_+ = (1 + \varepsilon)z$ and the midpoint is $z\sqrt{1 - \varepsilon^2}$. Its error relative to $Q = z$ is $1/\sqrt{1 - \varepsilon^2} = 1.000200060020007\ldots$ at $\varepsilon = 0.02$, consistent with the reported rounded self target result 1.0002. The interval factor is separately $\sqrt{(1 + \varepsilon)/(1 - \varepsilon)}$. The midpoint displacement follows from the loss function rather than a spectral mismatch.

Table S7. Exact arithmetic controls for uniform recovery.

| Quantity | Exact expression | Decimal value |
| --- | --- | --- |
| Floor at ±2 per cent | $\sqrt{51/49}$ | 1.020204061220407 |
| Three channel ratio at ±2 per cent | $2801/2499$ | 1.120848339335734 |
| Three channel factor at ±2 per cent | $\sqrt{2801/2499}$ | 1.058701251220444 |
| Floor at ±5 per cent | $\sqrt{21/19}$ | 1.051314966075694 |
| Largest necessary bound for $T = 1.05$ | $41/841$ | 0.048751486325803 |
| Direct target midpoint error at ±2 per cent | $50/\sqrt{2499}$ | 1.000200060020007 |

Exact expressions define the controls; displayed decimals are rounded evaluations, not numerical optimisation results.

The uniform floor need not be reached at every observation. For two identical scalar rows equal to one, $q = 1$, and observations $z_1 = 1/(1 - \varepsilon)$, $z_2 = 1/(1 + \varepsilon)$, the channel intervals are $[1, \rho]$ and $[1/\rho, 1]$. Their intersection is the singleton $x = 1$, so the conditional factor is one. Equal positive observations admit factor $\sqrt{\rho}$, and the uniform optimum remains $\sqrt{\rho}$. Proposition S7 is therefore a worst case statement across observations.

## S5.2 Dependence among measured and calculated values

### S5.2.1 Preserving dependence among reported values

A quantity calculated deterministically from a recorded vector carries the information already present in that vector. If $z$ denotes the raw readings and $D(z)$ a reported colour quantity, retaining both $z$ and $D(z)$ leaves the compatible physical set unchanged when their dependence is preserved. An additional physical channel is different: its own observation supplies a new constraint that can separate previously compatible spectra. This distinction is relevant when a multichannel device reports both measured bands and a synthetic channel, as described for TESS-4C [17].

For a linear derived quantity $d = a^{\mathsf{T}} z$, raw signal intervals imply

$$| a^{\mathsf{T}} B x - d | \leq h, \qquad h = \sum_i | a_i | \varepsilon_i z_i. \tag{S23}$$

The inequality follows by applying the triangle inequality to $a^{\mathsf{T}}(Bx - z)$. It is an outer bound; the original joint raw constraints retain all available information. When the coefficients are nonnegative and all $\varepsilon_i$ are equal, $h = \varepsilon d$. Signed combinations may make $d$ small while $h$ remains appreciable. Assigning the derived quantity the same relative bound as a physical channel would then describe additional measurement information. The raw observations alone support the propagated dependence instead.

### S5.2.2 An exact difference control

Consider two artificial spectral atoms, raw response rows $(1,1)$ and $(0,1)$, the target $q = (1,0)$ and readings $z = (1, t)$ with $0 \leq t < 1$. Set the common raw bound to $\varepsilon = 1/50$. The reported difference is $d = 1 - t$ and the target equals the first atom coefficient. Its exact conditional endpoints are

$$Q_- = \max\{0,1 - t - \varepsilon(1 + t)\}, \qquad Q_+ = 1 - t + \varepsilon(1 + t). \tag{S24}$$

The upper endpoint uses the largest total signal and smallest second signal; the lower uses the smallest total and largest second signal, or zero if nonnegativity is active. Thus the formula is attained under the raw response constraints. The target has a zero atom coefficient, so this control uses the conditional problem directly rather than invoking the strictly positive global theorem.

At $t = 9/10$, the exact interval and its factor are

$$[Q_-, Q_+] = [31/500,69/500], \qquad K = \sqrt{69/31} = 1.4919136877\ldots. \tag{S25}$$

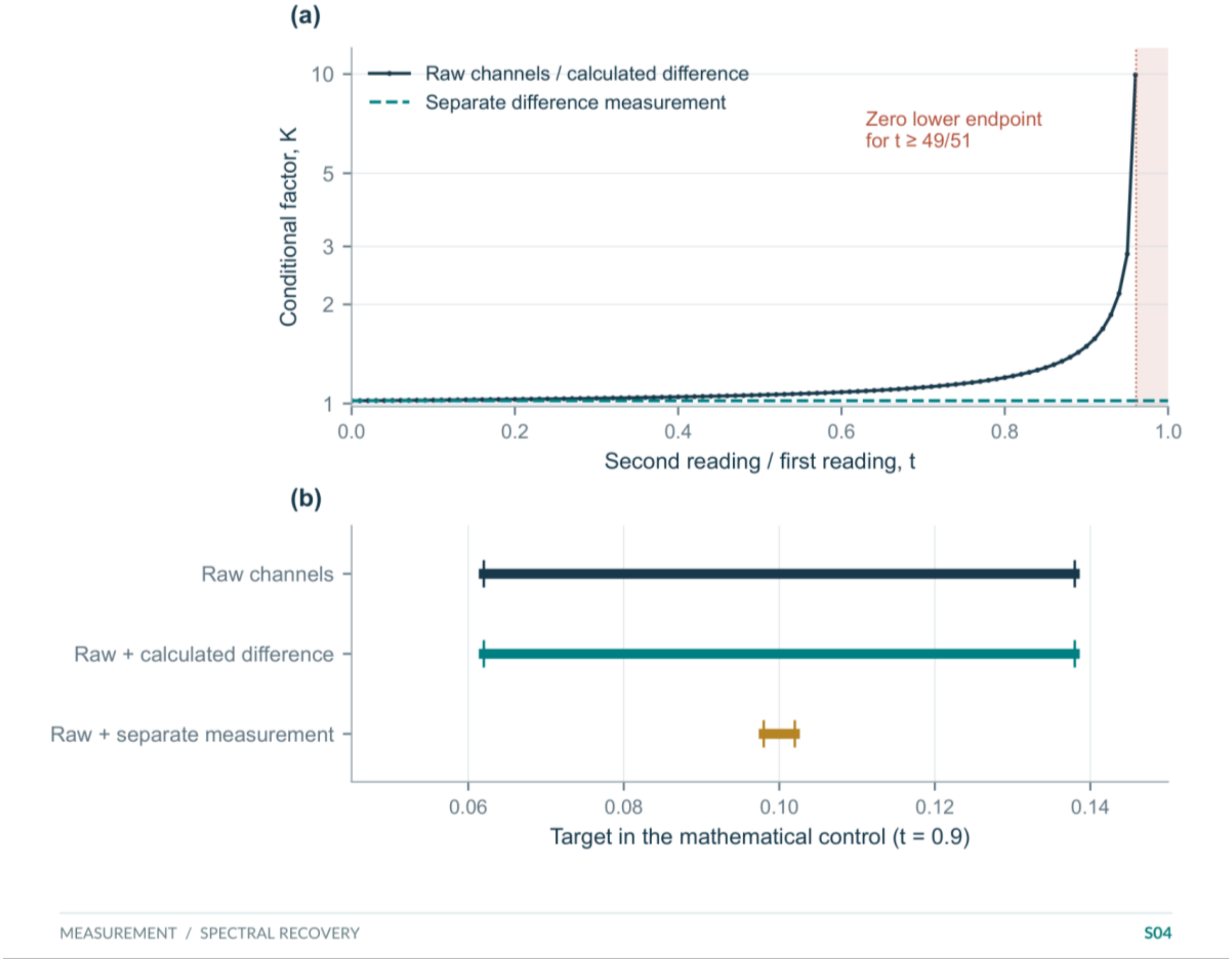

Figure S4. A calculated difference preserves dependence on its measured inputs. The 100 analytical cases use responses $B = ((1,1),(0,1))$, target $q = (1,0)$, readings $(1,t)$ and common raw bounds $\varepsilon = 1/50$. Their interval is $[\max\{0,1 - t - \varepsilon(1 + t)\},1 - t + \varepsilon(1 + t)]$. The 97 finite factors are shown as points on the solid curve; at $t \geq 49/51$ the lower endpoint reaches zero and no finite multiplicative factor exists. Adding the correctly propagated calculated difference leaves this interval unchanged. A separate physical difference measurement with its own ±2 per cent bound gives the dashed floor. At $t = 0.9$ the raw interval is $[0.062,0.138]$, whereas the separate measurement supplies $[0.098,0.102]$. No response or uncertainty in this control is assigned to a commercial instrument.

Endpoint witnesses are $x_- = (31/500,459/500)$ and $x_+ = (69/500,441/500)$. Each satisfies both raw channel intervals, with the total and second channel at opposite permitted endpoints. The derived nominal difference is 0.1 and its propagated half width is 0.038, or 38 per cent of that difference. Adding the correctly propagated derived constraint is redundant and leaves the endpoints unchanged. A genuinely separate difference measurement centred on 0.1 with a $\pm 2$ per cent bound would supply [49/500,51/500] and the factor $\sqrt{51/49} = 1.0202040612\ldots$. It would exclude the two original endpoint witnesses. The distinction is additional optical information, rather than an alternative label for the same readings.

The accompanying scenario grid evaluates $t = 0,0.01,\ldots,0.99$. The exact lower endpoint reaches zero at $t = (1 - \varepsilon)/(1 + \varepsilon) = 49/51$. At and above that boundary, the target can approach zero and the compatible interval has no finite uniform multiplicative factor. These are labelled states in the output rather than missing or clipped values. The grid represents an artificial cancellation experiment, not the spectrum, filter coefficients or noise performance of a physical TESS-4C device.

### S5.2.3 Reproduction record

The file run_extension.py reads a fixed analysis plan and two input tables. It produces all 48 uniform factor cases, 192 tolerance decisions, four calibration adapters, four reference coefficient ratios and 100 cancellation scenarios. The 407 executed extension checks include exact rational witnesses and dual inequalities for the specified controls, linear programming comparisons, scaling identities, geometry guards, rounding decisions and calibration round trips. The verification record names each check and records input hashes and software versions. These checks are additional to the 47 direct checks in S6.3 and remain distinct from the original empirical integration and endpoint verification counts reported in S6.1.

The callable adapter instrument_transfer.py requires an explicit response version and receiving geometry. Its spectral function accepts numerical wavelength, spectrum, instrumental response and target arrays on one documented support, with target constants already incorporated. It rejects incompatible geometries, negative inputs, unordered wavelengths and a zero instrumental integral. The caller remains responsible for complete wavelength coverage, the wavelength medium, calibration validity and the experimental meaning of the target. No instrumental or biological response is inferred from a device or species name.

## S5.3 Boundary decisions and small positive responses

For a requested factor $T$, acceptance of a positive finite interval is tested by $u \leq T^2 \ell$ using the stored certified endpoints and the exact decimal tolerance. Comparing only a rounded square root can change a boundary decision: with $\ell = 1$ and $T = 1.25$, $u = 1.5625$ is accepted, whereas the next displayed binary value 1.5625000000000002 is not. A displayed factor rounded to 1.25 does not establish the same inequality. Where a finite decimal point estimate is required, its representation must lie within $[u/T, \ell T]$ to retain the claimed tolerance. The existing verifier tests the exact endpoint decision, while the release’s additional check verifies 5,616 external decisions over the nine factor grid.

The historical unit tests retain the boundary cone example, an invisible atom, a small positive instrumental response and the distinction between finite and unbounded targets. Independently enumerated vertices provide a further check of 160 lower and upper endpoints for 80 random small linear programmes. These are mathematical and computational controls, separate from calibration and external environmental evaluation.

## S6 Source reconstruction and numerical verification

This section documents executable evidence levels and pinned processed source arrays. Reproducing the numerical optimisations is distinguished from reacquiring or reintegrating third-party raw originals.

### S6.1 Verification levels

The rational verifier operates on exported integrated arrays whose dtype, shape and numerical bytes are preserved from the original finite problems. The export has its own container hash and per array mapping, rather than being identified with the original archive hash. The release rerun checks 6,138 interval cases and 12,150 finite endpoint certificates, rebuilds the stored scaled constraints, checks the construction split, and reconstructs the prediction coefficients and channel scores. The remaining 126 potential endpoints belong to 63 incompatible target cases, represented by seven distinct observation/design/model configurations. Exact rational Farkas witnesses certify those cases. These counts describe finite optimisation problems, not independent physical observations.

For a system $Ax \leq h$, $x \geq 0$, each infeasibility witness satisfies $\lambda \geq 0$, $A^{\mathsf{T}}\lambda \geq 0$ and $\lambda^{\mathsf{T}}h < 0$ as exact rational inequalities. Feasibility would imply $0 \leq x^{\mathsf{T}}A^{\mathsf{T}}\lambda \leq h^{\mathsf{T}}\lambda < 0$, a contradiction. The released witness record supplies all multipliers, the negative objective and the minimum dual component. This verification concerns the stored scaled binary rational constraints; it does not certify an environmental model as physically exhaustive.

The 112 global programmes have separately implemented primal and dual formulations. Their largest absolute objective gap is $3.57 \times 10^{-13}$. Stored outputs include both objectives, feasibility and normalisation residuals, solver status, row scales, sparse primal mixtures, dual multipliers, input checksums and the declared tolerances. These are verified floating point design results. They are not described as rational endpoint certificates.

### S6.2 Archived source reconstruction and its scope

The archived source reconstruction used a separate reader to reconstruct the source FITS arrays, selected metadata and unit conversion without importing the original preparation code. All 372 selected spectra and their selection fields agree with the archived processed inputs. Reintegrating the SQM response gives a maximum relative discrepancy of $9.99 \times 10^{-16}$. Reconstructing 2,232 animal integrals, including the historical owl comparator, gives $6.67 \times 10^{-16}$ at most. Photon conversion is applied once in the kernel in the energy domain; internal $10^{-18}$ conditioning of photon targets is reversed only when reporting physical quantities.

In that archived reconstruction, official CIE tables were recovered from the original source archive, and their checksums were compared with official dataset metadata [7, 26, 27, 28]. The independent integration applies the inverse Ciddor wavelength relation, inserts transformed support endpoints and retains flux density per vacuum nanometre in the integration measure [29]. Across 372 spectra, maximum relative differences are $1.56 \times 10^{-15}$ for photopic, $8.89 \times 10^{-16}$ for scotopic and $1.23 \times 10^{-15}$ for melanopic quantities. These checks use the actual response tables, not the nominal kernels used for display in figure S22.

The prescribed toolbox D65 normaliser is $0.00132621318911359\ \mathrm{W\,lm^{-1}}$. Independent summation of the publicly tabulated rounded responses gives $0.001326213138298164\ \mathrm{W\,lm^{-1}}$, a relative difference of $-3.83 \times 10^{-8}$. The named toolbox constant remains the production convention. This distinction records the precision of the tabulated reconstruction rather than replacing the official normaliser to force identical last bits. The six negative near-360 nm samples in four selected spectra change photopic integration by at most $7.05 \times 10^{-10}$ after nonnegative projection; the other primary quantities are unchanged.

The archived reconstruction reports that all 13 external wavelength wise means reconstruct exactly from the recovered corrected source arrays. Their 117 target combinations reproduce to a maximum relative difference of $7.78 \times 10^{-16}$. The 54 daylight summaries reconstruct from 32,382 derived records with the archived date weights. The daylight check is a processed record reconstruction, distinct from a new independent reintegration of every raw daylight spectrum.

The source reconstruction results in this section are retained from the supplied provenance and verification records. The integrated release reruns calculations from the exported operators, selected spectra, saved mixtures and scalar source integrals. It does not claim a new reconstruction of the complete DESI FITS catalogue, all response curves or every external and daylight spectrum. Those stages require the original inputs and their applicable access terms, listed in S12. Finite numerical agreement therefore remains distinct from calibration and environmental representativeness.

### S6.3 Reproducible checks and preserved numerical representation

The release entry point runs the rational endpoint verifier, baseline and paired design analyses, external tolerance checks, the worked example, the instrument extension and separate numerical checks on the retained arrays. The public worked example executes 168 arithmetic checks, and the instrument extension executes 407 checks. The archived development records additionally retain the 34 core unit tests, 47 analytical figure checks and 180 full source worked example checks; these historical counts are not presented as new executions where their source dependencies are absent. Each suite has its own denominator and scope. The release log records actual commands, environment versions and return codes, together with numerical discrepancies and residuals rather than exit codes alone.

The journal data supplement provides the integrated discrete arrays needed for exact endpoint verification and revision analyses. Each exported array preserves its original dtype, shape and numerical bytes, with a per array hash and a mapping to the unchanged original operator archive. The projected NPZ container has its own distinct archive hash. Spectral reconstruction is an additional route that requires the source specific inputs listed in the retrieval record. Recomputed floating point integrals are comparisons; they do not overwrite the arrays defining the rational problem.

The extension entry point constructs observer catalogues from all 112 original records, solves 112 programmes for the enlarged family, and generates 48 operational records spanning two channel sets, four bounds, two observation models and three tolerances. A separate implementation reaggregates the stored values and checks a direct dual, monotonicity under added atoms and the DRL comparison. The integrated audit additionally solves 224 primal and 224 explicit dual programmes across the original and enlarged families. Its maximum absolute K difference is $2.494 \times 10^{-13}$, maximum primal dual objective gap $3.105 \times 10^{-13}$, and maximum primal constraint residual $1.047 \times 10^{-13}$. These implementations use the same exported operators and HiGHS solver; they establish code level consistency rather than independent calibration, experiments or solver independence. The logs retain the full numerical values.

### S6.4 Executed verification of the extended analyses

Actual main grid execution comprised 16,384 primal and 16,384 explicit dual LPs. Maximum primal dual gap was $1.5601 \times 10^{-12}$; maximum primal residual $2.1846 \times 10^{-11}$, dual residual $3.3805 \times 10^{-12}$ and normalisation residual $2.0626 \times 10^{-11}$. Conservative K enclosures have maximum width $3.8276 \times 10^{-10}$. The verification covers 57,344 single band additions, 8,192 family enlargement comparisons and 12,288 bound enlargement comparisons, with no wrong direction discrepancy above $2 \times 10^{-7}$; the largest wrong direction discrepancy was $7.42 \times 10^{-13}$. The floor was checked for every case. Original operator SHA-256 is 819bfc2c5f6466bfdcb10856705f01eb27f68421bfddd1c8d1079077da4cc4ed.

The fresh baseline replay solved 224 primal and 224 explicit dual programmes, with maximum factor difference $2.49 \times 10^{-13}$ and maximum objective gap $3.11 \times 10^{-13}$. These are newly executed processed input checks. The archive retains the earlier 12,150 endpoint certificates and 63 Farkas certificates with their original verification level. The extended design calculations additionally reconstruct 4,096 sparse primal witnesses exactly and perform 208 separately implemented HiGHS interior point checks, with maximum factor disagreement $3.96 \times 10^{-14}$. A further 512 primal dual pairs evaluate the Strix convention sensitivity. Exact robust repairs cover 864 consequential ordered state pairs. Source reconstruction, exact stored operator verification and external agreement remain distinct evidence levels.

## S7 Predictive baselines and objective dependent measurement design

Predictive fitting and uniform guaranteed recovery optimise different objectives. Their side-by-side results disclose the implications of the target catalogue, spectral family, band bank and tolerance selection.

### S7.1 Four comparators fitted on construction nights

Let $C_j = Q_j/y_j$ on the 221 construction nights. The historical fixed coefficient $C_G = \exp[\mathrm{mean}(\log C_j)]$ minimises squared log error. The absolute log fixed coefficient $C_A = \exp[\mathrm{median}(\log C_j)]$ minimises absolute log error. Both retain equal weight per construction night. The historical regression fits $\log(Q/y) = a + b\log(z/y)$ by ordinary least squares. The absolute log regression uses the same covariate and unpenalised least absolute deviations, fitted separately for each target through a linear programme. All fits use construction records only and are applied to the excluded collections without refitting. This describes the data partition, not a claim of prospective registration.

Candidate ranking uses the original five construction folds, given by row position modulo five, and the mean absolute log error averaged equally over the eight primary targets. The historical 430–530 nm band remains the comparison channel for all four estimators. Repeating candidate selection with the least absolute deviation fits selects that same band for both base responses. The SQM scores are 0.0176235 for ordinary least squares and 0.0175056 for absolute deviations; the corresponding photopic scores are 0.00963479 and 0.00955035. Both loss functions are retained as matched retrospective comparators.

Table S8. SQM: median multiplicative prediction errors on 151 excluded DESI nights.

| Target | Geometric constant | Median constant | Two channels: OLS | Two channels: LAD |
| --- | --- | --- | --- | --- |
| Human photopic | 1.09268 | 1.05070 | 1.01913 | 1.01941 |
| Human scotopic | 1.07983 | 1.06543 | 1.00817 | 1.00795 |
| Human melanopic | 1.12351 | 1.08193 | 1.00405 | 1.00373 |
| Culex photon | 1.01343 | 1.01439 | 1.01083 | 1.01074 |
| Hyla formal energy | 1.02686 | 1.02700 | 1.00932 | 1.00913 |
| Strix photon | 1.11107 | 1.07390 | 1.00729 | 1.00792 |
| Drosophila Rh5 photon | 1.18919 | 1.10895 | 1.02221 | 1.02135 |
| Drosophila Rh6 photon | 1.11341 | 1.07065 | 1.02699 | 1.02483 |

Each constant and regression uses the 221 construction nights only. Both regressions use the construction selected 430–530 nm channel. OLS denotes ordinary least squares; LAD denotes least absolute deviations. Full errors and grouped summaries are supplied as CSV.

The individual prediction record retains each target, spectral unit, signed and absolute log error, multiplicative error and colour extrapolation flag. Summary files supply mean absolute log loss, the median, 95th percentile and maximum multiplicative errors, fractions within 1.05, 1.10 and 1.25, and equal site night weighted external loss. The tables below report the medians for matched samples. The reference coefficient fitted to one loss need not minimise a different summary on an external sample.

Table S9. SQM: median multiplicative prediction errors on 13 external sessions from eight site nights.

| Target | Geometric constant | Median constant | Two channels: OLS | Two channels: LAD |
| --- | --- | --- | --- | --- |
| Human photopic | 1.26608 | 1.19361 | 1.12943 | 1.12321 |
| Human scotopic | 1.07179 | 1.04480 | 1.01114 | 1.01158 |
| Human melanopic | 1.13960 | 1.07582 | 1.02429 | 1.02428 |
| Culex photon | 1.11662 | 1.12158 | 1.11255 | 1.11324 |
| Hyla formal energy | 1.06074 | 1.06059 | 1.08088 | 1.08049 |
| Strix photon | 1.14502 | 1.09174 | 1.04098 | 1.04004 |
| Drosophila Rh5 photon | 1.21677 | 1.09804 | 1.02282 | 1.02388 |
| Drosophila Rh6 photon | 1.18763 | 1.12338 | 1.06951 | 1.06779 |

Each constant and regression uses the 221 construction nights only. Both regressions use the construction selected 430–530 nm channel. OLS denotes ordinary least squares; LAD denotes least absolute deviations. Full errors and grouped summaries are supplied as CSV.

Table S10. Photopic: median multiplicative prediction errors on 151 excluded DESI nights.

| Target | Geometric constant | Median constant | Two channels: OLS | Two channels: LAD |
| --- | --- | --- | --- | --- |
| Human photopic | 1.00000 | 1.00000 | 1.00000 | 1.00000 |
| Human scotopic | 1.17376 | 1.09173 | 1.00619 | 1.00629 |
| Human melanopic | 1.21677 | 1.11628 | 1.00334 | 1.00334 |
| Culex photon | 1.08782 | 1.04479 | 1.00940 | 1.00850 |
| Hyla formal energy | 1.12367 | 1.06381 | 1.00752 | 1.00654 |
| Strix photon | 1.20539 | 1.12079 | 1.00525 | 1.00558 |
| Drosophila Rh5 photon | 1.29301 | 1.14803 | 1.01932 | 1.01782 |
| Drosophila Rh6 photon | 1.01922 | 1.01958 | 1.01330 | 1.01204 |

Each constant and regression uses the 221 construction nights only. Both regressions use the construction selected 430–530 nm channel. OLS denotes ordinary least squares; LAD denotes least absolute deviations. Full errors and grouped summaries are supplied as CSV.

For the SQM melanopic target, mean absolute log error on excluded DESI nights is 0.120664, 0.112844, 0.004991 and 0.005003 in the table’s method order. External session weighted values are 0.151635, 0.094048, 0.022305 and 0.022296. Equal site night weighting gives 0.175182, 0.117595, 0.020290 and 0.020352. Thus the additional channel’s contribution remains under the stronger fixed comparator and under grouped external weighting, while the small ordering difference between regression fits depends on the chosen summary.

Table S11. Photopic: median multiplicative prediction errors on 13 external sessions from eight site nights.

| Target | Geometric constant | Median constant | Two channels: OLS | Two channels: LAD |
| --- | --- | --- | --- | --- |
| Human photopic | 1.00000 | 1.00000 | 1.00000 | 1.00000 |
| Human scotopic | 1.33223 | 1.19809 | 1.04054 | 1.04106 |
| Human melanopic | 1.39721 | 1.22682 | 1.02507 | 1.02480 |
| Culex photon | 1.13078 | 1.07398 | 1.01129 | 1.01283 |
| Hyla formal energy | 1.18928 | 1.10325 | 1.01096 | 1.00894 |
| Strix photon | 1.43592 | 1.27396 | 1.06785 | 1.06872 |
| Drosophila Rh5 photon | 1.45903 | 1.22011 | 1.02882 | 1.03437 |
| Drosophila Rh6 photon | 1.04847 | 1.04580 | 1.08114 | 1.08525 |

Each constant and regression uses the 221 construction nights only. Both regressions use the construction selected 430–530 nm channel. OLS denotes ordinary least squares; LAD denotes least absolute deviations. Full errors and grouped summaries are supplied as CSV.

## S7.2 Uniform design on the construction family

For each of two base responses and seven 100 nm candidate bands, the paired programme is solved for all eight primary targets on the 221 construction atoms at $\epsilon = 0.02$. Each design’s largest factor is the maximum over those eight targets. The predictive score and the uniform factor answer different questions: the former averages errors over held out construction folds, while the latter protects the least well recovered positive mixture in the admitted family. A target specific design minimises that target’s uniform factor.

Table S12. SQM: uniform multiplicative design factors on the construction cone at ±2 per cent bounds.

| Band (nm) | Largest factor | Melanopic factor | Limiting target |
| --- | --- | --- | --- |
| 380–480 | 1.143868 | 1.122075 | Strix photon |
| 430–530 | 1.154558 | 1.045917 | Drosophila Rh6 photon |
| 480–580 | 1.503810 | 1.301427 | Drosophila Rh5 photon |
| 530–630 | 1.224878 | 1.182164 | Drosophila Rh5 photon |
| 580–680 | 1.230342 | 1.184601 | Drosophila Rh5 photon |
| 630–730 | 1.276044 | 1.211261 | Drosophila Rh5 photon |
| 680–780 | 1.333554 | 1.204002 | Drosophila Rh5 photon |

Floating point primal and explicit dual programmes agree within the declared tolerances. These are integrated operator results, distinct from the original band selected for prediction and from rational endpoint certificates.

Table S13. Photopic: uniform multiplicative design factors on the construction cone at ±2 per cent bounds.

| Band (nm) | Largest factor | Melanopic factor | Limiting target |
| --- | --- | --- | --- |
| 380–480 | 1.157650 | 1.135376 | Strix photon |
| 430–530 | 1.119878 | 1.040652 | Drosophila Rh6 photon |
| 480–580 | 1.380229 | 1.274787 | Drosophila Rh5 photon |
| 530–630 | 1.507450 | 1.365611 | Drosophila Rh5 photon |
| 580–680 | 1.610388 | 1.466887 | Drosophila Rh5 photon |
| 630–730 | 1.728379 | 1.518810 | Drosophila Rh5 photon |
| 680–780 | 1.754278 | 1.509250 | Drosophila Rh5 photon |

Floating point primal and explicit dual programmes agree within the declared tolerances. These are integrated operator results, distinct from the original band selected for prediction and from rational endpoint certificates.

For SQM, the largest factor objective selects 380–480 nm: its maximum 1.143868 is limited by the owl photon target. The historical prediction band 430–530 nm has maximum 1.154558, limited by Rh6, and supplies a smaller melanopic factor, 1.045917 rather than 1.122075. The ideal photopic base instead selects 430–530 nm for both its largest factor and melanopic objectives, with factors 1.119878 and 1.040652. The seven alternatives therefore reveal an objective dependent change for one base response, not a universal preference for a particular filter.

### S7.3 Complete family comparisons

The complete coefficient variability over all 372 nights is a descriptive comparison rather than a training guarantee. Its maximum to minimum ratios are retained below, including the separate historical owl energy index. Figure S16 plots all individual primary coefficients, their interquartile intervals and extremes for both base responses. Scaling for display uses each target’s own construction geometric mean; it does not impose a common physiological scale.

Table S14. Maximum to minimum coefficient ratios over 372 DESI nights.

| Observer | SQM response | Ideal photopic |
| --- | --- | --- |
| Photopic | 1.621 | 1.000 |
| Scotopic | 1.466 | 2.159 |
| Melanopic | 1.734 | 2.575 |
| Culex | 1.153 | 1.498 |
| Hyla formal | 1.196 | 1.710 |
| Strix photon | 1.708 | 2.494 |
| Rh5 restricted | 2.175 | 3.526 |
| Rh6 restricted | 1.728 | 1.212 |
| Historical Strix energy | 1.731 | 2.534 |

Ratios describe variation within each quantity. The historical energy row is outside the eight primary targets; its photopic comparator is calculated from the preserved integrated operators.

## S7.4 Secondary uniform factors from descriptive coefficient ranges

### S7.4.1 Secondary calculation and rounding envelopes

Let $C_{s,j} = q_{s,j}/b_j > 0$ for each of the 372 reported spectral atoms under one original response model. In the full nonnegative cone, the coefficient of a mixture is a convex average of these atom coefficients, weighted by their instrumental signals. Its smallest and largest values are consequently the smallest and largest atom coefficients. Combining this fact with the allowed amplitude variation gives

$$\Gamma_s = \rho R_s, \qquad K_s^* = \sqrt{\rho R_s}, \qquad R_s = \frac{\max_j C_{s,j}}{\min_j C_{s,j}}. \tag{S26}$$

Equation (S26) is the single channel result already established in S5.1.1, evaluated here for every observer and both original responses. It uses the documented range ratio directly. The procedure creates neither individual spectra nor distributions from summary statistics. The family comprises all 372 shapes in the descriptive comparison; it is distinct from the construction family and supplies a retrospective uniform requirement rather than a fresh excluded sample test.

For each displayed ratio we propagate $R_s - 0.0005$ to $R_s + 0.0005$, intersected with $R_s \geq 1$. This last digit envelope covers rounding sensitivity at the documented three decimal precision and is not a probabilistic interval. The photopic self response uses the exact identity $R_s = 1$. The central values in table S15 have three decimal display precision; full calculated centres and both rounding endpoints are supplied in single_channel_precision.csv. Decisions use the envelopes, rather than rounded displayed factors.

Table S15. Best uniform factors derived from the reported coefficient ranges.

| **Observer** | **SQM** $\varepsilon = 0$ | **Photopic** $\varepsilon = 0$ | **SQM** $\varepsilon = 0.02$ | **Photopic** $\varepsilon = 0.02$ | **SQM** $\varepsilon = 0.05$ | **Photopic** $\varepsilon = 0.05$ |
| --- | --- | --- | --- | --- | --- | --- |
| Photopic | 1.273 | 1.000 | 1.299 | 1.020 | 1.339 | 1.051 |
| Scotopic | 1.211 | 1.469 | 1.235 | 1.499 | 1.273 | 1.545 |
| Melanopic | 1.317 | 1.605 | 1.343 | 1.637 | 1.384 | 1.687 |
| Culex | 1.074 | 1.224 | 1.095 | 1.249 | 1.129 | 1.287 |
| Hyla formal | 1.094 | 1.308 | 1.116 | 1.334 | 1.150 | 1.375 |
| Strix photon | 1.307 | 1.579 | 1.333 | 1.611 | 1.374 | 1.660 |
| Rh5 restricted | 1.475 | 1.878 | 1.505 | 1.916 | 1.550 | 1.974 |
| Rh6 restricted | 1.315 | 1.101 | 1.341 | 1.123 | 1.382 | 1.157 |

Photopic columns refer to the ideal response, not a commercial luxmeter. Values are central evaluations of $K_s^* = \sqrt{\rho R_s}$ for the cone generated by all 372 reported shapes. Last digit envelopes, their propagation and all tolerance decisions are supplied in the data archive. They are separate from the original excluded observation results and from any new TESS spectral evaluation.

For a requested factor $T$, the permitted signal bound satisfies

$$\varepsilon \leq \frac{T^2 - R_s}{T^2 + R_s}. \tag{S27}$$

This gives an attainable nonnegative bound only when $T^2 \geq R_s$. A negative right hand side identifies a requirement beyond this single channel even at exact signal. For $R_s = 1$, the expression reduces to the signal floor criterion already given in the article. Rounding envelopes are propagated through both the factor and this signal budget.

### S7.4.2 Target decisions and numerical controls

The calculation evaluates 48 combinations of response, observer and signal bound, and 192 decisions using $T = 1.05$, 1.10, 1.25 and 1.50. All 192 decisions are separated from their thresholds throughout the last digit envelopes. At $\varepsilon = 0.02$, factor 1.05 is supported for the photopic self target. At factor 1.10, that target and SQM transfer to *Culex* are supported. At factor 1.25, the SQM model supports scotopic, *Culex* and the formal *Hyla* index; the ideal photopic response supports photopic, *Culex* and restricted Rh6. These results concern each target’s own optical quantity and maintain the biological definitions in article table 1.

Restricted Rh5 gives the largest factor across all eight targets for both response models, approximately 1.505 for SQM and 1.916 for the ideal photopic response at $\varepsilon = 0.02$. The ideal photopic response remains more informative for its own target and for restricted Rh6, while the ordering is reversed for the other six targets. This is a comparison of the two stated response models within the represented family, rather than a classification of all physical photometers or environments. TESS-W receives no spectral factor in table S15 because the calculation retains the original two response models.

Formula verification uses additional, explicitly artificial two atom controls with $b = (1,1)$ and $q = (1, R)$. The exact primal pair $v = (1,0)$ and $u = (0, \rho)$ attains $\rho R$. The exact dual choice $\alpha = R$, $\beta = 0$ and $\eta = \rho R$ satisfies both componentwise inequalities in (S10). Checks cover $R = 1$, 1.153, 1.212, 1.734, 2.175 and 3.526 at the three signal bounds. Separate floating point linear programmes recover the same objectives. These synthetic matrices verify the algebra and software; they are not reconstructed DESI operators. Positive scaling, uncertainty monotonicity, rounding decisions and the photopic identity are tested separately.

## S7.5 Reconstructed extremal spectra and wavelength contributions

We examine the competing SQM + 380–480 nm and SQM + 430–530 nm designs through saved optimisation witnesses for the Strix photon, restricted Rh6 photon and human melanopic targets. The archived witness reconstruction combines the 221 construction atoms after division by their calculated SQM integrals. Its stored wavelength array, mixture coefficients and responses define the diagnostic spectral reconstruction; the native vacuum sampling of the individual A/B display is retained separately. Upper and lower mixtures share the same subsequent display scale. Internal median scaling of targets and channels conditions the programmes and is not applied again as an additional spectral normalisation. The release preserves the reconstructed arrays and their provenance rather than presenting them as newly measured skies.

The archived reconstruction independently integrated every rebuilt witness mixture with the SQM weighting and the specified 100 nm top hat response. Ratios of target operator values reproduce the saved primal extrema within floating point tolerance. The human melanopic integration used the saved endpoint aware operator for numerical comparisons; direct trapezoidal integrations of the plotted kernel differ by at most approximately 0.081 per cent, a numerical grid/alignment distinction rather than a physical spectral observation. The recorded signed target contrast was integrated wavelength by wavelength with the appropriate energy or photon response and checked against the target operator difference. Both solutions were shown compatible with one observation: for each channel, the intersection $[\max(b_1,b_2)/1.02, \min(b_1,b_2)/0.98]$ is nonempty. No independently rescaled witness was used.

380-480 nm, Strix photon: $K = 1.143868265$; saved to reconstructed extremal ratio discrepancy = 2.2e-16. Compatible observation intervals: 1.08544215–1.08544215 for the SQM normalised base channel, and 0.43896333–0.43896333 for the additional band. Original construction atom indices and sparse primal weights are included in the companion machine readable check record.

430-530 nm, Drosophila Rh6 photon: $K = 1.154557736$; saved to reconstructed extremal ratio discrepancy = 2.2e-16. Compatible observation intervals: 1.10730573–1.10730573 for the SQM normalised base channel, and 0.40778803–0.40778803 for the additional band. Original construction atom indices and sparse primal weights are included in the companion machine readable check record.

380-480 nm, Human melanopic: $K = 1.122074913$; saved to reconstructed extremal ratio discrepancy = 4.4e-16. Compatible observation intervals: 1.01316832–1.01316832 for the SQM normalised base channel, and 0.44655735–0.44655735 for the additional band. Original construction atom indices and sparse primal weights are included in the companion machine readable check record.

430-530 nm, Human melanopic: $K = 1.045916723$; saved to reconstructed extremal ratio discrepancy = 4.4e-16. Compatible observation intervals: 1.13646633–1.13646633 for the SQM normalised base channel, and 0.40613004–0.40613004 for the additional band. Original construction atom indices and sparse primal weights are included in the companion machine readable check record.

For the Strix photon limiting pair under 380–480 nm, the principal positive contrast in the representative spectral witness lies from 430 to 600 nm. For the Rh6 photon limiting pair under 430–530 nm, roughly 70.7 per cent of signed contrast is integrated from 600 to 700 nm, with 29.6 per cent from 530 to 600 nm. These are proportions of signed net contrast for this specific witness, not fractions of emitted optical power or allocations to identified artificial sources. Distinct primal solutions may attain the same optimum. The cone geometry, rather than an asserted unique sky mixture, supports the reported conditional guarantee.

Figure S8 connects the complete seven band objective comparison to the two competing designs and their spectral witnesses. Figure S5 retains the four cumulative signed contrasts, including both melanopic examples. The underlying nonnegative mixture coefficients and target integrals are supplied with the numerical companion. Original source spectra and response curves retain their own provenance and access terms.

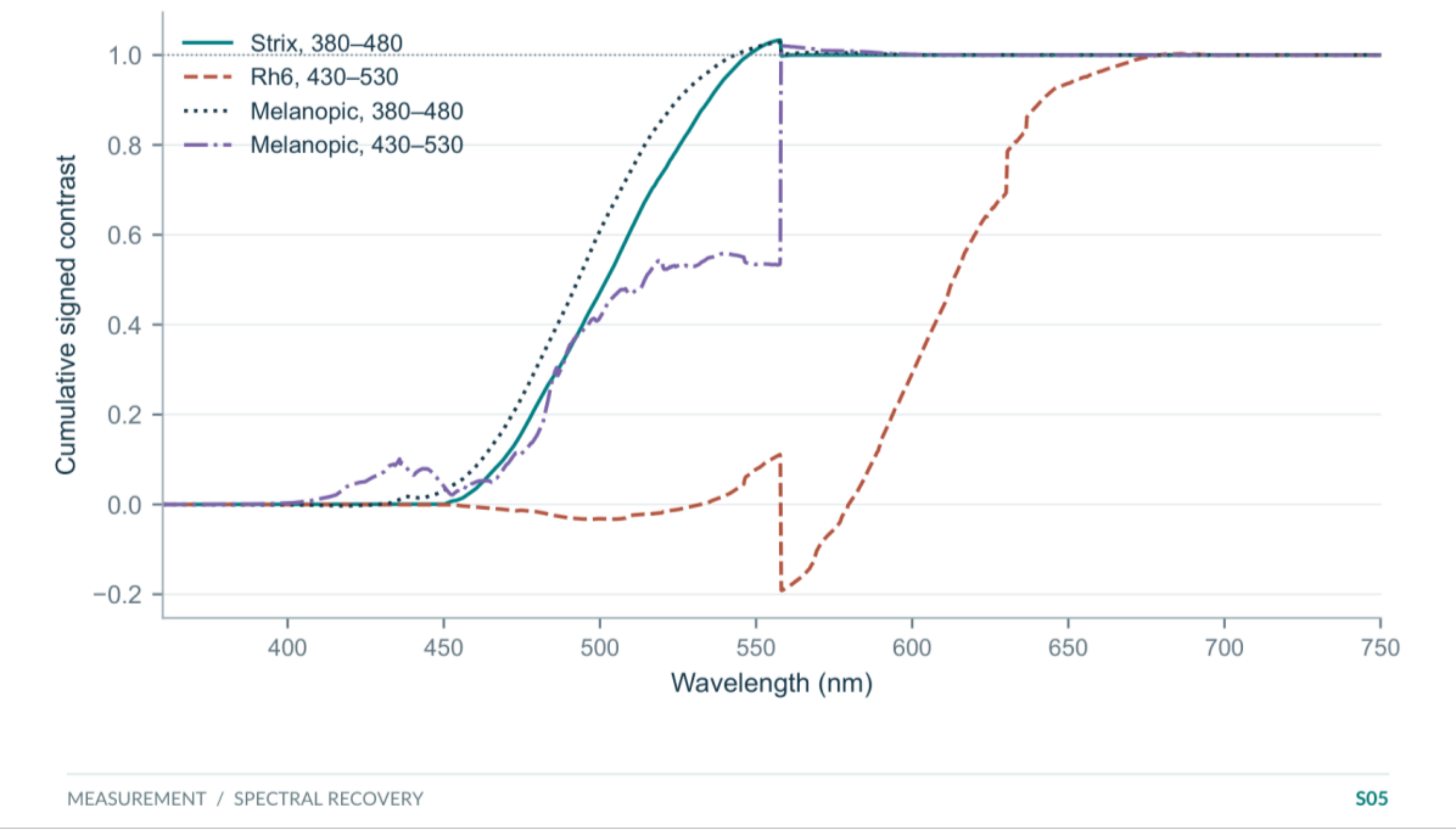

Figure S5. Normalised cumulative signed difference of target integrated reconstructed spectral mixtures for the Strix photon, restricted Rh6 photon and melanopic examples. Calculated from stored spectral sources and primal witnesses; not an independently measured difference between two sky spectra. Curves use the correct energy or photon target response, with the human endpoint aware operator retained for numeric targets.

### S7.6 Observer catalogue sensitivity and the identity of limiting targets

The 112 archived paired programmes comprise two baseline responses, seven contiguous 100 nm channels and eight primary optical targets (three human and five animal response weightings) at ±2 per cent rectangular bounds. Every observer catalogue is evaluated by taking the maximum saved K across its constituent targets for each band, then selecting the smallest of the seven maxima. No nonlinear model is refitted and the archived primal and dual witnesses remain unmodified. The extension covers all eight individual target exclusion catalogues for each base response, a human catalogue, an animal catalogue, the four animal targets excluding restricted Rh6, and selected individual responses. The machine readable table, independent stdlib reaggregation and full band specific results accompany the public numerical extension. Figure S6 and Table S16 report the relevant distinctions. The 0.000279 margin after excluding Rh6 is a near tie in K; it should not be interpreted as a large change in achievable measurement performance.

Table S16 summarises the principal observer catalogues for SQM. The full numerical CSV also provides all eight exclusions individually, both instrument baselines, every limiting target and the next best band. All recorded factors refer to the admitted 221-night construction family and ±2 per cent bounds unless explicitly labelled as the enlarged shape family scenario.

Table S16. Preferred channel and limiting target for representative SQM observer catalogues. Complete sensitivity and individual target exclusion rankings are machine readable.

| Catalogue | Best band (nm) | Minimax K | Limiting target |
| --- | --- | --- | --- |
| All eight targets | 380-480 | 1.143868 | Strix photon |
| Human references | 380-480 | 1.122075 | Human melanopic |
| Animal responses | 380-480 | 1.143868 | Strix photon |
| Animals except Rh6 | 430-530 | 1.119577 | Drosophila Rh5 photon |
| Melanopic alone | 430-530 | 1.045917 | Human melanopic |
| Leave out Drosophila Rh6 photon | 430-530 | 1.143590 | Human photopic |

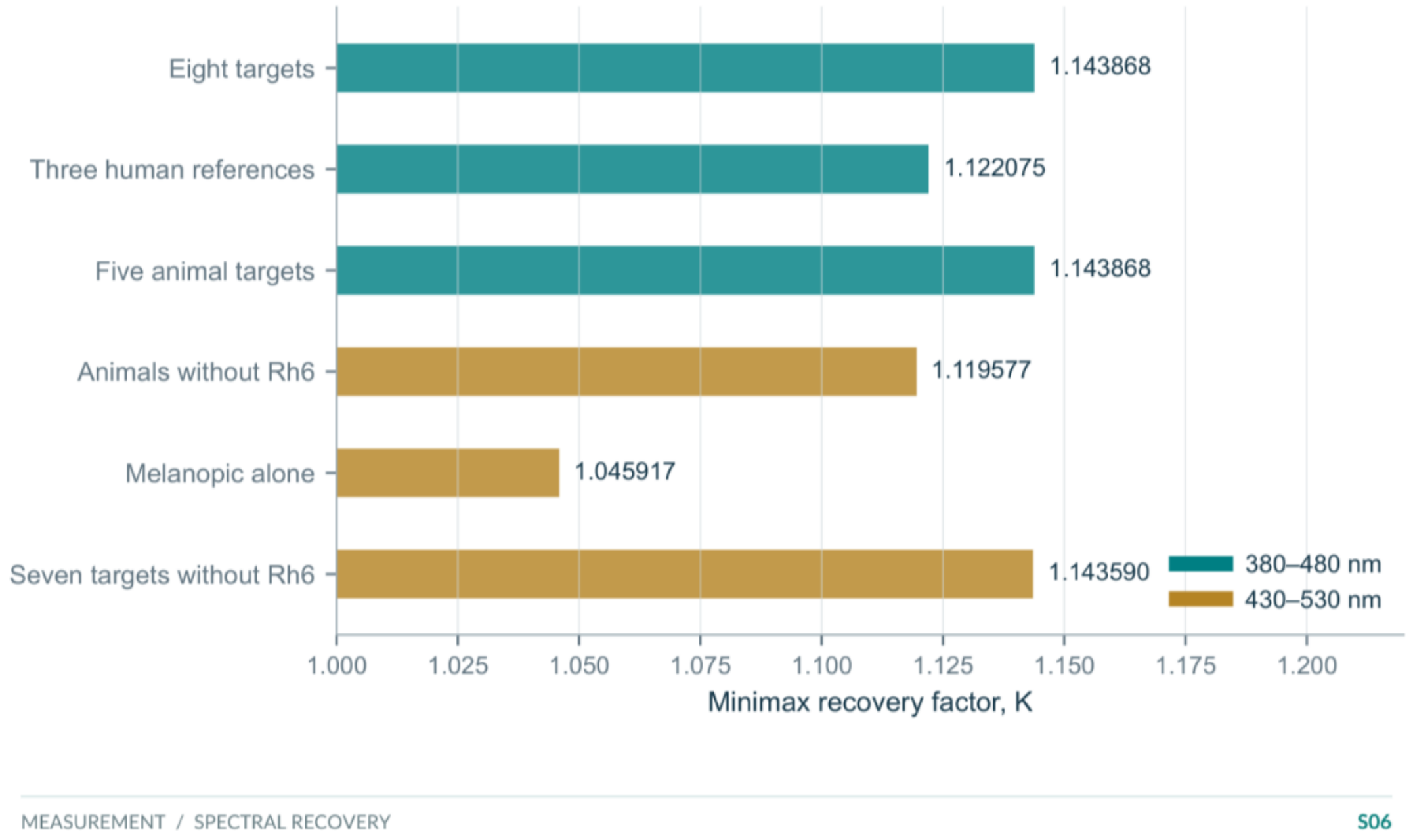

Figure S6. Minimax factors for selected observer catalogues. Bars begin at unity and indicate the factor beyond exact recovery; colour encodes the optimal 100 nm supplementary SQM channel. The seven target change excluding Rh6 is numerically small, as documented in the full table.

### S7.7 Exhaustive minimum cardinality and all alternatives

For channel by atom matrix $B$, strictly positive target vector $q$ and $\rho=(1+\varepsilon)/(1-\varepsilon)$, the square of the uniform recovery factor is the maximum of $q \cdot u$ subject to $q \cdot v=1$, $B u \le \rho B v$, $B v \le \rho B u$ and $u,v \ge 0$. The componentwise ratio inequalities are equivalent to the existence of a common reported observation whose independent rectangular bounds contain the two spectra. All archived atoms have positive target values and are visible to the base row; amplitude remains free. Dividing each column by its target value gives variables with unit target sum, and positive row scaling improves conditioning without changing the optimisation problem.

With the resulting matrix $R$, the explicit dual minimises $\tau$ subject to $R^T\alpha-\rho R^T\beta \ge 1$, $\rho R^T\alpha-R^T\beta \le \tau$ and $\alpha,\beta \ge 0$. Every primal and explicit dual was solved separately using SciPy 1.18.1 and HiGHS. A numerical enclosure was then formed directly from the original operator values. Increasing the multiplier on the positive base row repairs a first dual constraint residual; increasing $\tau$ encloses the second constraint. Arithmetic guards are $10^{-12}$ times the relevant sum of absolute coefficients, exceeding the standard binary64 gamma_n dot product bound at all executed dimensions.

For positive observation bounds, primal residuals are repaired by adding the same amount of one strictly positive atom to both compatible spectra. Each ratio constraint left side then decreases by $(\rho-1)$ times that atom's response and the added amount. The repaired ratio supplies a lower bound. Under exact observations this source of slack disappears: sparse primal supports are instead reconstructed with exact rational arithmetic, taking the unchanged stored binary64 B and q arrays as exact input numbers. Positivity, all channel equalities and target normalisation are verified exactly. These certificates establish statements about the stored numerical model; they do not assign exactness to experimental response functions.

A subset meets the requested factor only when its upper enclosure lies at or below the threshold. Minimum cardinality is established only when every lower cost subset has a lower enclosure above the threshold. All satisfying subsets at that cardinality are reported. Inclusion minimal subsets and nondominated cost factor alternatives are supplied separately. No numerical enclosure straddles any requested decision threshold in the executed grid. This procedure neither assumes a greedy optimum nor silently chooses one representative from a tied set.

The common floor $K \geq \mathrm{sqrt}(\rho)$ follows by choosing $u=\rho\, v$ for any positive atom mixture. A nonnegative exact representation $q=B^{T}c$ is sufficient for equality: applying c to the channel inequalities bounds $q \cdot u$ by $\rho\, q \cdot v$. For exact observations, membership in the row span suffices for exact recovery, subject to the positivity and visibility conditions. Negative coefficient response matching does not generally attain the positive rectangular bound floor. Derived differences are not treated as new independent measurements.

Exhaustive measurement selection turns the recovery factor into a concrete channel requirement. We evaluated all 128 subsets of the seven ideal bands, retaining either the SQM model or the ideal photopic response, for every original target in both declared spectral families. At rectangular ±2 per cent observation bounds, a uniform factor of 1.05 for the complete eight target catalogue requires five added channels with the SQM model on the 221-shape family, or four with the photopic base. These are six and five measured channels in total. The unique minimum cardinality SQM set comprises 380–480, 430–530, 480–580, 530–630 and 580–680 nm; its largest factor is 1.048606619, limited by the adopted Strix photon quantity. Every one of the 99 lower cost subsets is excluded by a validated lower bound; the smallest of their catalogue factors is at least 1.059468325. The unique photopic set comprises 380–480, 430–530, 480–580 and 580–680 nm, with largest factor 1.048773108; all 64 lower cost subsets have factors of at least 1.053751968.

The environmental family changes this decision. After appending the 13 external session means to form the declared 234-shape family, even all seven additions yield a Strix limited factor of 1.058083530 with either base. The 1.05 requirement is therefore insufficiently served by this candidate bank. At a requested factor of 1.10, the enlarged family requires four additions to SQM and three to photopic, compared with three for either base on the original family. A factor of 1.25 needs one addition in all four configurations. These results concern the stated bank of ideal bands; they do not establish impossibility for other sensors, or validate the enlarged family on the sessions included in its construction.

Human and animal requirements need distinct designs. At ±2 per cent, the three human reference quantities require three, two and one added SQM channels at factors 1.05, 1.10 and 1.25, respectively, in both families; with the photopic base these counts are two, one and one. Melanopic recovery alone illustrates the cost of family enlargement particularly clearly: the original 430–530 nm addition attains 1.05, whereas the enlarged family requires two additions with either base. The complete catalogue retains all eight definitions, including the formal Hyla index. Restricting the catalogue to experimentally anchored human and animal quantities does not remove the enlarged family Strix limitation.

Calibration assumptions also change cardinality. For the complete original catalogue at factor 1.05, exact observations require four added SQM channels or three added photopic channels; these counts remain four and three at ±1 per cent, and rise to five and four at ±2 per cent. The enlarged family requires four additions with either base under exact observations, and five with SQM or four with photopic at ±1 per cent. At ±5 per cent, the common floor $\sqrt{(1.05/0.95)}=1.051314966$ already excludes a factor of 1.05, irrespective of the candidate subset. Such deterministic bounds are distinct from standard calibration uncertainties.

The evidence tiers were fixed before their design outcomes: H contains human photopic, scotopic and melanopic references; A contains the experimentally anchored Culex whole eye, Strix behavioural and genetically isolated Rh5/Rh6 optical quantities; F is the formal Hyla index. H+A, the animal catalogue including Hyla, and the full original eight target catalogue are all retained. These categories describe support for the optical definitions, not ecological importance. Rh5 is restricted to 380–550 nm and Rh6 to 450–700 nm.

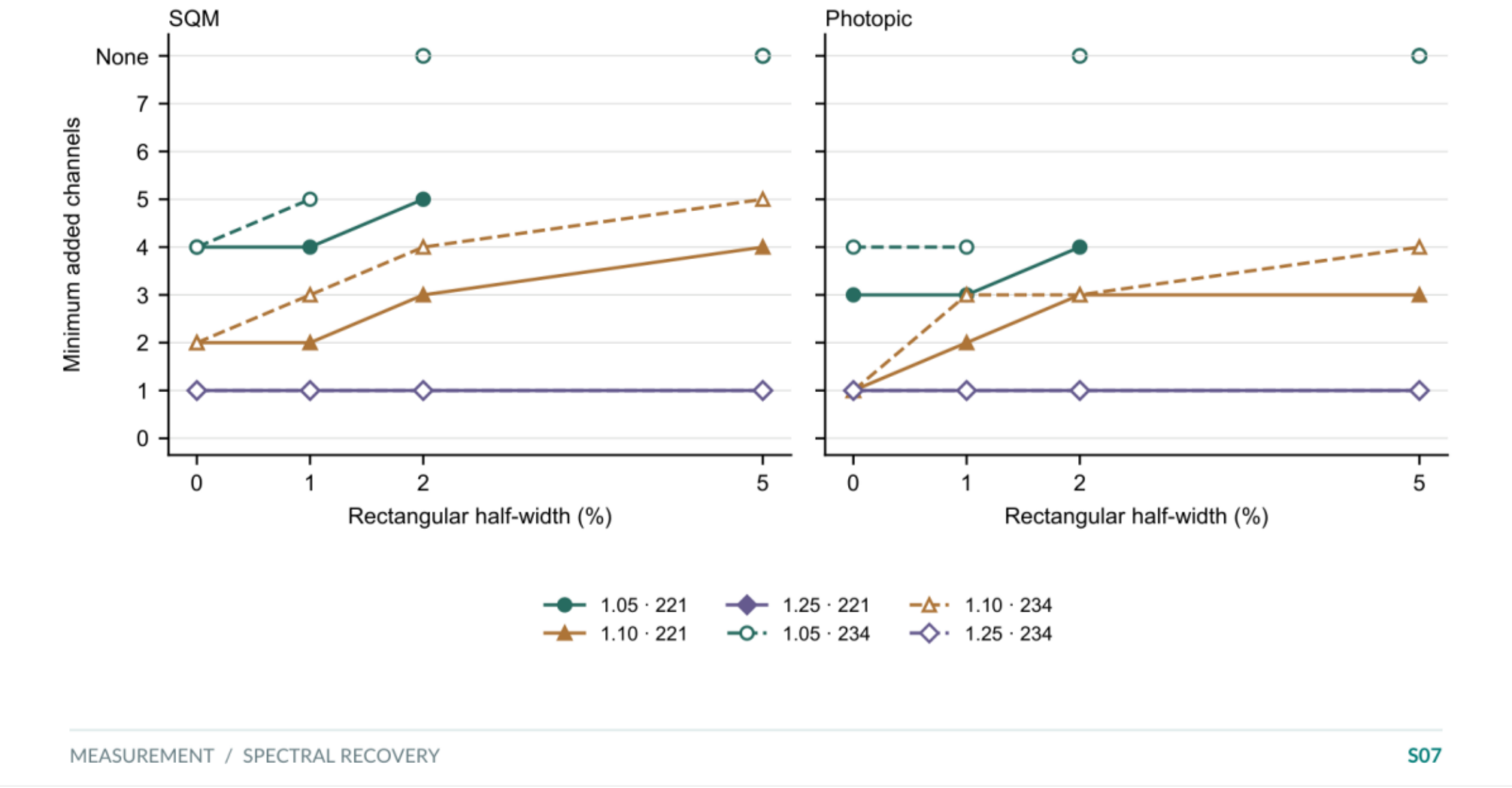

Figure S7. Minimum additional channel count for the complete eight target catalogue as the deterministic rectangular half width changes. Circle, triangle and diamond markers identify requested uniform factors of 1.05, 1.10 and 1.25, respectively. Solid lines with filled markers denote 221 shapes; dashed lines with open markers denote 234 shapes. “None” is a separate insufficiency status, not a channel count, and is not connected to the numerical traces. Overlapping symbols have the same count. These scenarios are deterministic observation bounds and are not conversions from published standard uncertainties.

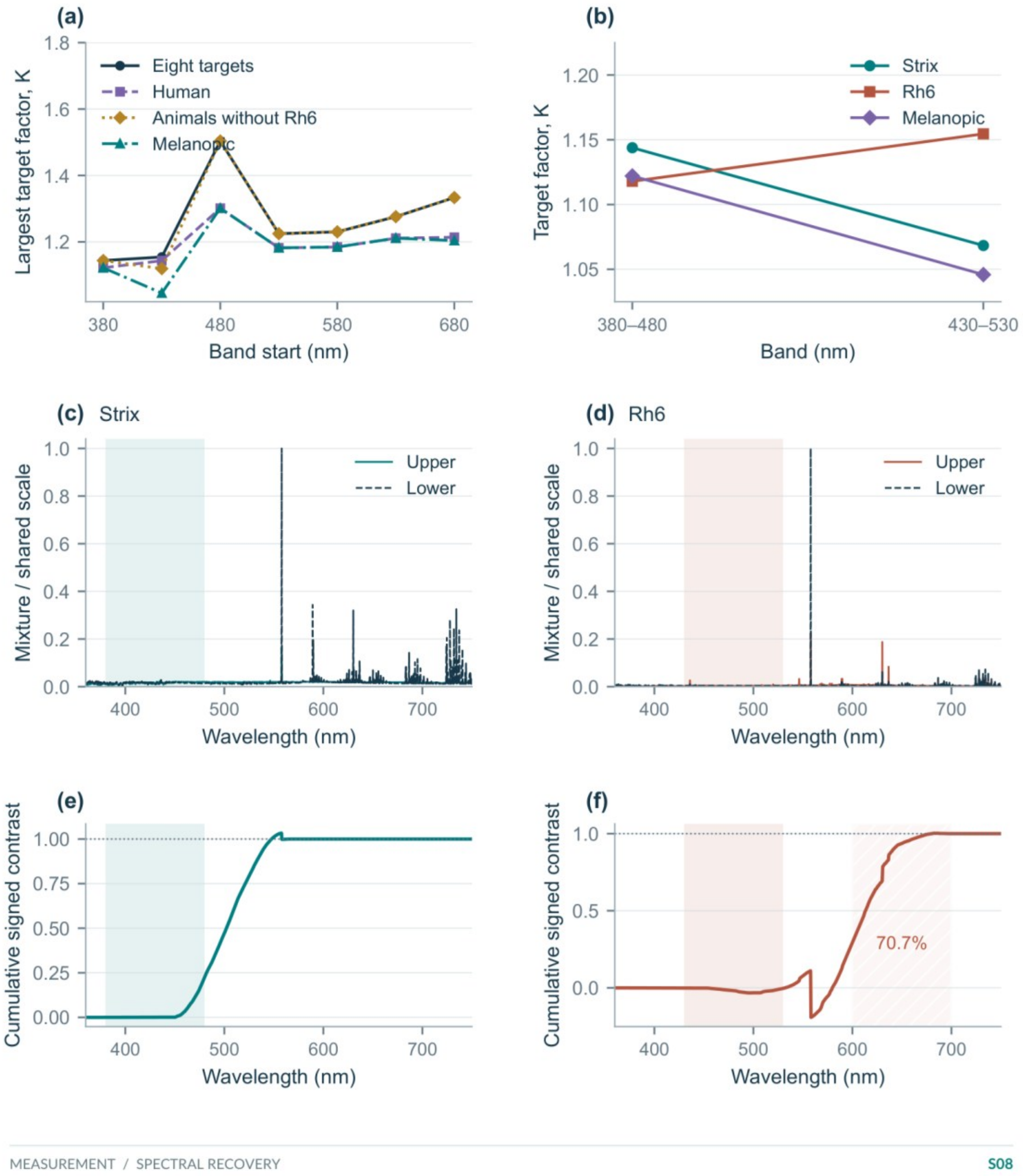

Figure S8. Channel objectives and representative extremal mixtures in the original 221-shape construction family at ±2 per cent rectangular bounds. (a) Largest target factors across seven 100 nm candidates for the stated catalogues and for melanopic recovery alone. (b) Factors for Strix, restricted Rh6 and melanopic targets under the two competing bands. (c, d) Upper and lower spectral witnesses for the limiting Strix pair at 380–480 nm and Rh6 pair at 430–530 nm. Both spectra within a pair are divided by one shared maximum, preserving their relative amplitudes; the two pairs have independent display scales. (e, f) Cumulative signed target contrast divided by the signed net contrast of that pair. Shading identifies the added band; the hatched 600–700 nm region contributes 70.7058 per cent of the Rh6 net contrast. Negative increments remain visible. These are mixtures of measured construction spectra, not new sky observations. The wavelength contribution records and two additional melanopic witnesses are retained in section S7.5 and figure S5.

A further 512-case search substituted the archived historical Strix energy convention at target index 6 for the corrected photon convention at index 5, for all subsets, both bases and both families at ±2 per cent. The minimum cardinality outcomes for the complete, animal and H+A catalogues at 1.05, 1.10 and 1.25 were unchanged. Achieved factors and tied subsets remain separately recorded. This is a documented convention sensitivity, not a model of individual animal variation and not a justification for replacing the primary photon definition.

Table S17. Complete catalogue minimum added channel decisions at ±2 per cent. All subsets and every tied minimum are supplied in operational_design/all_tied_minimum_designs.csv; inclusion minimal and nondominated sets have separate complete files.

| Family | Base | T=1.05 | T=1.10 | T=1.25 |
| --- | --- | --- | --- | --- |
| 221 | SQM | 5; 1 tie | 3; 2 ties | 1; 4 ties |
| 221 | Photopic | 4; 1 tie | 3; 3 ties | 1; 2 ties |
| 234 | SQM | Insufficient | 4; 6 ties | 1; 3 ties |
| 234 | Photopic | Insufficient | 3; 2 ties | 1; 2 ties |

The complete decision archive resolves 672 requested specifications: 606 feasible minima and 66 bank insufficiency outcomes, with no unresolved threshold. These specifications include overlapping catalogues and are not independent trials. The machine readable tables supply every tied subset, its achieved factor and limiting target, together with the best validated lower bound among all cheaper alternatives. The unique original family SQM factor-1.05 minimum is {380–480, 430–530, 480–580, 530–630, 580–680} nm; the photopic minimum omits 530–630 nm. The archive also contains all individual target and evidence tier decisions at every bound scenario.

## S8 External compatibility, containment and requested recovery tolerance

Independent reference data test compatibility, containment, conditional interval width and realised point discrepancy separately, with observations grouped by nights and sites and their geometry retained.

### S8.1 All sessions and all targets

The external record contains 624 cases: thirteen sessions, eight primary targets and six model/design combinations. Each row supplies site, session, site night, source timestamps, reference quantity, compatibility, interval endpoints, geometric midpoint, interval factor, actual multiplicative error, colour extrapolation and adaptation provenance. Finite case denominators accompany the total of thirteen sessions. Incompatible observations have no accepted interval and remain in the denominator. Compatible references outside an interval are displayed explicitly rather than being removed.

For melanopic recovery, the construction only SQM pair is compatible for 11 of thirteen sessions, with all eleven references contained. The ideal photopic pair has eleven compatible sessions and six contained references. Local SQM augmentation admits twelve sessions and contains all twelve melanopic references. Its Rh5 result is eleven contained references among twelve compatible sessions, illustrating why an improvement for one target should not be transferred silently to every response definition. Figure S12 shows each melanopic session relative to its actual reference, with sessions grouped by their eight site nights.

Table S18. Melanopic interval outcomes: width, compatibility and reference containment.

| Domain and design | Median $K$ | Feasible / total | Contained / feasible | Largest midpoint error |
| --- | --- | --- | --- | --- |
| DESI: SQM + band | 1.0429 | 150 / 151 | 149 / 150 | 1.0175 |
| DESI: photopic + band | 1.0386 | 151 / 151 | 150 / 151 | 1.0148 |
| External: SQM + band | 1.0443 | 11 / 13 | 11 / 11 | 1.0394 |
| External: photopic + band | 1.0402 | 11 / 13 | 6 / 11 | 1.0577 |
| External: SQM + band, local augmentation | 1.0513 | 12 / 13 | 12 / 12 | 1.0327 |

Original DESI single channel median factors are 1.315 (SQM) and 1.618 (photopic). Every feasible unaugmented pair interval meets $T = 1.05$ in these reported melanopic comparisons. For augmentation, two cases meet $T = 1.05$ and all 12 meet $T = 1.10$.

## S8.2 Tolerance decisions and observed compliance

The declared grid is 1.02, 1.025, 1.05, 1.075, 1.10, 1.15, 1.20, 1.25 and 1.50. An interval is conditionally accepted when its certified endpoint ratio supports the requested factor. Actual compliance is then evaluated separately against the spectral reference. At 1.05, the SQM pair accepts all eleven compatible external melanopic cases with no actual exceedance. The ideal photopic pair also accepts eleven but four actual midpoint errors exceed 1.05. Local augmentation accepts two at 1.05 and twelve at 1.10, with no actual exceedance among those accepted cases. The complete file reports every target, tolerance and denominator, together with the number of site nights having all their sessions compatible or contained.

Table S19. External accepted cases whose point estimates exceed the requested factor.

| Design | Target | Requested factor | Exceeding / accepted |
| --- | --- | --- | --- |
| Photopic + band | Melanopic | 1.05 | 4 / 11 |
| Photopic + band | Scotopic | 1.05 | 2 / 3 |
| Photopic + band | Strix photon | 1.05 | 6 / 10 |
| SQM + band | Culex | 1.10 | 4 / 11 |
| SQM + band | Strix photon | 1.10 | 1 / 11 |

Acceptance here concerns conditional interval factor. The denominator is the accepted subset for that target and tolerance, not all 13 sessions.

The ideal photopic comparison shows why a narrow conditional interval is not a stand alone empirical coverage probability. Its guarantee applies to a spectrum represented by the admitted family under the declared signal bounds. An external compatible observation can correspond to a different spectral combination whose target lies outside that family interval. The observed containment and midpoint errors identify the environmental support needed for a dependable application. They do not change the mathematical statement of the in family bound.

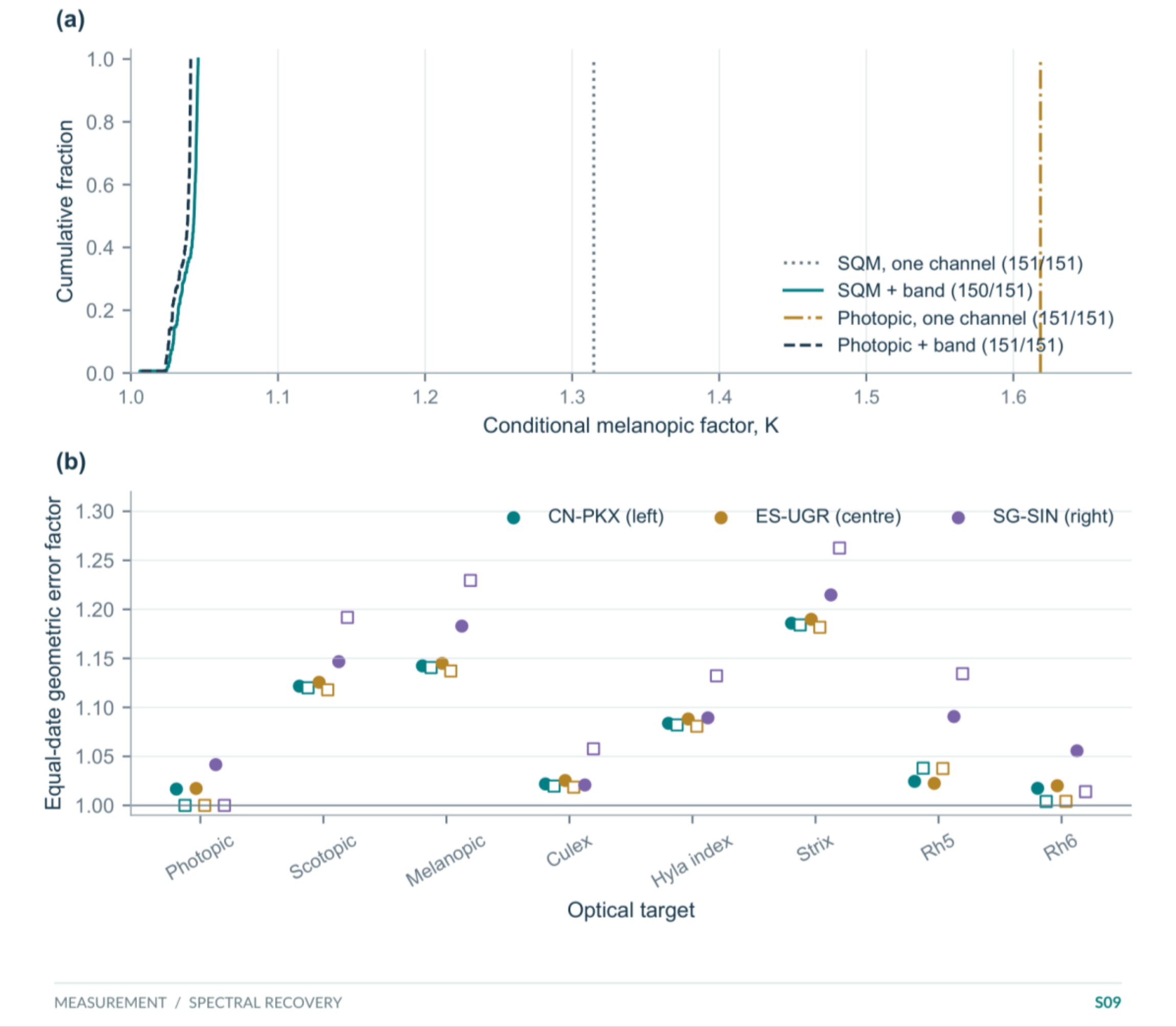

Figure S9. Excluded night recovery and the separate daylight comparison. (a) Empirical distributions of the conditional melanopic factor among compatible DESI evaluation nights, with the feasible denominator shown for each design. One channel factors are constant across observations in this homogeneous family. Two channel incompatibility is retained in the full case records. (b) All 48 primary location instrument target summaries for the daylight analysis on common 380–780 nm support. Filled circles use SQM and open squares the photopic base; each date has equal total weight within location before geometric averaging. CN PKX is Beijing (437 spectra, four dates), ES UGR Granada (1,334 shapes, 217 dates), and SG SIN Singapore (28 spectra, thirteen dates). Granada contributes archived normalised shapes rather than new absolute irradiance. The nine target archive additionally retains the historical owl energy comparator. All instrumental signals in panel (b) are computed from measured spectra; none is a daytime device reading.

## S8.3 Excluded astronomical nights and local adaptation

The DESI SQM pair has 150 compatible melanopic evaluation nights of 151, with 149 references contained. Its conditional factor median is approximately 1.043, and all 150 accepted midpoints at 1.05 meet the requested factor even though one spectral reference lies just outside its interval. The photopic pair has 151 compatible evaluation nights and 150 contained melanopic references. The reported SQM tolerance decisions for all eight targets are retained in the next table. Individual records and the original 90 summary groups remain available in the data supplement.

Table S20. SQM pair acceptance on excluded DESI nights by target.

| Target | Accepted at $T = 1.10$ | Accepted at $T = 1.25$ |
| --- | --- | --- |
| Photopic | 7 / 150 | 150 / 150 |
| Scotopic | 150 / 150 | 150 / 150 |
| Melanopic | 150 / 150 | 150 / 150 |
| Culex | 150 / 150 | 150 / 150 |
| Hyla formal | 150 / 150 | 150 / 150 |
| Strix photon | 150 / 150 | 150 / 150 |
| Rh5 restricted | 18 / 150 | 150 / 150 |
| Rh6 restricted | 2 / 150 | 150 / 150 |

Each denominator is the 150 compatible cases among 151 evaluation nights. These counts concern conditional interval width, not reference containment.

The adaptation library uses the other external nights available at the represented sites and preserves complete exclusion of the evaluated site night. A same site fixed coefficient comparator also uses only other nights at that site; its historical individual errors remain in the released baseline records. These adaptation comparisons answer a different question from the regressions fitted only on construction records. No session is treated as an independent site, and no unseen site validation claim is assigned to this design.

## S8.4 A retrospective full spectrum diagnostic

A separate historical diagnostic fits each measured spectral shape with nonnegative least squares in quadrature weighted spectral coordinates, then scores that fitted shape using its weighted relative absolute residual. At an illustrative residual threshold of 0.05, 143 of 151 excluded DESI nights and none of thirteen external session means pass. The individual residuals are preserved in historical_additional_results/empirical_transfer_diagnostics.csv. These are archived full spectrum diagnostics, distinct from the revised channel compatibility calculations. The fitted coefficients minimise a squared error, so the scored absolute residual is not the minimum possible absolute distance to the cone. Exceeding this threshold therefore does not establish cone nonmembership. It describes the fit returned by this particular spectral procedure, requires a spectrum rather than an SQM reading, and carries no calibrated coverage probability.

## S8.5 Explicit enlargement of the spectral family

The enlarged family scenario pools the 221 DESI construction response vectors with the 13 external nocturnal session vectors, each normalised by its own calculated SQM signal. The resulting 234-atom nonnegative cone defines a separate conditional design problem. All seven candidate bands, eight targets and both base responses are reoptimised. For SQM, 380–480 nm remains the preferred all target band, with factor 1.177019 and the human photopic target limiting the catalogue. The increased factor records the additional spectral possibilities admitted by this scenario. Once these external sessions enter the family, they are part of its definition rather than independent validation of that same design.

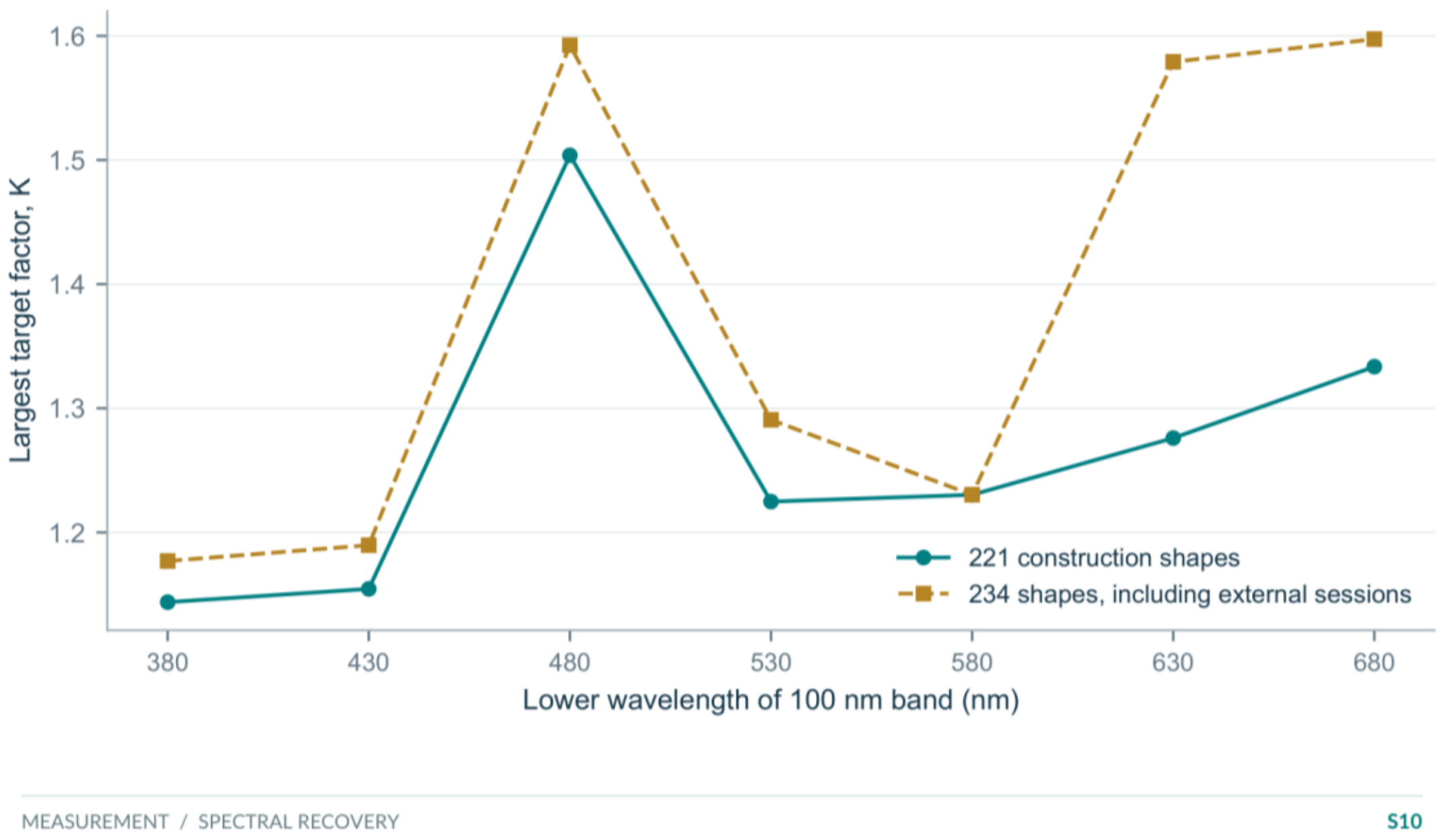

Figure S10. Seven channel minimax comparisons under two explicitly declared nonnegative spectral shape families: 221 construction night atoms and a 234-atom mathematical extension including 13 external session shapes. All response vectors are normalised before forming the extended cone; this is a conditional design scenario, not a new independent field evaluation.

## S8.6 Complete site and illumination regime exclusion

Environmental reporting was evaluated after locking a timestamped analysis plan. The original 221 construction nights, 151 excluded DESI nights and 13 external irradiance session means had already informed development; their reanalysis is retrospective. The external means comprise eight site nights at CSSP and DRL. Three families distinguish transfer from adaptation: the original construction cone; that cone augmented with sessions from every other external night; and that cone augmented only with sessions from the other external site. Every session from the evaluated night or site is excluded from the corresponding adaptation. The completely enlarged 234-shape design family retains its separate role as a declared family, rather than validation on its own atoms. A further illumination regime test excludes all construction nights with the same above-/below horizon Moon status as the evaluated DESI night.

Two reporting rules use deployment information. The first requires compatible observations and a conditional interval factor no larger than the requested tolerance. The second adds a documented environmental support condition: the deployment site must be represented by other development nights in the same measurement geometry; the DESI illumination regime comparison additionally requires representation of the evaluated regime. Target values and full spectrum diagnostics never enter either decision. Both rules return wider conditional intervals when the width requirement fails, and abstain on incompatible or unsupported conditions. The metadata rule deliberately abstains at unrepresented sites; it is a support requirement, not a learned classifier or a population coverage guarantee.

Complete site exclusion exposes a distinction hidden by adaptation among nights at represented sites. For photopic plus 430–530 nm observations, the construction family accepts 11 of 13 melanopic cases at factor 1.05, of which four exceed the requested factor against the spectral reference. These exceedances occupy three of the eight sampled nights, all at DRL. Augmentation from other nights contains all 12 compatible references but widens their intervals: only one session meets factor 1.05, whereas all 12 meet factor 1.10 with no realised exceedance. With the entire evaluated site excluded, six of 13 sessions meet factor 1.05 and four exceed it. Thus the observed exceedance fraction is 4/6 among accepted sessions and 4/13 among all evaluated sessions. The analogous Strix photon decision accepts six sessions after complete site exclusion; all six exceed factor 1.05. These are descriptive results from two sites, not estimates of population failure probabilities.

The illumination regime exclusion gives a further example of narrower conditional intervals accompanying weaker environmental support. The SQM melanopic pair accepts 150/151 original excluded DESI nights at factor 1.05, contains 149 references and has no midpoint exceedance. Excluding the evaluated lunar visibility regime reduces compatibility and acceptance to 104/151, with 99 contained references and no midpoint exceedance. The median conditional factor decreases from 1.0429 to 1.0302 as the family becomes smaller. The improvement in width therefore cannot be interpreted as improvement in environmental coverage.

An explicit indistinguishability witness establishes why two channel feasibility alone cannot establish family membership. The DRL readings, 0.0766099449854 lx and $6.95021538909 \times 10^{-5}$ W $m^{-2}$ in the ideal 430–530 nm band, are also produced by a nonnegative mixture of construction atoms from 14 January and 4 April 2021. The mixture has melanopic irradiance $6.17326749548 \times 10^{-5}$ W $m^{-2}$, compared with the DRL reference $5.97169397772 \times 10^{-5}$ W $m^{-2}$. Agreement of the two available channels is verified to relative error below $10^{-10}$. A deterministic rule using only those observations gives the same decision for both; environmental metadata or additional spectral information supplies information unavailable in the readings themselves.

The executed grid comprises 23,072 intervals for eight original targets, both base responses, four fixed designs (base alone, base plus 380–480 nm, base plus 430–530 nm, and base plus all seven additions), original and grouped families at ±2 per cent deterministic rectangular bounds. The two channel construction only external comparison is also evaluated at 0, ±1 and ±5 per cent. Applying two reporting rules at requested factors 1.05, 1.10 and 1.25 produces 138,432 decision records and 2,496 summary rows. case_intervals.csv contains each endpoint, reference, midpoint, factor, width, containment result and metadata support state. reporting_cases.csv contains every acceptance, abstention and accepted exceedance. summary.csv reports session denominators, distinct sites/nights, accepted reporting fractions and exceedance fractions both among accepted cases and all cases. grouped_counts.csv additionally provides each site's and night's constituent session counts, all session acceptance and any exceedance status. split_manifest.json records the exact construction and adaptation indices for every excluded observation, with assertions excluding the evaluated night and site.

### S8.7 Qualified new source comparison: FORS1

A newly acquired external source provides a complementary directional radiance comparison. The ESO FORS1 library supplies 163 unfiltered 300V spectra covering the required 380–840 nm interval, from which the earliest exposure on each of 38 nights was selected without inspecting target outcomes. Seven original targets have complete support. The original photopic response begins at 360 nm and cannot be evaluated from these records; neither its response nor its missing spectral input was altered. For SQM plus 430–530 nm, all 38 melanopic cases are compatible and meet the conditional factor 1.05; 34 spectral references are contained, and one realised midpoint error exceeds factor 1.05, reaching 1.0640. For the same design, the Strix target accepts 14/38 nights with two exceedances. These comparisons retain the source's reference sensitivity calibration and its documented, unquantified second order contamination at red wavelengths. They test transfer to a qualified new spectral source; they do not validate physical accuracy at ±2 per cent. The metadata supported rule abstains on all 38 nights because Paranal has no representation in the development family.

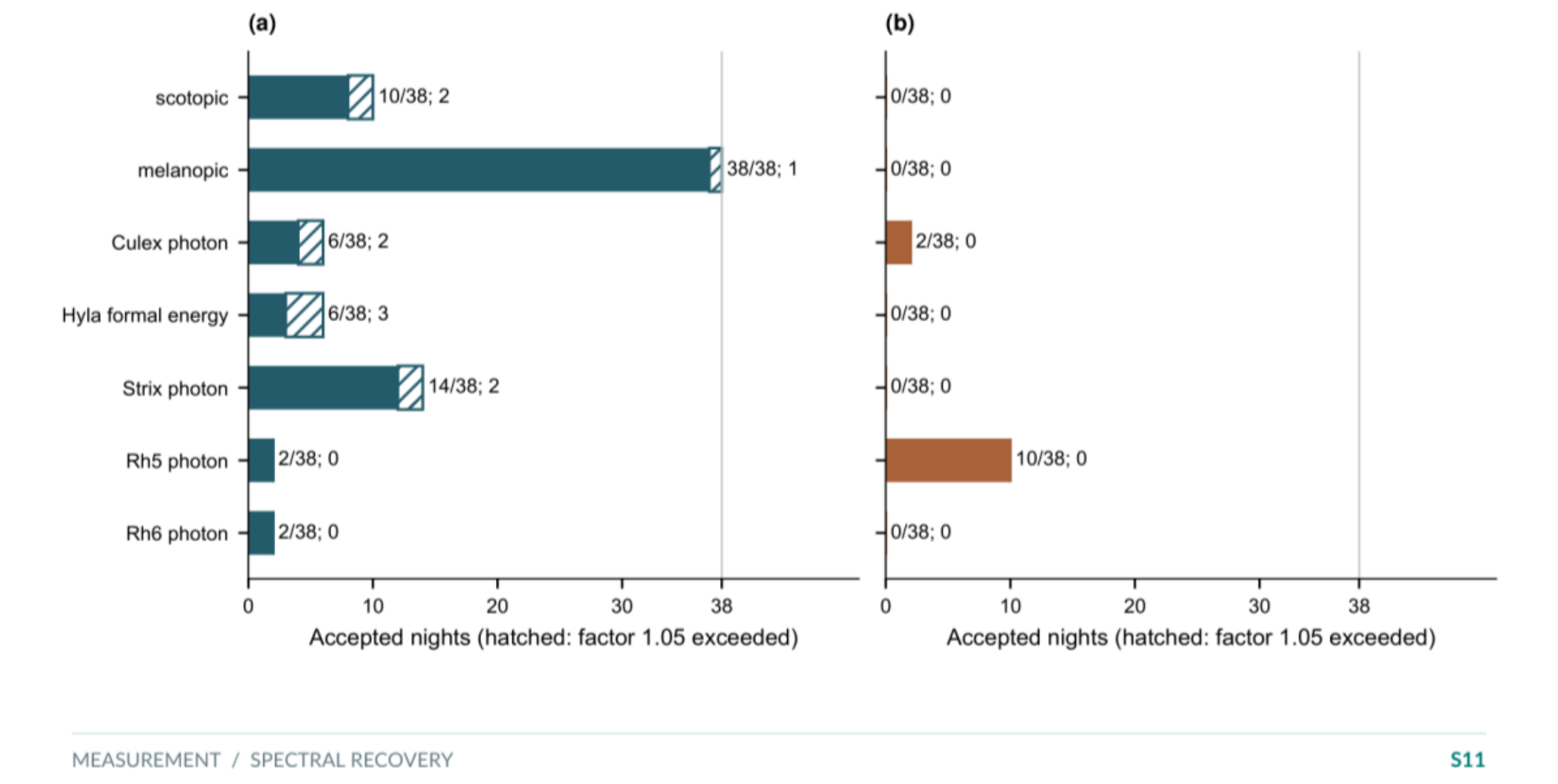

Figure S11. Decisions at conditional factor 1.05 for 38 selected nights at Paranal using SQM plus 430–530 nm (a) or 380–480 nm (b). Solid segments meet the requested factor in realised midpoint comparison; hatched segments exceed it. Labels give accepted/38 followed by exceedance count. All available cases and incompatible cases remain in the denominator. Seven targets have complete support; the original photopic target and base cannot be evaluated because the input does not cover 360 nm. This new source test retains the documented unquantified red second order contamination. The metadata supported rule abstains at this unrepresented site.

FORS1 acquisition and preparation are recorded separately. The public archive contains 1,189 FITS spectra: 676 filtered 300V, 163 unfiltered 300V, 207 600R and 143 600B. Only unfiltered 300V has complete 380–840 nm coverage. All 163 pass the locked solar altitude $\leq -18°$, target altitude $\geq 30°$, finite data and negative mass criteria. Native sampling is retained, endpoints are inserted, and the original source normalisation order is preserved for each response. Selecting the earliest timestamp per UTC noon night yields 38 records. Negative value projection changes no target integral in this selected subset. The unmodified archive hash is 1f615fccb6dd464ab95b91f34adb4ba8ba3f4beebe97559204483c1da2c9965c. Response source hashes match the inherited reconstructions exactly. The seven target/four design calculation yields 1,064 interval cases. Source level reintegration requires acquiring the original ESO and response files; the numerical replay uses the separately identified integrated projections. Raw source spectra and restricted response curves are not included automatically in a public upload.

The data source and observing pipeline are described by Patat [30]. The source paper marks second order overlap above 600 nm, whereas its README discusses wavelengths above 650 nm and regards contamination as negligible for sky spectra. This unresolved quantitative difference remains a source bias; no numerical coverage guarantee is assigned to it. The eligibility table records all 163 candidates and the locked earliest exposure selection on 38 nights. No source spectra were stitched or missing support filled with zeros.

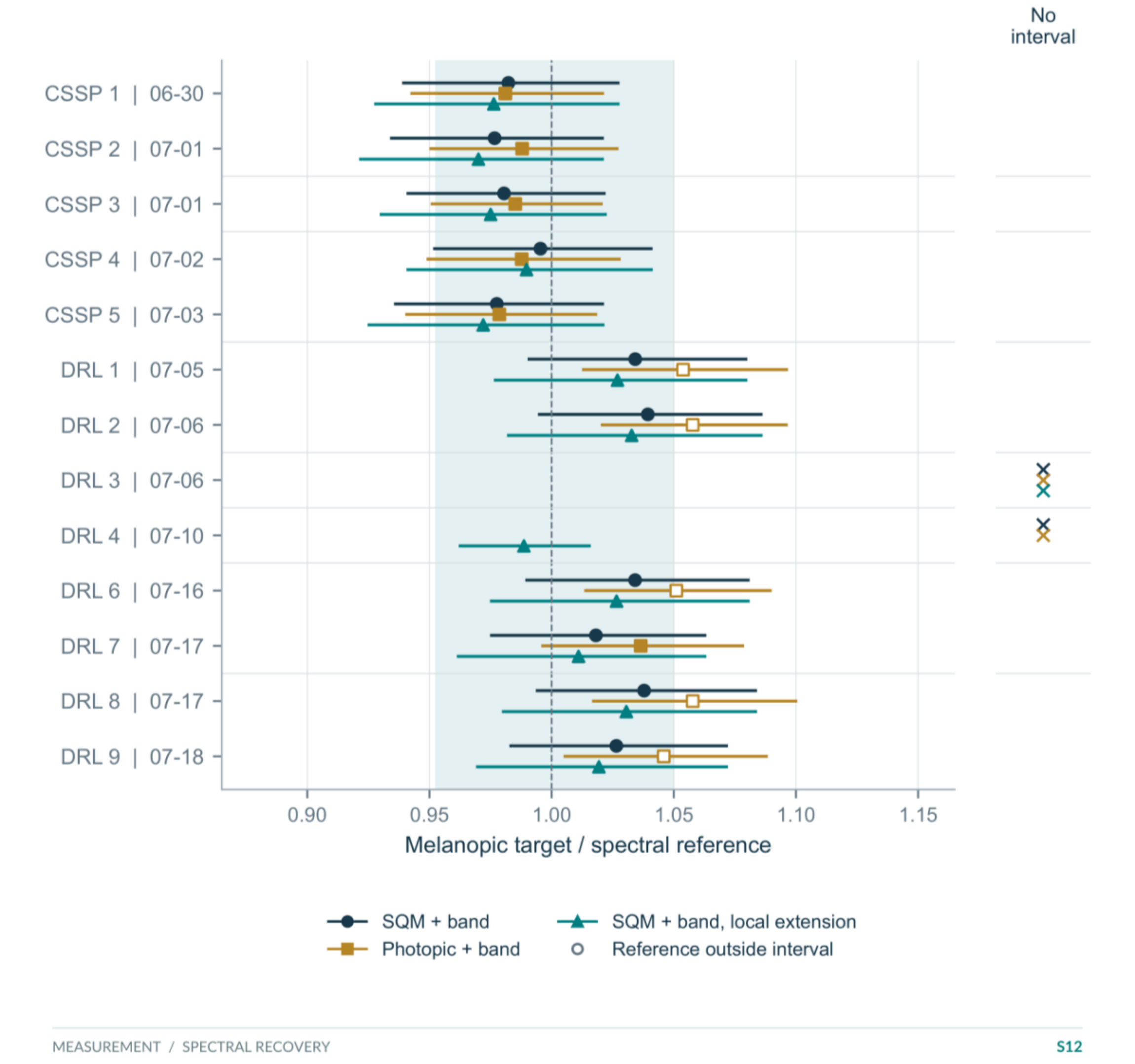

Figure S12. External melanopic recovery for all 13 session means, grouped into eight site nights. Each horizontal segment is a compatible interval divided by its actual spectral reference, and its marker is the geometric midpoint. Filled markers denote containment of the reference; open markers identify a reference outside its interval. Crosses in the separate status column denote incompatible observations and have no quantitative horizontal position. All dates are in 2014. The vertical line is equality and the pale band spans [1/1.05, 1.05]. The SQM pair using only construction spectra contains 11 of 11 compatible references out of 13 sessions; the photopic pair contains six of 11 compatible references. All three designs use a broadband response and the 430–530 nm band. Local SQM augmentation contains 12 of 12 compatible references, with the entire evaluated site night excluded from augmentation. Individual records, all targets, tolerance decisions and actual errors are supplied in section S8 and the data supplement. Prediction comparisons are in main table 5; interval distributions for excluded nights and daylight results are retained in figure S9.

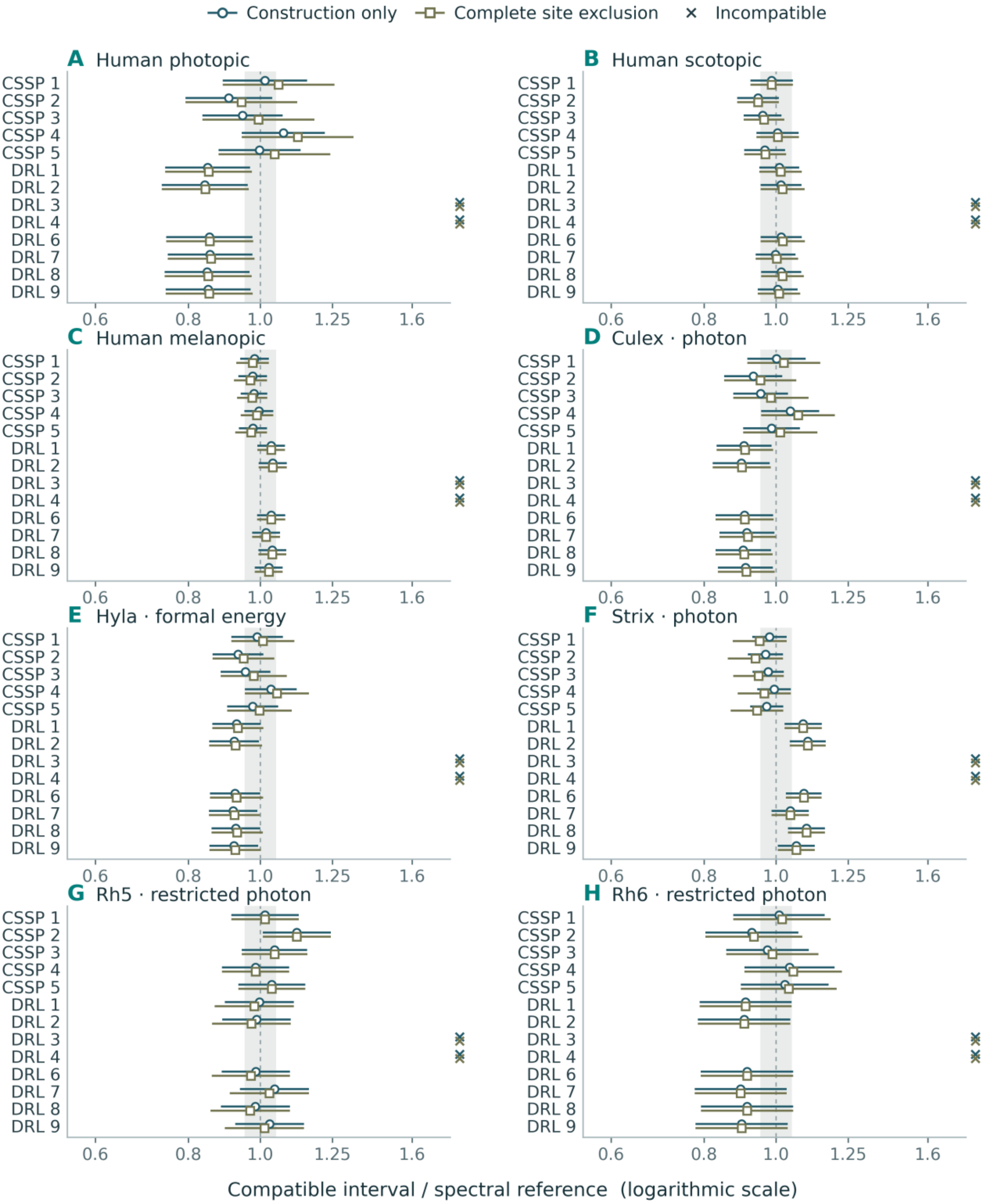

Figure S13. SQM plus 430–530 nm: all 13 external sessions and all eight targets. Circles show construction only intervals; squares show complete site exclusion. Values are divided by the spectral reference; shading is [1/1.05, 1.05]. Crosses in the separate status column indicate incompatibility, with no numerical error coordinate. Session labels retain shared night dependence. Rh5 and Rh6 are restricted photon quantities over 380–550 and 450–700 nm. Panels (A)–(H) show photopic, scotopic, melanopic, Culex photon, formal Hyla energy, Strix photon, Rh5 photon and Rh6 photon quantities, respectively.

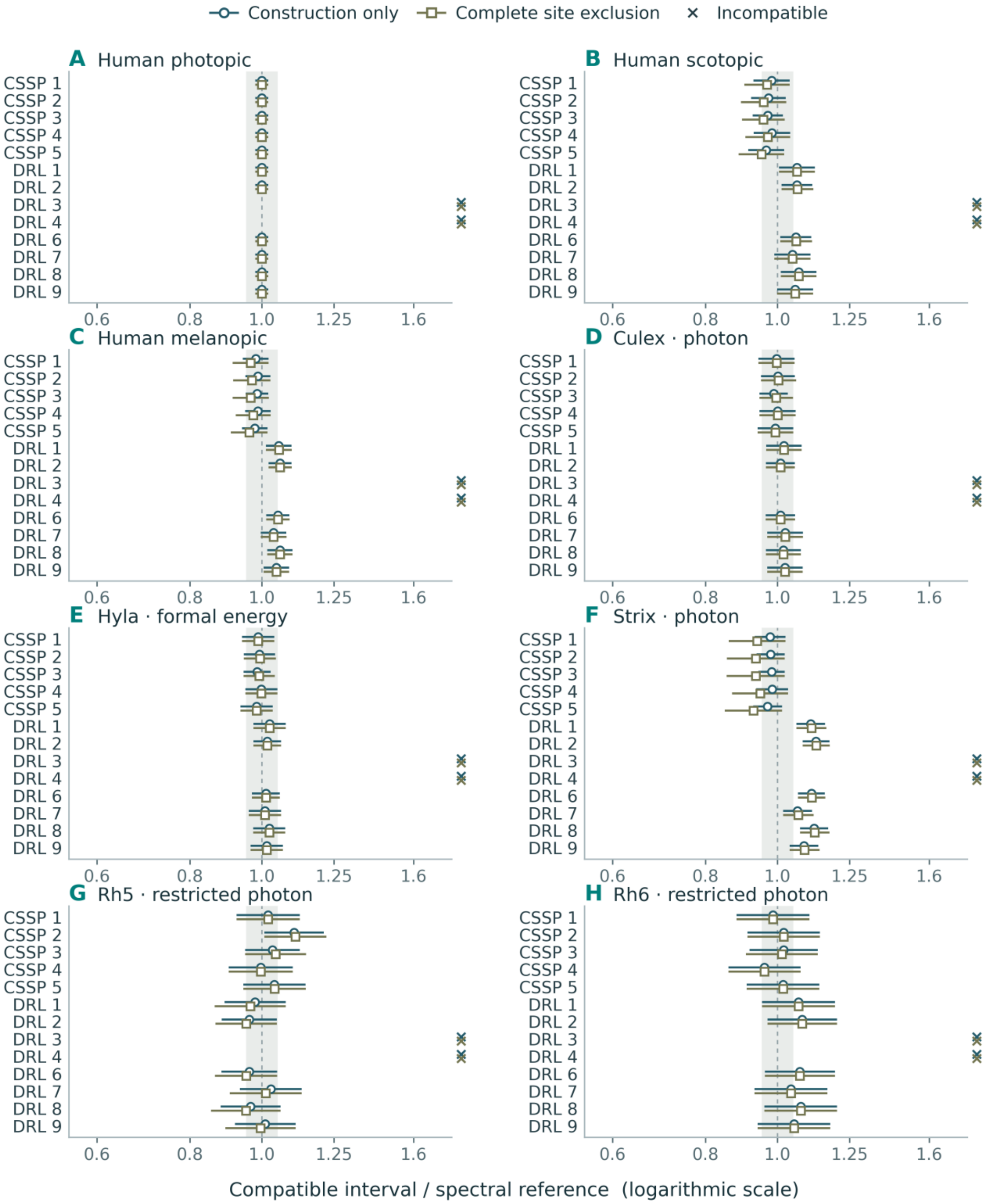

Figure S14. Photopic plus 430–530 nm: all 13 external sessions and all eight targets. Circles show construction only intervals; squares show complete site exclusion. Values are divided by the spectral reference; shading is [1/1.05, 1.05]. Crosses in the separate status column indicate incompatibility, with no numerical error coordinate. Session labels retain shared night dependence. Rh5 and Rh6 are restricted photon quantities over 380–550 and 450–700 nm. Panels (A)–(H) show photopic, scotopic, melanopic, Culex photon, formal Hyla energy, Strix photon, Rh5 photon and Rh6 photon quantities, respectively.

# S9 Uncertainty and model sensitivity

The sensitivity calculations perturb stated mathematical response and error scenarios; they are neither measured commercial-device specifications nor uncertainty intervals for biological effects.

## S9.1 Scenarios and physical interpretation

The sensitivity specification separates source calibration and wavelength coordinates, instrumental gain and zero point, shared gain and channel bounds, response shape and band edges, spectral support, biological response definitions, and environmental representation and geometry. Published gain uncertainties near five per cent are standard uncertainties of characterised units [16]. The chosen ±2 per cent rectangular constraints are a deterministic design condition, not a relabelling of those standard uncertainties. The reported scenarios are retrospective calculations rather than a prospectively registered plan.

Five signal bound levels, $\epsilon = 0,0.01,0.02,0.05,0.10$, are evaluated with the nominal response. A common inverse gain variable instead enforces $Bx = hy$, with one $h$ shared by the channels. This preserves the observed channel ratio, unlike independent rectangular perturbations. The common gain bounds of two and five per cent are illustrative comparison scenarios. In forward mismatch experiments, generated observations are multiplied by $1 + g$ while the inverse model remains nominal. Their inverse factor is $1/(1 + g)$; symmetric forward and inverse intervals are not silently treated as identical.

Matched response design scenarios shift both edges of the candidate band by ±2 or ±5 nm, change its width to 90 or 110 nm about the original centre, shift the SQM response by ±2 nm, or apply a ±5 per cent linear response tilt. These perturbations are sensitivity scenarios rather than specifications of a commercial instrument. Their generating and inference operators coincide only in the matched design calculation. External mismatch calculations generate observations with the perturbed operator and infer with the original operator, while retaining the original target quantity. This distinction tests unrecognised responsivity changes rather than merely reanalysing a correctly characterised new device.

## S9.2 Stability of the design choice

The largest factor SQM design selects 430–530 nm at zero and one per cent rectangular bounds, and 380–480 nm at two, five and ten per cent. Corresponding best factors are 1.107793, 1.131699, 1.143868, 1.178750 and 1.315284. The ideal photopic design retains 430–530 nm at all five levels. At the two per cent reference, the SQM choice of nominal 380–480 nm persists under the ±2 nm band shifts, +5 nm shift, width changes, response tilts and ±2 nm SQM shifts. A −5 nm shift selects the nominal 430–530 alternative, physically 425–525 nm, with maximum factor 1.148659 and melanopic factor 1.048507. The photopic choice remains the nominal 430–530 alternative in the tested matched response cases.

This stability region specifies which conclusion is supported: measurement choice depends on the objective and on uncertainty and response characterisation. The numerical winner is not asserted to be invariant to every plausible instrumental change. Full seven band rankings and all eight target results are supplied in the record in machine readable forms.

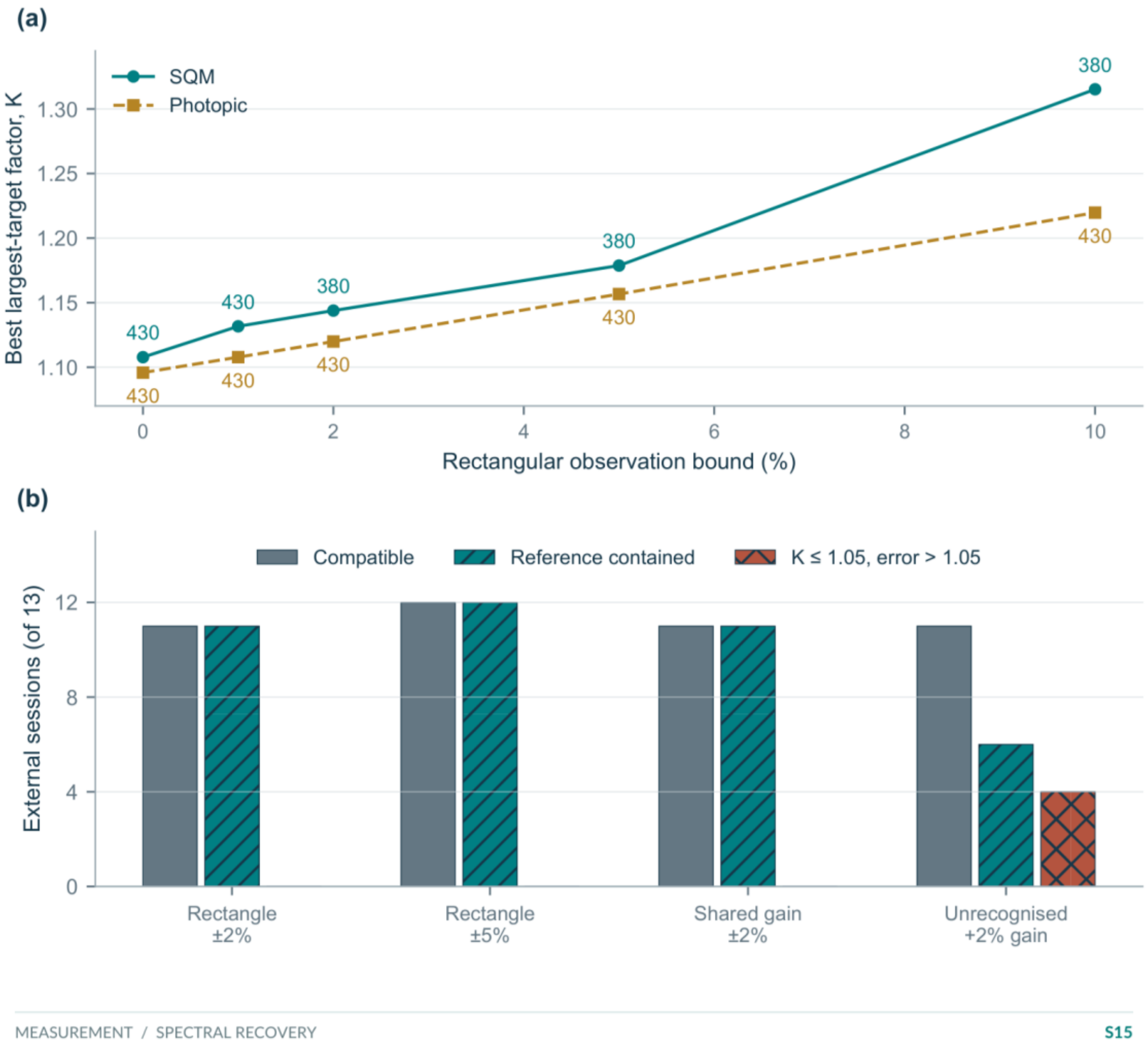

Figure S15. Signal bounds, spectral representation and instrumental mismatch answer different questions. (a) The best largest target factor among seven bands at each declared rectangular bound. Labels give the selected lower edge of the 100 nm band. These designs use the construction family only. (b) External SQM melanopic results for four declared scenarios, each with a denominator of 13 sessions. Compatibility and containment are shown alongside cases conditionally accepted at factor 1.05 whose actual midpoint error exceeds that factor. The numbers accepted at factor 1.05 are 11, one, 11 and 11, respectively; the corresponding exceedance counts are zero, zero, zero and four. The shared inverse gain scenario preserves dependence between channels. In the unrecognised common +2 per cent forward gain scenario, observation signals are perturbed while inference retains nominal operators and ±2 per cent rectangular bounds. These are illustrative sensitivity scenarios, not measured distributions or device specifications. Complete target level results and 10,780 interval records are supplied in S9 and the data supplement.

## S9.3 External containment and tolerance

Increasing the nominal rectangular bound from two to five per cent makes twelve SQM external melanopic sessions compatible and contains all twelve. Their median factor becomes 1.075948, so only one is accepted at 1.05 and all twelve at 1.10. At five per cent the photopic pair retains eleven compatible sessions and contains all eleven. Its median factor is 1.071872, and all eleven are accepted at 1.10. Augmentation makes all thirteen compatible at five per cent, with twelve contained; all thirteen midpoint errors meet 1.10. Wider conditional bounds, feasibility and reference containment are related but distinct summaries.

A common +2 per cent forward gain offset in the unrecognised SQM observation scenario preserves eleven compatible sessions, but only six references remain contained and four accepted midpoint errors exceed 1.05. Their largest actual factor is 1.060164. Shared gain inference at the declared two per cent bound instead gives an SQM median factor of 1.043949 for the eleven compatible and contained melanopic cases. These comparisons demonstrate why calibration bias, common uncertainty and independent channel bounds need separate representations. Figure S15 displays the design and external consequences; the full scenario file contains 10,780 interval records.

## S9.4 Historical checks and support defined extension

The original numerical archive retains sampling comparisons at 1, 2, 5 and 10 nm, spectral shifts of ±5 nm, response tilts and gain scenarios. Their original target definitions and finite test families are preserved as historical controls; they are not relabelled as the revised eight target uncertainty study. Reproduction records distinguish these calculations from new source characterisation. In particular, a sampling check on retained source spectra does not supply an omitted ultraviolet or infrared response, and an illustrative gain scenario is not a measured uncertainty distribution.

The primary design family consists of the construction spectra and their nonnegative mixtures. Broader families supplied by grouped local augmentation alter feasibility, interval width and containment while retaining the evaluated night exclusion. Future laboratory characterisation of the actual device responses and coordinated spectra can extend the same calculation to a broader support and receiving geometry. Those extensions require explicit new inputs rather than extrapolated response tails.

## S9.5 Nominal and joint robust design outcomes

The preferred single addition survives the specified instrumental uncertainty, while the attainable recovery factor changes. For the 221-shape family and complete catalogue, the SQM model with 380–480 nm gives $K = 1.1439$ under the nominal response, 1.1474 with an unknown member of the finite response set, and 1.1706 when the shared gain is also unknown. It remains the best of the seven single additions. Taking only the largest factor among known response calculations gives 1.1465 and omits ambiguity across different response states. The distinction becomes larger with all seven bands: the nominal factor 1.0452 increases to 1.0539 for unknown response and 1.0752 with shared gain. For melanopic recovery with 430–530 nm, the joint robust factor is 1.0696 rather than 1.0459. Even all seven additions give 1.0547 for this target, establishing that no subset of this bank meets factor 1.05 under the stated robust model.

The same uncertainty model changes an observable reporting decision without changing the test spectra. With the SQM model and calculated 430–530 nm channel, eleven of the thirteen external melanopic cases are compatible with the 221-shape family. The nominal width rule reports all eleven at factor 1.05; robust inference reports none at that tolerance and all eleven at factor 1.10. Every reported reference is contained and there are no accepted midpoint exceedances in these comparisons. The two incompatible sessions remain abstentions. These are descriptive outcomes for two sites and eight site nights; the robust calculation expands the conditional information budget and supplies no new evidence of environmental membership.

For the explicitly enlarged 234-shape family, the SQM catalogue factor with 380–480 nm increases from 1.1770 nominally to 1.2089 under the joint robust model. With all seven bands the corresponding factors are 1.0581 and 1.0811. The ideal photopic base prefers 430–530 nm among single additions in both families; its joint factors are 1.1426 and 1.1454. The results therefore support stable single band choices within this scenario set while identifying tolerances that require stronger characterisation or a different measurement bank.

Strix energy versus photon comparisons test a documented alternative convention, not uncertainty of a common physical quantity. Their magnitudes carry different units and are never unioned into one interval. Rh6 catalogue exclusion tests dependence on the target requirement while leaving its defined response unchanged. Its narrow original one band ranking margin remains distinct from a meaningful device tolerance, and the signed 600–700 nm witness contribution remains 70.7058% of net contrast. A full support Rh6 replacement would be a different quantity requiring a separately integrated source backed analysis.

## S10 Environmental variation and daylight transfer

Nocturnal environmental strata test the stability of the recorded spectral relationships. A separate daylight spectrum calculation deliberately probes another illumination regime; it is never interpreted as daytime photometer operation.

### S10.1 Descriptive environmental strata

The source metadata support stratification by lunar visibility, illuminated fraction, solar altitude, season, pointing altitude and airmass. The released stratum file records sample counts, coefficient minima, medians and maxima, and predictive errors without external refitting for the corresponding evaluation nights. Lunar visibility is defined by whether lunar altitude exceeds zero. Illuminated fraction uses boundaries 0, 0.3, 0.7 and 1; solar altitude boundaries are −90, −36, −24 and −18 degrees; pointing altitude uses 30, 45, 60 and 90 degrees. Airmass groups use 1, 1.2, 1.5 and 2.1. Seasonal groups are December February, March May, June August and September November. These descriptive groups do not represent independent experimental manipulation of moonlight or artificial emission.

Each of the 1,152 summaries retains its denominator, so a small group is not presented as a general environmental law. The lunar and geometrical metadata make the spectral family inspectable and help identify the conditions represented by a calibration or transfer coefficient. Prediction and coefficient variability remain separate records: one describes an estimator on excluded nights and the other describes spectral ratios in the available sample.

### S10.2 Alternative exposure selection

An alternative exposure check selects the last eligible exposure of each of the same 372 nights instead of the first. It changes 369 selected exposures while retaining the same night partition. Repeating construction only candidate ranking still selects 430–530 nm for both SQM and ideal photopic responses. The SQM construction score becomes 0.0201948 and the photopic score 0.0116344. Applied without refitting to the alternative evaluation exposures, the original SQM melanopic regression has median multiplicative error 1.005084 and maximum 1.027516; the corresponding photopic median is 1.003641. This is a within catalogue selection sensitivity check, not a new external site evaluation.

### S10.3 Equal date daylight summaries

The daylight analysis is a stress test of transfer across illumination regimes using calculated response integrals, rather than daytime readings or calibration of an SQM. It includes 1,799 spectra over 234 site dates: 437 spectra from Beijing, 1,334 from Granada and 28 from Singapore, all with solar elevation of at least 15 degrees.

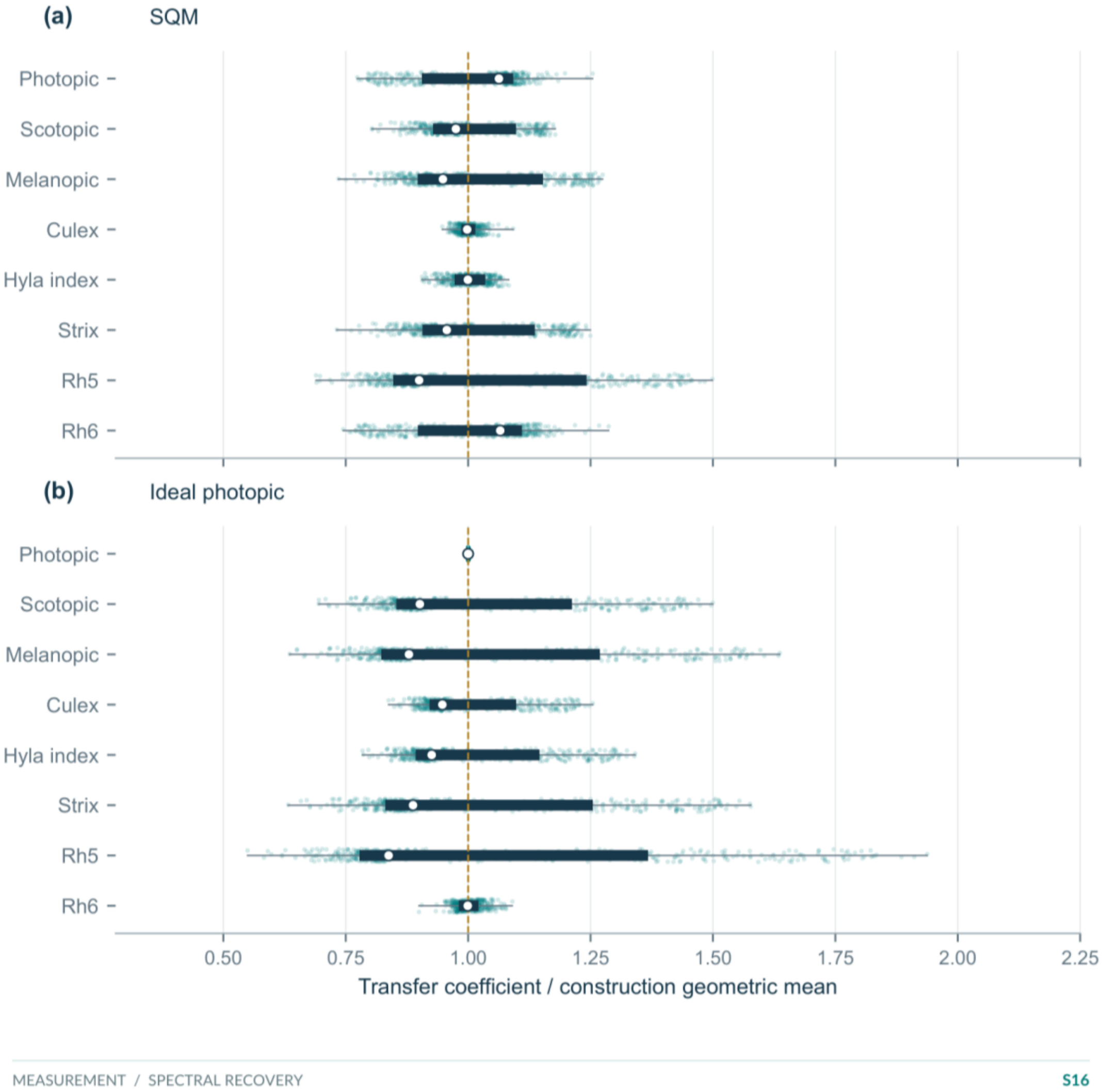

Figure S16. Distributions of the eight transfer coefficients across the 372-night descriptive collection. (a) SQM response model. (b) Ideal photopic response. Every coefficient is divided by its geometric mean on the 221 construction nights. Dots show individual nights with a fixed display jitter; thick bars span the interquartile range, white circles mark the median and thin whiskers show the full range. The vertical line is the construction geometric mean. The same normalised axis is used in both panels. These distributions describe spectral variation in transfer coefficients, not instrument uncertainties or confidence intervals.

The common 380–780 nm window is applied to both the nocturnal construction spectra and daylight test spectra. This restricted window defines a separate comparison from the complete 380–840 nm SQM analysis. Melanopic support is complete in this window, while photopic quantities are labelled as restricted. The 54 reported coefficient summaries were recalculated from 32,382 derived records with equal total weight per date within each location. They encompass two base responses, nine archived target definitions and three locations; the primary interpretation uses the eight defined targets, with the historical owl index labelled separately.

With this weighting, the fixed SQM melanopic coefficient fitted on the common window has geometric mean error factors of 1.1423, 1.1449 and 1.1829 in Beijing, Granada and Singapore, respectively. The corresponding restricted Rh5 factors are 1.0245, 1.0225 and 1.0907. Granada supplies normalised spectral shapes, while the calibrated Singapore irradiances also support absolute examples from approximately 7,283 to 81,966 lx melanopic equivalent daylight illuminance on the recorded horizontal plane. Seasonal and date coverage accompany the comparison. Each site date remains the environmental unit for these summaries.

## S11 Dimensional examples and practical conversion

Dimensional examples put the formal targets in the geometry and units required by a measurement report. The worked irradiance example retains the difference between a compatible model range and its spectral reference.

### S11.1 Horizontal irradiance examples

An SQM conversion starts with the reading $m$, a calibrated reference pair $(m_r, y_r)$, a response version and a receiving geometry. Equation (2) of the article gives the linear signal; equation (3) supplies the target using a representative spectrum. With a spectral family, the compatible set instead provides endpoints and a conditional midpoint. An additional measured channel enters the same operator or the explicitly fitted correction. The output record retains the original observation and reference, the response class, integration support, units and uncertainty model so that it can be recalculated when supporting information improves.

Table S21 records physical examples calculated from calibrated horizontal irradiance. The ideal photopic channel provides a familiar dimensional illustration; it is not an assigned absolute SQM measurement. Photon values are interpreted using their own normalisation and support rather than as a shared scale of biological susceptibility.

Table S21. Reported dimensional examples from calibrated nocturnal horizontal irradiance.

| Session | Quantity | Reported value | Units or condition |
| --- | --- | --- | --- |
| DRL 1 | Photopic illuminance | 0.0766099 | lx |
| DRL 1 | Melanopic DER | 0.587759 | Dimensionless |
| DRL 1 | Melanopic daylight equivalent | 0.0450282 | lx |
| DRL 1 | Melanopic irradiance | $5.97169 \times 10^{-5}$ | $\mathrm{W\,m^{-2}}$ |
| DRL 1 | Scotopic illuminance | 0.119847 | Scotopic lx |
| DRL 1 | Scotopic / photopic | 1.56438 | Dimensionless |
| DRL 1 | Reading only ±2 per cent interval | 0.0441276–0.0459287 | lx; coefficient fixed |
| CSSP 1 | Photopic illuminance | 0.000890060 | lx |
| CSSP 1 | Melanopic DER | 0.668281 | Dimensionless |

| Session | Quantity | Reported value | Units or condition |
| --- | --- | --- | --- |
| CSSP 1 | Melanopic daylight equivalent | 0.000594810 | lx |
| CSSP 1 | Culex photon irradiance, 380–650 nm | $2.76273 \times 10^{12}$ | $\text{photons s}^{-1}\text{ m}^{-2}$ |
| CSSP 1 | Strix photon irradiance, 450–600 nm | $1.78114 \times 10^{12}$ | $\text{photons s}^{-1}\text{ m}^{-2}$ |
| CSSP 1 | Scotopic illuminance | 0.00157697 | Scotopic lx |
| CSSP 1 | Hyla formal energy irradiance, 450–650 nm | $1.07724 \times 10^{-6}$ | $\text{W m}^{-2}$ |
| CSSP 1 | Rh5 photon irradiance, 380–550 nm | $2.09629 \times 10^{12}$ | $\text{photons s}^{-1}\text{ m}^{-2}$ |
| CSSP 1 | Rh6 photon irradiance, 450–700 nm | $5.49800 \times 10^{12}$ | $\text{photons s}^{-1}\text{ m}^{-2}$ |

These are selected reported examples, not the complete 117-combination operational catalogue. The separate Singapore daylight examples span approximately 7,283–81,966 lx melanopic equivalent daylight illuminance. The added CSSP entries complete its eight primary observer definitions; its melanopic radiometric value is $7.88845 \times 10^{-7}\text{ W m}^{-2}$. The full 117 combination source catalogue is retained with the worked example inputs.

Using the displayed DRL values gives $0.0766099 \times 0.587759 = 0.0450281582141\text{ lx}$, which rounds to the reported $0.0450282\text{ lx}$. The displayed CSSP values give $0.000890060 \times 0.668281 = 0.00059481018686\text{ lx}$, consistent with $0.000594810\text{ lx}$. Multiplying the displayed DRL daylight equivalent by the D65 normaliser gives $5.971699272204454 \times 10^{-5}\text{ W m}^{-2}$, consistent with the source result within rounding of the input values. A ±2 per cent interval propagated with fixed coefficient gives 0.0441276–0.0459287 lx at the displayed precision. These operations check conversion arithmetic, while the spectral integral belongs to the underlying calibrated source calculation.

## S11.2 A magnitude with explicit target outputs

### S11.2.1 Source spectra and the scope of the example

Figure S17 uses the same pair already selected for the equal signal comparison in figure 2. Spectrum A is operator row 174, DESI NIGHT 20211025, EXPID 106015, catalogue row 3863. Spectrum B is operator row 61, NIGHT 20210328, EXPID 82602, catalogue row 1510. All row numbers in this section are zero based. A belongs to the original excluded subset and B to construction; their selection at the smallest and largest melanopic to SQM coefficients uses the complete 372 spectrum descriptive family. The example supplies a dimensional interpretation of that existing pair, rather than a new predictive evaluation.

The preserved operators.npz matches the SHA256 recorded in the archived independent verification; the complete hash is retained in the calculation manifest. The reader subset retains the 6,001 vacuum wavelength samples, both DESI spectral shapes and the integrated targets, model signals and ratios. The source reconstruction route supplies the separately retrieved response files. The model AB integral is a documented processed input. Photon target columns 3, 5, 7 and 8 are multiplied by $10^{18}$ to restore their physical units. Human targets use the original Ciddor coordinate treatment and inserted support endpoints. They are not obtained by integrating the nominal display curves.

### S11.2.2 AB calibration of the stated response model

An explicit magnitude zero point is necessary before a model signal has an absolute scale. Following the AB reference convention [16], put $\omega_{\mathrm{as}} = [\pi/(180 \times 3600)]^2$ sr and define the reference spectral radiance per nanometre, with $\lambda$ tabulated in nanometres, by

$$L_{\lambda,0}(\lambda) = \frac{3631 \times 10^{-26}}{\omega_{\mathrm{as}}} \frac{c}{(10^{-9}\lambda)^2} \, 10^{-9}. \tag{S28}$$

The flux density is 3631 Jy, with $1\ \mathrm{Jy} = 10^{-26}\ \mathrm{W\,m^{-2}\,Hz^{-1}}$, and $c = 299792458\ \mathrm{m\,s^{-1}}$. The factor $10^{-9}$ outside the fraction converts the spectral density per metre to that per nanometre. The reference is uniform over the normalised angular acceptance. Using the archived response $r$ and its original trapezoidal quadrature gives

$$y_{0,\mathrm{model}} = \int r(\lambda) L_{\lambda,0}(\lambda)\, \mathrm{d}\lambda = 388.6704607413874\ \mathrm{W\,m^{-2}\,sr^{-1}}. \tag{S29}$$

Consequently, $y(m) = y_{0,\mathrm{model}} 10^{-0.4m}$ gives $y_{20} = 3.886704607413874 \times 10^{-6}\ \mathrm{W\,m^{-2}\,sr^{-1}}$. This zero point belongs to the approximate 380–840 nm SQM response used in the spectral calculations. It is distinct from the independently characterised unit responses and constants in S2.2. Using a commercial reading requires the characterised device response and the relation between its display zero point and its AB zero point; no laboratory gain from another response is combined with this model.

For each stored spectrum $L_{\lambda,j}$ with original model signal $y_j$, define

$$\tilde{L}_{\lambda,j} = \frac{y_{20}}{y_j} L_{\lambda,j}, \qquad \tilde{Q}_{s,j} = \frac{y_{20}}{y_j} Q_{s,j} = y_{20} C_{s,j}. \tag{S30}$$

Table S22. Dimensional transfer coefficients for the two spectra in figure S17.

| Target | Spectrum A | Spectrum B | Coefficient units |
| --- | --- | --- | --- |
| Human photopic | 392.65225 | 270.92749 | $\mathrm{lm\,W^{-1}}$ |
| Human scotopic | 569.4679 | 831.52175 | $\mathrm{lm\,W^{-1}}$ |
| Human melanopic radiance | 0.27249733 | 0.47256382 | Dimensionless |
| *Culex* photon | $1.1339315 \times 10^{18}$ | $1.1143205 \times 10^{18}$ | $\mathrm{photons\,J^{-1}}$ |
| *Hyla* formal energy | 0.41828255 | 0.48636247 | Dimensionless |
| *Strix* photon | $6.0443068 \times 10^{17}$ | $1.0248140 \times 10^{18}$ | $\mathrm{photons\,J^{-1}}$ |
| *Drosophila* Rh5 | $7.7743021 \times 10^{17}$ | $1.5593121 \times 10^{18}$ | $\mathrm{photons\,J^{-1}}$ |
| *Drosophila* Rh6 | $2.4791921 \times 10^{18}$ | $1.6297026 \times 10^{18}$ | $\mathrm{photons\,J^{-1}}$ |
| Melanopic daylight equivalent | 205.47023 | 356.32568 | $\mathrm{lm\,W^{-1}}$ |

Multiply each coefficient by $y_{20} = 3.886704607413874 \times 10^{-6}\ \mathrm{W\,m^{-2}\,sr^{-1}}$. Human luminous quantities are then in $\mathrm{cd\,m^{-2}}$, photon radiances in $\mathrm{photons\,s^{-1}\,m^{-2}\,sr^{-1}}$, and energy quantities in $\mathrm{W\,m^{-2}\,sr^{-1}}$. The daylight equivalent divides melanopic radiance by the prescribed D65 normaliser. All coefficients belong to the original response model and named spectral shape, rather than to a universal instrument conversion.

The amplitude factors are 4.088025561292141 for A and 0.346174361410986 for B. Both adjusted spectra return exactly the intended magnitude to numerical precision. They retain their spectral shapes and a matched radiance geometry; this operation does not infer hemispherical irradiance from directional observations. Table S22 supplies the dimensional coefficients for reproducing every output. The radiometric melanopic outputs are $1.0591166 \times 10^{-6}$ and $1.8367160 \times 10^{-6}\ \mathrm{W\,m^{-2}\,sr^{-1}}$; division by the D65 normaliser gives the daylight equivalents in the figure. Each animal quantity retains the response class, normalisation and support defined in article table 1.

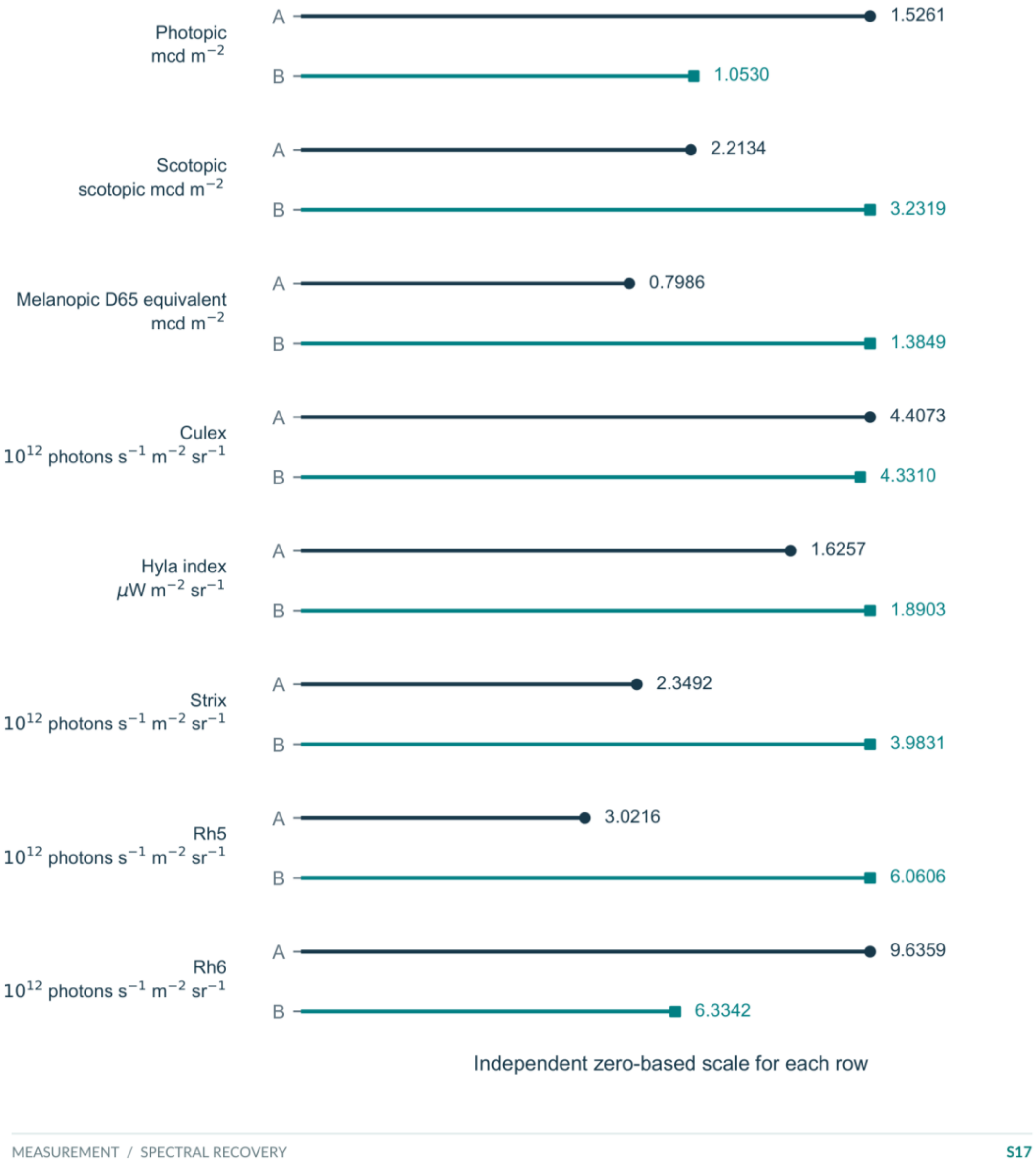

Figure S17. Dimensional quantities from one model magnitude. The measured DESI shapes in figure 2 are each rescaled to $m_{AB,model} = 20.00$, giving the same calculated SQM radiance of 3.8867046 $\mu W\ m^{-2}\ sr^{-1}$. Every target uses an independent linear scale starting at zero; scales and units differ between rows and do not define a common biological effect. Human melanopic radiance is expressed as a D65 equivalent. Animal photon radiances and the formal Hyla energy index retain the definitions and supports in article table 1. Primary coefficients are in table S22; the complete numerical catalogue retains the separate owl energy comparator. The model magnitude is distinct from an uncorrected commercial display. This radiance illustration is separate from DRL horizontal irradiance in supplementary figure S21.

The magnitude example in figure S17 expresses the same transfer in radiance geometry for all eight targets. Spectrum A is the DESI exposure from night 20211025 and spectrum B from night 20210328, the same pair used in figure 2. Both give 20.00 mag_AB $arcsec^{-2}$ under the stated

SQM model calibration. Their photopic luminances are 1.5261 and 1.0530 mcd $m^{-2}$, whereas their melanopic equivalent daylight luminances are 0.7986 and 1.3849 mcd $m^{-2}$. The corresponding Strix photon radiances are $2.3492 \times 10^{12}$ and $3.9831 \times 10^{12}$ photons $s^{-1}$ $m^{-2}$ $sr^{-1}$; restricted Rh5 gives $3.0216 \times 10^{12}$ and $6.0606 \times 10^{12}$ in those units. Thus identical model magnitudes coexist with contrasts of 1.734 for the melanopic quantity and 2.006 for Rh5. The paired values in the figure give all eight targets with their units; table 1 defines their support. These are amplitude adjusted spectra in radiance geometry, distinct from the measured horizontal irradiance examples described above. Each animal value retains its experimental weighting rather than defining a common scale of biological effect.

### S11.2.3 Uncertainty, reading changes and the retained irradiance case

At a fixed spectral shape and fixed calibration, a reading interval $[19.90,20.10]$ multiplies each central target by factors $10^{-0.04} = 0.9120108394$ and $10^{0.04} = 1.0964781961$, respectively. The brighter endpoint is the smaller magnitude. These factors describe a chosen reading scenario, not measured instrument uncertainty. Calibration, spectral variation and response uncertainty require their own contributions. A change from 20 to 21 multiplies every target for the same shape by $10^{-0.4} = 0.3981071706$; a different shape also changes the coefficients. The two tabulated spectra illustrate that latter effect rather than defining an uncertainty envelope for all possible skies.

Main section 3.5 and supplementary figure S21 report the DRL session 1 comparison in horizontal irradiance geometry. The operational catalogue retains all 117 source/target combinations. Table S21 also gives CSSP session 1 scotopic, formal Hyla, Rh5 and Rh6 quantities. Its scotopic to photopic ratio is 1.7717583, whereas DRL session 1 gives 1.56438. These belong to separate source spectra and are distinct from the directional radiance illustrations in figure S17.

### S11.2.4 Reproduction and numerical checks

The companion calculation subset provides selected DESI numerical spectra, preserved coefficients and model integrals, the source catalogue, spectrum identifiers and per array hashes. The complete response reconstruction is a separately documented source level route. run_worked_example.py reproduces the AB normalisation, all 18 reported quantities including the two daylight equivalents, the reading scenarios and the figure table. The released figure script lays out computed values without creating simulated observations. The processed input checks verify the AB unit conversion from the scalar model integral, amplitude scaling, photon unit restoration, the melanopic contrast, both directions of magnitude conversion and the catalogue’s 117 transfer identities. In the source level verification, direct integration checks the six archived animal kernels for each selected spectrum, including the historical owl comparator retained outside the primary table. Separately archived human endpoint integrals provide a comparison after accounting for their documented diagnostic efficacy constants of 683 and 1700 rather than the production constants 683.0015477902268 and 1700.13. This change of constants affects the diagnostic comparison only; it does not modify the stored target values. These tests address the worked calculation and preserved inputs. The independent source reconstructions are reported separately in S6.2; neither constitutes a new field calibration.

## S11.3 Decision example: DRL session 1

The DRL calculation also evaluates rectangular relative observation bounds of 0, 0.01, 0.02 and 0.05. For each compatible interval it stores both endpoints, the geometric midpoint, K, reference containment and conditional decisions at factors 1.02, 1.05 and 1.10. A separate model represents a single positive bounded gain shared by both channels. These are deterministic observation models, not laboratory characterisations. Their intervals coincide for this example at the reported precision, a property of these operators and observations rather than a general equivalence of error models. Figure S18 contrasts the conditional factors with the discrepancies against the spectral reference across the rectangular bound sweep; the dimensional interval at ±2 per cent appears in supplementary figure S21.

The first DRL nocturnal session on 5 July 2014 supplies an existing calibrated downwelling spectral irradiance mean (119 spectra) at an upward facing horizontal receiving surface. Its calculated ideal photopic response is 0.076609944985 lx; the source integrated human melanopic irradiance is $5.971693978 \times 10^{-5}$ W $m^{-2}$. This route uses an ideal photopic irradiance weighting; it does not infer sky radiance from an SQM magnitude or imply that a separate photopic device was deployed. The source spectrum additionally yields an ideal 430–530 nm band irradiance of $6.95021539 \times 10^{-5}$ W $m^{-2}$. The separately recorded SQM weighted spectral integral, $1.78288043 \times 10^{-4}$ W $m^{-2}$, is merely the pre existing operator normalisation.

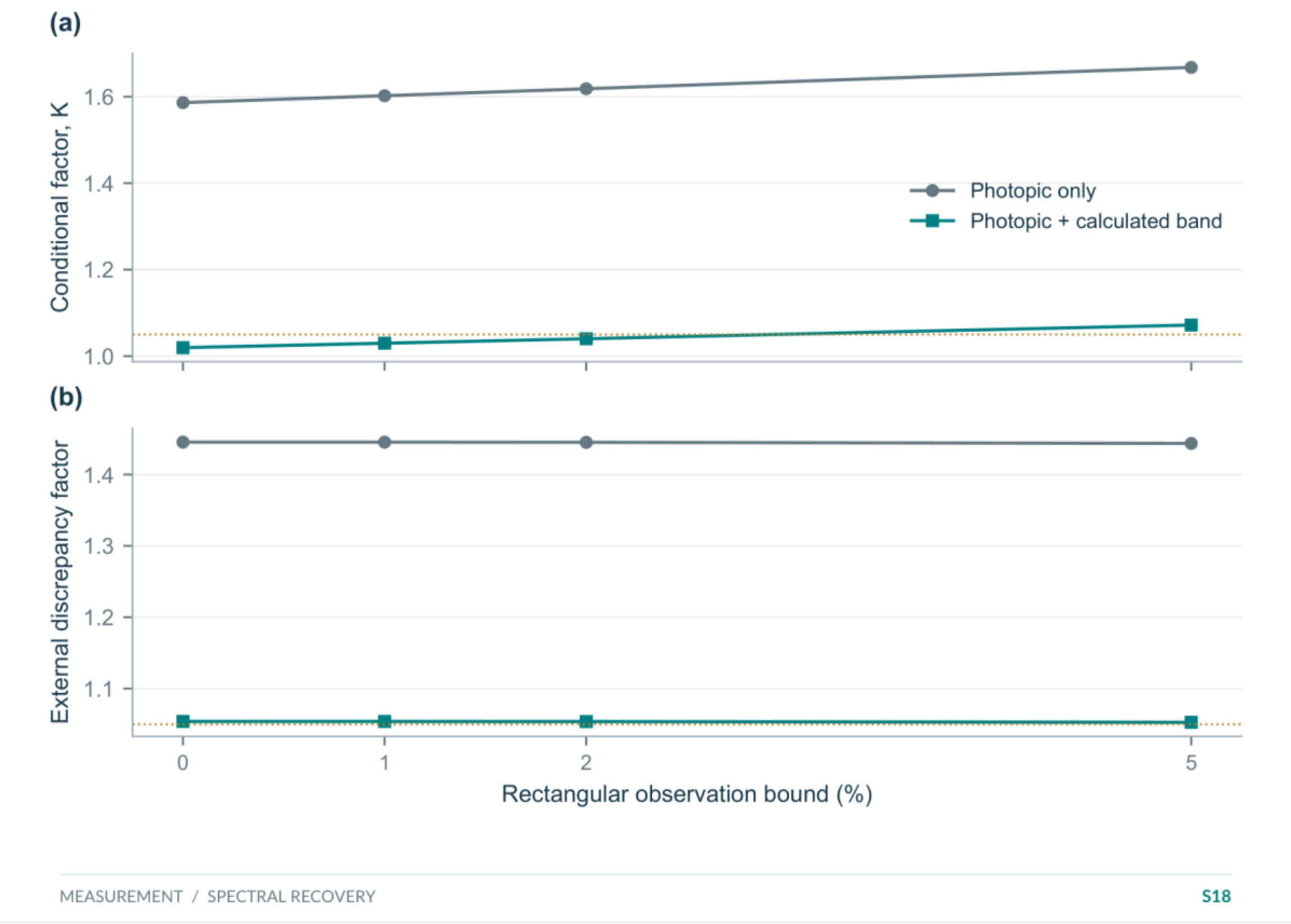

Figure S18. DRL session 1 under four declared rectangular observation bounds. (a) Conditional multiplicative recovery factor K for the calculated ideal photopic response alone and with the calculated 430–530 nm band. (b) Realised discrepancy of each geometric midpoint against the source spectral reference. The dotted line is the factor tolerance 1.05. Lines connect calculated scenarios, not empirical uncertainty distributions. The numerical companion retains both the rectangular and shared gain models and all three decision tolerances.

The example uses DRL session 1 as an illustrative existing spectrum. Its compatible set is the nonnegative cone of the 221 DESI construction shapes, with free amplitude. Chosen ±2 per cent rectangular bounds apply to each calculated channel and are distinct from estimates of device standard uncertainty. The target is melanopic energy irradiance and the reporting tolerance is a multiplicative factor of 1.05. For a nonempty positive interval, the reported estimate is its geometric midpoint. No prospective choice of this example before inspection of its outcome is claimed.

With the ideal photopic channel alone, the compatible interval is $[5.3323085434, 13.9667225345] \times 10^{-5}$ W $m^{-2}$. The geometric midpoint is $8.6298826118 \times 10^{-5}$ W $m^{-2}$, giving $K = 1.618413965$. Meeting factor 1.05 therefore requires additional information or a wider reporting tolerance. The spectral target is contained, while the midpoint discrepancy against that target is 1.445131422.

With the calculated 430–530 nm channel added, the interval becomes $[6.0498021456, 6.5457720643] \times 10^{-5}$ W $m^{-2}$. Its geometric midpoint is $6.2929028182 \times 10^{-5}$ W $m^{-2}$ and $K = 1.040183243$, meeting the conditional factor tolerance 1.05. The spectral reference, $5.9716939777 \times 10^{-5}$ W $m^{-2}$, lies below the interval. The midpoint discrepancy against it is 1.053788563.

The contracted interval and the outside spectral reference establish different properties. The factor tolerance applies to mixtures compatible with the admitted family, while reference containment also examines environmental representation. Because the extra channel is calculated from the source spectrum, this comparison does not establish a field device’s accuracy or a complete equipment uncertainty budget. The companion reproduces the dimensional source inputs, both programmes, endpoints, containment and decisions. The full environmental comparison retains all 13 session means from eight site nights.

## S11.4 Human and animal deployment decisions

The DRL worked example preserves the difference between optical recovery and spectral agreement. Photopic plus calculated 430–530 nm observations yield the melanopic interval $[6.049802, 6.545772] \times 10^{-5}$ W $m^{-2}$, $K = 1.040183$, with the independent reference $5.971694 \times 10^{-5}$ W $m^{-2}$ below it. Other night augmentation gives $[5.834183, 6.550092] \times 10^{-5}$ W $m^{-2}$, $K = 1.059580$, and midpoint/reference = 1.035181; the reference is contained but factor 1.05 is no longer supported by the conditional width. Other site augmentation alone gives $K = 1.040526$ and midpoint/reference = 1.054136, with the reference still outside. For the adopted Strix photon target over 450–600 nm, the corresponding construction interval is $[1.354680, 1.480259] \times 10^{14}$ photons $s^{-1}$ $m^{-2}$. Its $K = 1.045323$ accepts factor 1.05, while its spectral reference is $1.277328 \times 10^{14}$ photons $s^{-1}$ $m^{-2}$ and its realised error is 1.108625. Other night augmentation contains that reference and gives $K = 1.094879$, supporting a factor 1.10 conditional decision. All values refer to horizontal downwelling irradiance; they are optical indices rather than ecological thresholds.

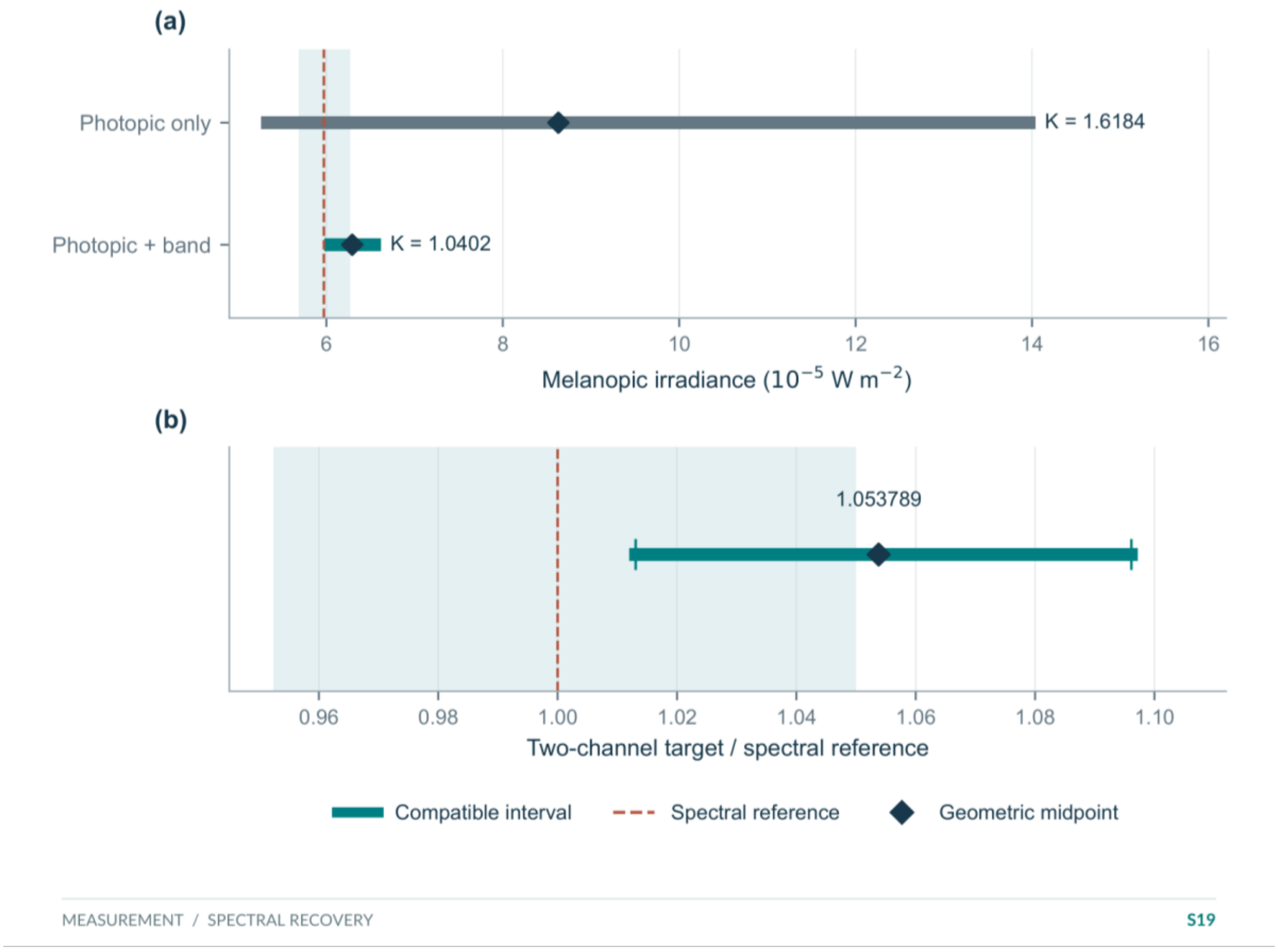

Figure S19. Conditional recovery and spectral agreement for DRL session 1. (a) Melanopic irradiance intervals from the calculated ideal photopic response alone and with an additional calculated 430–530 nm channel, under ±2 per cent rectangular bounds and the 221-shape construction cone. Diamonds mark geometric midpoints. The spectral reference is $5.971694 \times 10^{-5}$ W m$^{-2}$. The two channel interval is $[6.049802, 6.545772] \times 10^{-5}$ W m$^{-2}$, with midpoint $6.292903 \times 10^{-5}$ W m$^{-2}$ and $K = 1.040183$. (b) The two channel result divided by the spectral reference, showing its exclusion from the interval and a midpoint discrepancy factor of 1.053789. In both panels the pale band denotes the reciprocal factor tolerance [1/1.05, 1.05] about the spectral reference; it is distinct from the compatible interval. The channels were calculated from the calibrated horizontal spectrum, not independently measured by hardware.

The requested factor is 1.05 for both construction family examples. The melanopic and Strix intervals meet that conditional width while their source references lie outside. Under other night augmentation both references are contained; the corresponding widths support factor 1.10. The metadata rule requires representation of the deployment site in other development nights and therefore abstains on the construction only and completely excluded site cases. No biological safety interpretation is attached to either tolerance.

The executable archive closes the traceability chain from declared responses and processed input arrays to figures, intervals, numerical certificates and operational decisions. Source rights and field calibration remain independent questions.

## S12.1 Journal data supplement

The executable numerical companion contains the integrated operators, individual certified designs, exact rational checks, environmental exclusions, source provenance, dimensional examples, reporting API, and required reproduction scripts. The entry point reproduces processed-input results while source reconstruction remains a documented, distinct exercise requiring the identified third-party originals. The mathematics and interpreted results appear here; machine-readable CSV and JSON records retain the full numerical precision behind the figures and tables.

### S12.2 Two reproducibility levels

The entry point reproduce_release.py reruns the rational verifier, fits the four baselines, compares predictive and uniform designs, assembles external tolerance records, and evaluates the bound, response, catalogue and family scenarios. These channel arrays are calculated products; their provenance records the source spectra and response transformations. A further source reconstruction requires the original inputs listed in the acquisition record. Exact exported array values continue to define the rational certificate problems even when separately integrated floating point values agree within numerical tolerance.

The source record identifies the DESI catalogue, official CIE tables and toolbox convention, corrected external nocturnal data, daylight sources, biological tables and response preparation records. Hashes identify the inputs used by the archived source reconstruction. Materials with noncommercial, share alike or unresolved redistribution conditions retain those terms and are acquired from their original providers rather than covered by the project’s code licence. The clean numerical companion executes the processed input route; source reacquisition and calibration remain separately documented stages.

### S12.3 Practical application

A new use begins by specifying a target kernel, units, support and receiving geometry. The calibrated instrumental response supplies its linear signal, and a measured representative spectrum supplies a coefficient when that is the chosen inference level. A spectral family and declared channel uncertainty instead supply compatible bounds and a tolerance decision. Additional channels are selected according to the intended predictive or uniform objective, followed by evaluation under the environmental and instrumental conditions of use. The software keeps optical recovery separate from an organism’s physiological or ecological response and retains incompatibility as a useful indication that the declared operating conditions need further information.

### S12.4 Operational entry point and complete result records

The operational entry point operational.py accepts explicit integrated channel response coefficients on documented atoms, observations in the stated channel units, target coefficients and units, family/version, geometry, support, deterministic bounds, requested factor and deployment support declaration. It never guesses a curve from a device or species name. It returns physical endpoints, geometric midpoint, K, conditional interpretation state and request/provenance hashes. Eighteen executed checks verify the DRL output, wider interval and incompatible states, zero observations and rejection of invalid geometry, support, arrays, bounds, units and nonfinite inputs. The API exposes the support declaration; it does not pretend that a Boolean supplied without evidence establishes environmental validity.

Run reproduce_operational_release.py from the numerical companion as documented in its README. The fresh mode executes all design blocks rather than treating a cache as new computation. operational_environment/test_operational.py provides small runnable request examples. Each result file retains its input identities, units and geometry; the complete case tables distinguish conditional acceptance, wider intervals, unsupported deployment and incompatible observations. Source reintegration requires the named external inputs and access terms, while numerical replay uses the declared processed projections. The provenance records explicitly separate these routes.

## S12.5 Construction family interval illustration

Figure S20 presents the observation specific construction family intervals for the example in main figure 3. The exact SQM slice and eight target intervals illustrate how an additional calculated channel narrows ambiguity for one selected atom. They are conditional examples and do not replace the uniform minimum design certificates or independent environmental comparisons.

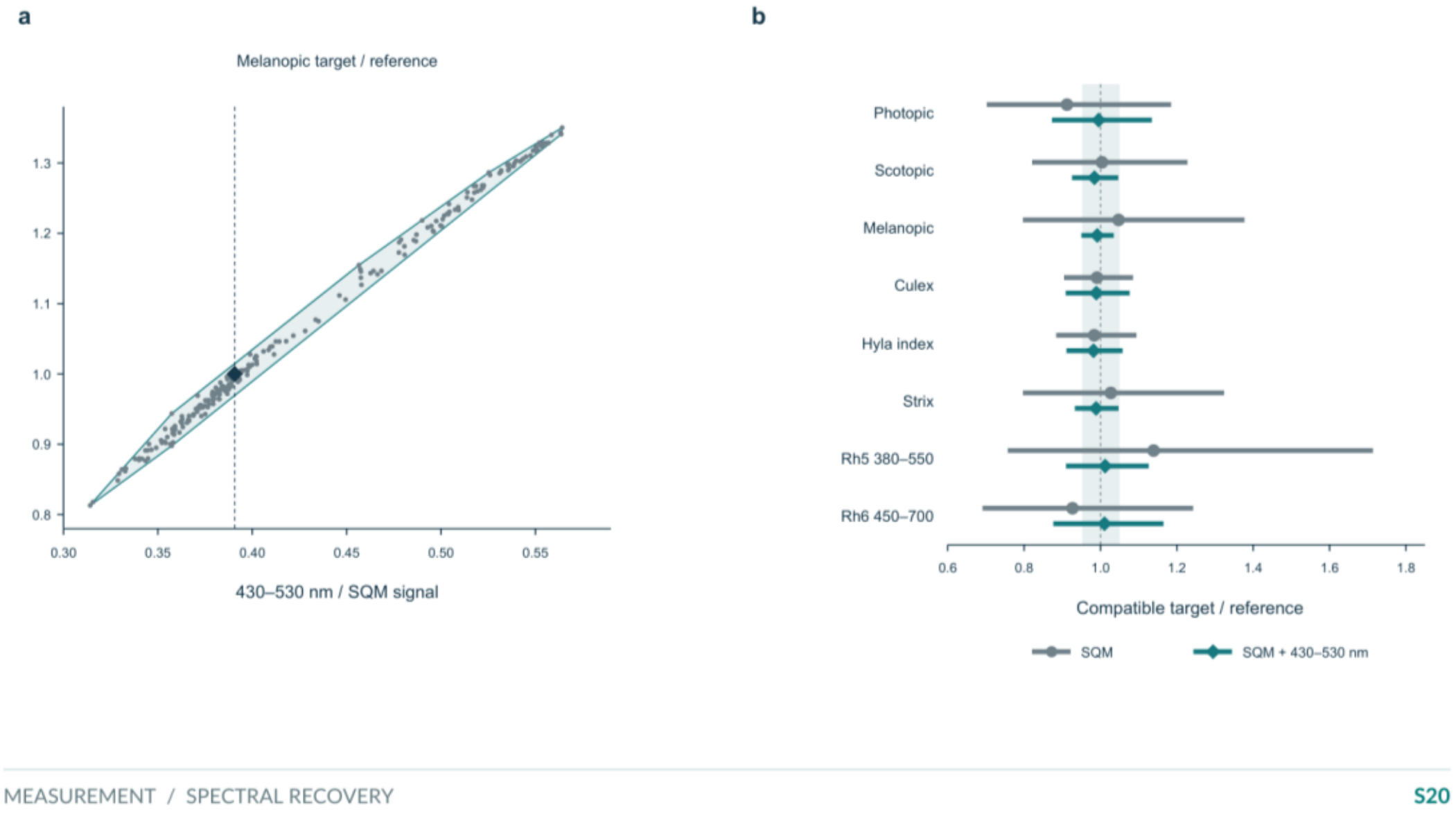

Figure S20. Target ambiguity and added information in the 221-atom construction family. (a) Convex hull of atom projections at an exact unit SQM signal. The horizontal coordinate is the 430–530 nm to SQM signal ratio; the vertical coordinate is the melanopic target divided by that of the selected reference atom. The diamond identifies the atom with median melanopic/SQM ratio. (b) Compatible intervals and geometric midpoints for each of eight optical targets using this atom's observations with independent ±2 per cent bounds, divided by its own target value. Grey circles use SQM alone; teal diamonds add the 430–530 nm channel. Shading denotes [1/1.05, 1.05]. These observation specific widths differ from uniform design factors and independent external validation. Hyla is a formal index.

## S12.6 Worked human and animal reporting intervals

The DRL session example is retained as a direct visual account of its compatible melanopic and Strix photon quantities. Figure S21 distinguishes the calculated channels and their conditional intervals from the independently derived spectral references. The archived case record provides every endpoint, midpoint and uncertainty scenario; no independent supplemental hardware reading is implied.

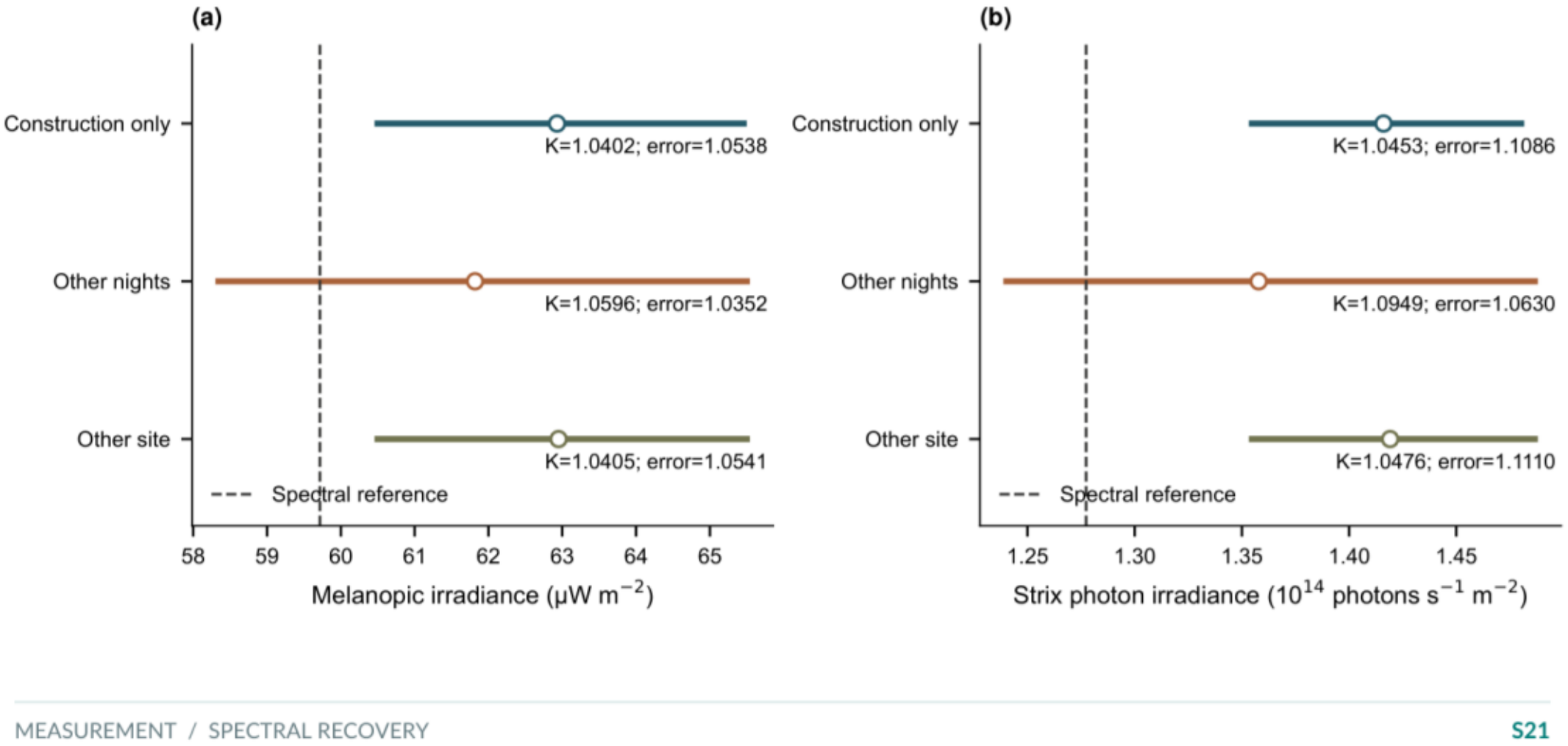

Figure S21. Worked conditional optical recovery for DRL session 1. Ideal photopic plus calculated 430–530 nm channels give compatible target intervals under construction-only, other-night and full-site-exclusion spectral families. (a) Restricted melanopic horizontal irradiance over 380–780 nm. (b) Strix photon horizontal irradiance over 450–600 nm. Circles show geometric midpoints and dashed vertical lines the independently calibrated spectral references. Other-night augmentation excludes the evaluated night; full-site exclusion contains no DRL sessions. Independent axes have different units and scales. K is the compatible interval factor, whereas error is the realised spectral-reference discrepancy. All channel signals are calculated, not newly recorded by supplementary hardware.

### S12.7 Source response functions and support conventions

Figure S22 preserves the original compiled wavelength response profiles that accompanied the verified target definitions. Supplementary figure S23 presents the more legible wavelength support map; the complete spectral shape plate remains available for checking the kernel conventions and restricted wavelength intervals. Redistribution of the underlying source derived curves remains subject to the author rights review described in the numerical companion.

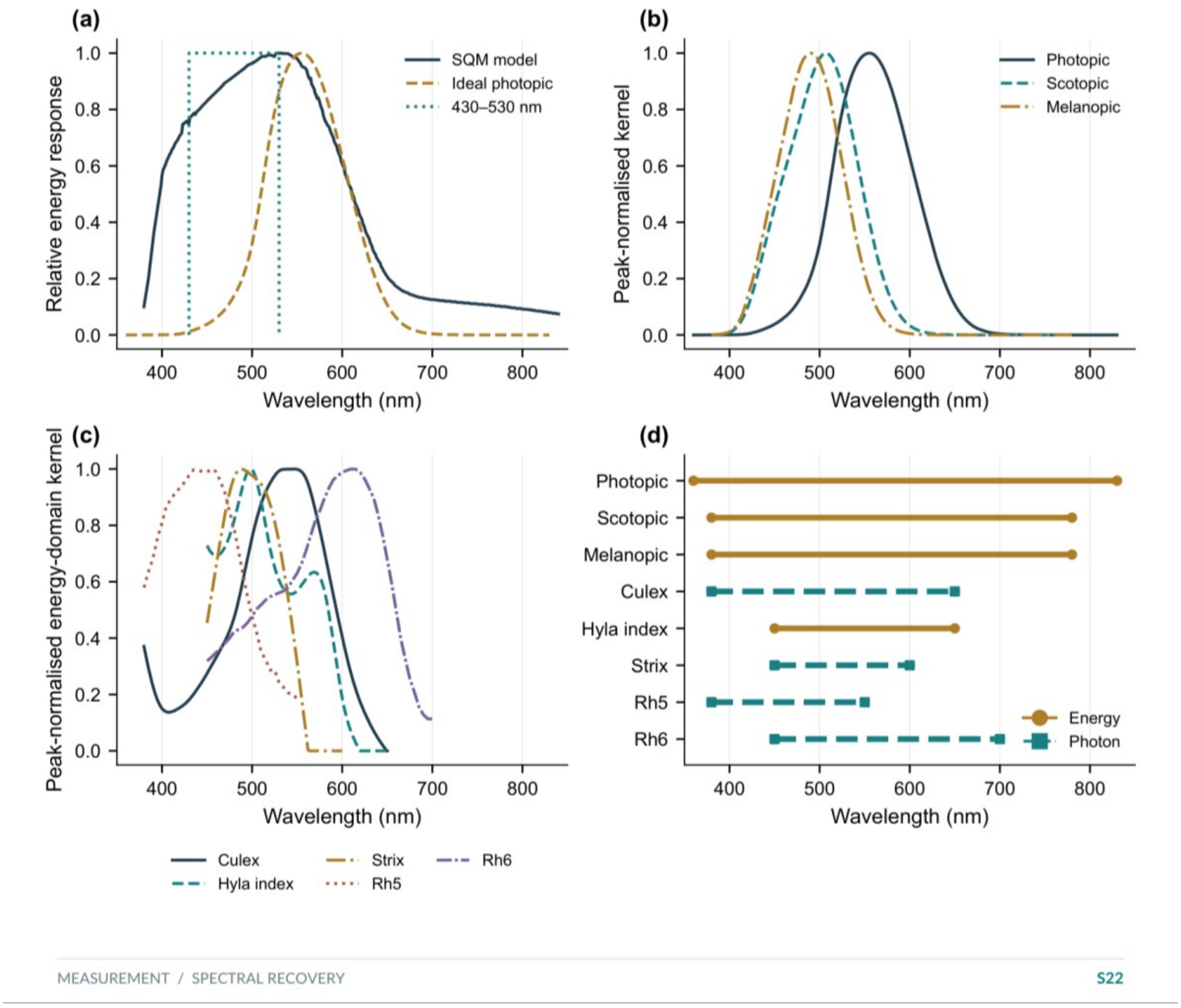

Figure S22. Source based wavelength response plate retained from the scientifically audited baseline. Panels present (a) SQM model, ideal photopic response and the 430–530 nm candidate band, (b) human CIE reference responses, (c) the adopted animal response kernels after appropriate photon conversion for display and (d) the exact wavelength supports and energy or photon conventions. Numerical integrations use the archived source operators rather than the display image. Source specific rights and calibration definitions remain as documented in supplementary section S2 and the accompanying provenance record.

## S12.8 Overview of the eight optical target wavelength supports

Figure S23 summarises the wavelength supports, response classes and distinctions between energy and photon weighting for the eight target definitions. The overview complements the source response profiles in figure S22 and the physical definitions in table 1 of the main article, while retaining the original experimental response classes and wavelength restrictions.

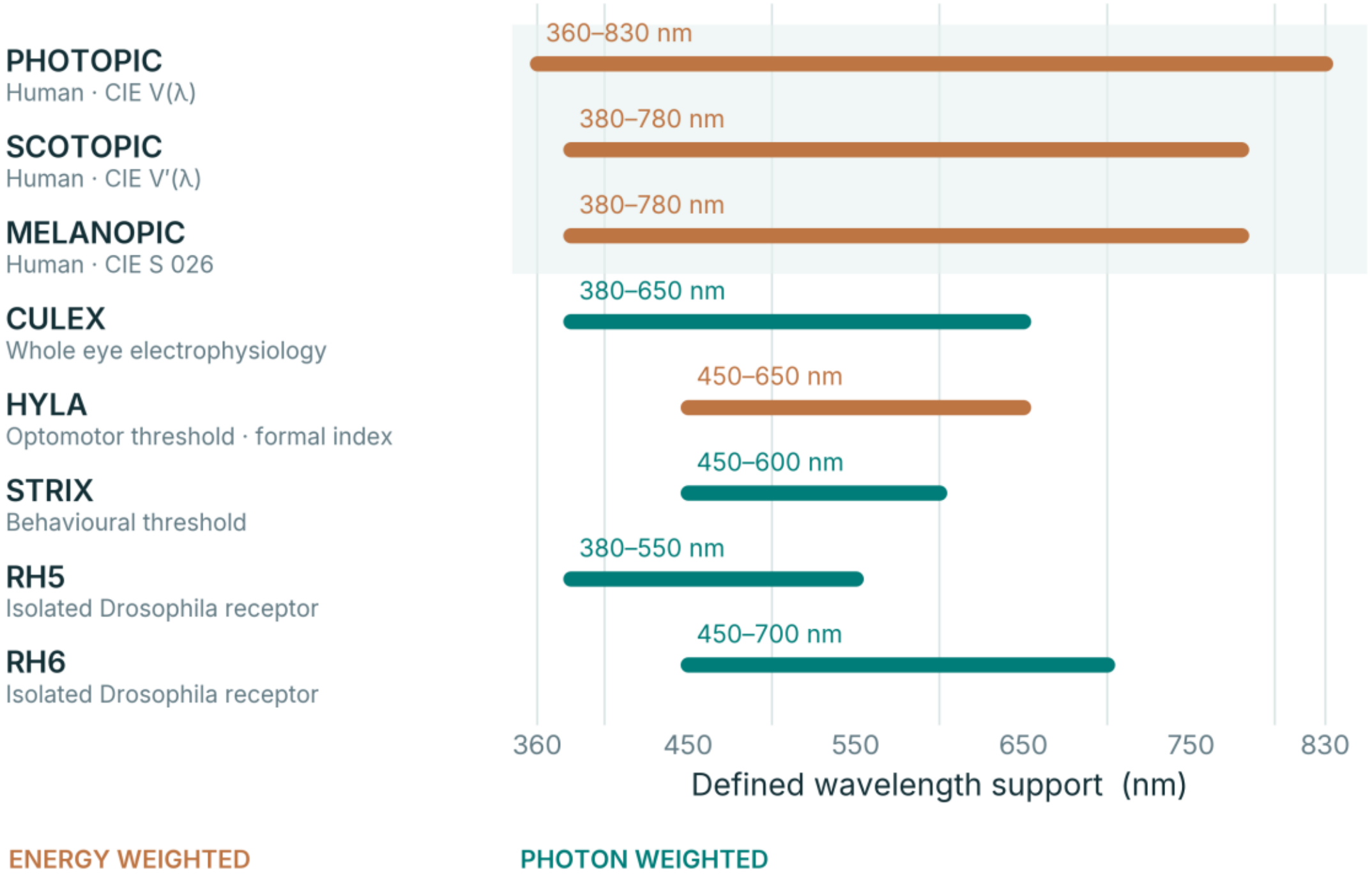

Figure S23. Wavelength support and experimental class of the eight primary optical targets. Copper bars denote energy weighting, including the formal Hyla index, and teal bars denote photon weighting. The displayed support intervals define the quantities analysed and do not imply absent biological sensitivity outside those intervals. Source profiles, normalization conventions and response provenance are in supplementary sections S2 and S12.7.